%% file: main.tex
\documentclass[12pt]{article}
\usepackage[a4paper]{geometry}
\usepackage{amsfonts,amssymb,amsmath,epsfig,enumerate,cases,lscape,booktabs,bbm,longtable,wrapfig,multirow,braket,mathrsfs,supertabular,relsize,microtype,enumitem,graphicx,rotating,siunitx,adjustbox,caption,needspace}

\let\tilde\widetilde

\DeclareSymbolFont{boldoperators}{OT1}{cmr}{bx}{n}
\SetSymbolFont{boldoperators}{bold}{OT1}{cmr}{bx}{n}
\edef\bar{\unexpanded{\protect\mathaccentV{bar}}\number\symboldoperators16}

\DeclareMathAlphabet{\mathpzc}{OT1}{pzc}{m}{it}
\usepackage{ulem}
\usepackage{multirow}
\DeclareMathAlphabet{\mathpzc}{OT1}{pzc}{m}{it} 
\makeatletter
\def\subsection{\@startsection{subsection}{2}{\z@}{3.25ex plus 1ex minus .2ex}{1.5ex plus .2ex}{\centering\large\bf\itshape}}
\def\subsubsection{\@startsection{subsubsection}{3}{\z@}{3.25ex plus 1ex minus .2ex}{1.5ex plus .2ex}{\centering\large\em}}
\def\paragraph{\@startsection{paragraph}{4}{\z@}{3.25ex plus 1ex minus .2ex}{1.5ex plus .2ex}{\centering\large\bf}}
\makeatother

\numberwithin{equation}{section}
\input{macros_old}

\input{macros_rohmann}

\input{macros_mattes}
\begin{document}
\setcounter{section}{0}
\setcounter{equation}{0}
\include{abstr}

\include{kap1}
\include{kap2}

\include{kap3}

\include{kap4}
\include{kap5}
\include{kap6}
\include{kap7}

\include{kap8}
\setcounter{equation}{0}
\renewcommand{\theequation}{A.\arabic{equation}}
\include{appa}
\setcounter{equation}{0}
\renewcommand{\theequation}{B.\arabic{equation}}
\include{appb}
\setcounter{equation}{0}
\renewcommand{\theequation}{C.\arabic{equation}}
\include{appc}
\include{appd}

\include{bibl}
\end{document}

%% file: macros_old.tex
\newcommand{\rf}[1]{\mbox{(\ref{#1}\hspace{-.5pt})}}

\newcommand{\ID}{\mathbbm{D}}

\newcommand{\ab}{a_{\rm B}}

\newcommand{\ER}{E_{\rm R}}

\newcommand{\Econv}{E_{\!\!\:{\rm conv}}}

\renewcommand{\leq}{\leqslant}


%% file: macros_rohmann.tex
\newcommand{\elp}{\ell_\mathcal{P}}

\newcommand{\tA}{\tilde{A}}

\newcommand{\EE}{\mathbb{E}}

\newcommand{\tPsi}{\tilde{\Psi}}

\newcommand\varpm{\mathbin{\vcenter{\hbox{%
  \oalign{\hfil$\scriptstyle+$\hfil\cr
          \noalign{\kern-.3ex}
          $\scriptscriptstyle({-})$\cr}
}}}}
\newcommand\varmp{\mathbin{\vcenter{\hbox{%
  \oalign{\hfil$\scriptstyle-$\hfil\cr
          \noalign{\kern-.3ex}
          $\scriptscriptstyle({+})$\cr}
}}}}

%% file: macros_mattes.tex
\newcommand{\tMDlpe}{\tilde{\mathbbm{D}}^{[\elp]}}
\newcommand{\bMDlpe}{\bar{\mathbbm{D}}^{[\elp]}}

\newcommand{\gsle}{ g_s^{[l]}}
\newcommand{\fgsisle}{ {\mathfrak g}_{\sigma,s}^{[l]}}
\newcommand{\fgsibsoe}{ \overset{\bullet}{{\mathfrak g}}{}_{\sigma,s}^{[0]}}
\newcommand{\fgsibsIe}{ \overset{\bullet}{{\mathfrak g}}{}_{\sigma,s}^{[1]}}
\newcommand{\fgsibtoe}{ \overset{\bullet}{{\mathfrak g}}{}_{\sigma,t}^{[0]}}
\newcommand{\fgsibtIe}{ \overset{\bullet}{{\mathfrak g}}{}_{\sigma,t}^{[1]}}
\newcommand{\fgsibpoe}{ \overset{\bullet}{{\mathfrak g}}{}_{\sigma,p}^{[0]}}
\newcommand{\fgsibpIe}{ \overset{\bullet}{{\mathfrak g}}{}_{\sigma,p}^{[1]}}
\newcommand{\fgsibqIe}{ \overset{\bullet}{{\mathfrak g}}{}_{\sigma,q}^{[1]}}
\newcommand{\fgsibqoe}{ {\overset{\bullet}{\mathfrak g}}_{\sigma,q}^{[0]}}
\newcommand{\fgsitle}{ {\mathfrak g}_{\sigma,t}^{[l]}}
\newcommand{\fgsiple}{ {\mathfrak g}_{\sigma,p}^{[l]}}
\newcommand{\fgsiqle}{ {\mathfrak g}_{\sigma,q}^{[l]}}
\newcommand{\bIle}{\bar{I}\,^{[l]}}
\newcommand{\tIle}{\widetilde{I}\,^{[l]}}
\newcommand{\Kstoe}{K_{s,t}^{[0]}}
\newcommand{\KstIe}{K_{s,t}^{[1]}}
\newcommand{\Kstle}{K_{s,t}^{[l]}}
\newcommand{\Ktsle}{K_{t,s}^{[l]}}
\newcommand{\ds}{\displaystyle}

\newcommand{\aB}{a_{\textrm{B}}\,}
\newcommand{\awp}{a_{\wp}}

\newcommand{\bA}{\bar{A}}
\newcommand{\lP}{l_{\wp}}

\newcommand{\A}{\mathcal{A}}

\newcommand{\D}{\mathcal{D}}

\newcommand{\vr}{\vec{r}}

\newcommand{\Z}{\mathcal{Z}}

\newcommand{\zetale}{\zeta^{[l]}}

\newcommand{\hzetaleb}{\widehat{\zeta}^{[l]}_{{\boldsymbol{\bullet}} }}

\newcommand{\MAlpe}{\mathcal{A}^{[\elp]}}
\newcommand{\MAle}{\mathcal{A}^{[l]}}

\newcommand{\bAlpe}{\bar{A}^{[\elp]}}

\newcommand{\teeintlpe}{\tilde{\varepsilon}^{[\elp]}_{\rm int}}
\newcommand{\beeintlpe}{\bar{\varepsilon}^{[\elp]}_{\rm int}}

\newcommand{\alpe}{a^{[\elp]}}
\newcommand{\talpe}{\tilde{a}^{[\elp]}}
\newcommand{\balpe}{\bar{a}^{[\elp]}}
\newcommand{\taolpe}{\tilde{a}_o^{[\elp]}}
\newcommand{\baolpe}{\bar{a}_o^{[\elp]}}

\newcommand{\psilpe}{\psi^{[\elp]}}
\newcommand{\tpsile}{\tilde{\psi}^{[l]}}
\newcommand{\phile}{\varphi^{[l]}}
\newcommand{\phike}{\varphi^{[k]}}
\newcommand{\philpe}{\varphi^{[\elp]}}
 
\newcommand{\Philpe}{\Phi^{[\elp]}}
\newcommand{\Phile}{\Phi^{[l]}}
\newcommand{\hPhineb}{\widehat{\Phi}^{[0]}_\bullet }
\newcommand{\hPhiIneb}{\widehat{\Phi}^{[1]}_\bullet }
\newcommand{\hPhinebs}{\widehat{\Phi}^{[0]}_{\bullet,\sigma} }
\newcommand{\hPhiIebs}{\widehat{\Phi}^{[1]}_{\bullet,\sigma} }
\newcommand{\hPhileb}{\widehat{\Phi}^{[l]}_\bullet }
\newcommand{\hPhilebs}{\widehat{\Phi}^{[l]}_{\bullet,\sigma} }

\newcommand{\Phiolpe}{ {\Phi^{[\elp]}_o}} 

\newcommand{\gle}{g^{[l]}}
\newcommand{\EEle}{\EE^{[l]}}

\newcommand{\EESle}{\EEle_{\rm S}}
\newcommand{\ERlest}{E^{[l]}_{\rm R,\boldsymbol{*}} }

\newcommand{\ERlesb}{\overset{\bullet}{E}{}^{[l]}_{\rm{R},\sigma}}
\newcommand{\ERoesb}{\overset{\bullet}{E}{}^{[0]}_{\rm{R},\sigma}}
\newcommand{\ERoesig}{E^{[0]}_{\rm{R},\sigma}}
\newcommand{\ERIesb}{\overset{\bullet}{E}{}^{[1]}_{\rm{R},s}}
\newcommand{\ERIebsig}{\overset{\bullet}{E}{}^{[1]}_{\rm{R},\sigma}}

\newcommand{\hERleb}{\widehat{E}^{[l]}_{\rm R,\boldsymbol{\bullet}} }
\newcommand{\hERneb}{\widehat{E}^{[0]}_{\rm R,\boldsymbol{\bullet}} }
\newcommand{\hERIeb}{\widehat{E}^{[1]}_{\rm R,\boldsymbol{\bullet}} }

\newcommand{\Elenbs}{\overset{\bullet}{E}{}^{[0]}_{\sigma} }

\newcommand{\tAlpe}{\tilde{A}^{[\elp]}}
\newcommand{\Alpe}{A^{[\elp]}}
\newcommand{\Ale}{A^{[l]}}
\newcommand{\ale}{a^{[l]}}
\newcommand{\tAle}{\tilde{A}^{[l]}}
\newcommand{\tale}{\tilde{a}^{[l]}}
\newcommand{\bAle}{\bar{A}^{[l]}}
\newcommand{\bale}{\bar{a}^{[l]}}
\newcommand{\AAle}{\mathbb{A}^{[l]}}
\newcommand{\Aolpe}{A_o^{[\elp]}}
\newcommand{\tAolpe}{\tilde{A}_o^{[\elp]}}
\newcommand{\bAolpe}{\bar{A}_o^{[\elp]}}

\newcommand{\Ekinle}{E_{\textrm{kin}}^{[l]}}
\newcommand{\Ekinlen}{E_{\textrm{kin},0}^{[l]}}
\newcommand{\Ekinlei}{E_{\textrm{kin},1}^{[l]}}
\newcommand{\Ekinoei}{E_{\textrm{kin},1}^{[0]}}

\newcommand{\Ekinoebs}{\overset{\bullet}{E}{}_{\textrm{kin},\sigma}^{[0]}}

\newcommand{\EkinIebsig}{\overset{\bullet}{E}{}_{\textrm{kin},\sigma}^{[1]}}
\newcommand{\Ekinleb}{\overset{\bullet}{E}{}_{\textrm{kin}}^{[l]}}
\newcommand{\Ekinlebs}{\overset{\bullet}{E}{}_{\textrm{kin},s}^{[l]}}

\newcommand{\hEkinleb}{\widehat{E}_{\textrm{kin},\bullet}^{[l]}}

\newcommand{\Ecoullen}{E_{\textrm{Coul},0}^{[l]}}
\newcommand{\Ekinlesig}{E_{\textrm{kin},\sigma}^{[l]}}
\newcommand{\Ekinoesig}{E_{\textrm{kin},\sigma}^{[0]}}

\newcommand{\Eolpe}{E_o^{[\elp]}}

\newcommand{\EEkinlpe}{\mathbb{E}_{\rm kin}^{[\elp] }   }
\newcommand{\EEkinle}{\mathbb{E}_{\rm kin}^{[l] }   }
\newcommand{\Ekinolpe}{E_{{\rm kin},o}^{[\elp]}}
\newcommand{\Ekinlpe}{E_{\rm kin}^{[\elp] } }
\newcommand{\Ekinlpest}{E_{\rm kin,*}^{[\elp] } }
\newcommand{\EEint}{\mathbb{E}_{\rm int} }
\newcommand{\tEEint}{\tilde{\mathbb{E}}_{\rm int} }
\newcommand{\bEEint}{\bar{\mathbb{E}}_{\rm int} }
\newcommand{\Eint}{E_{\rm int} }
\newcommand{\Eintolpe}{E_{{\rm int},o}^{[\elp]} }
\newcommand{\tEintolpe}{\tilde{E}_{{\rm int},o}^{[\elp]} }
\newcommand{\bEintolpe}{\bar{E}_{{\rm int},o}^{[\elp]} }  
\newcommand{\Eintlpe}{E_{\rm int}^{[\elp] }   }
\newcommand{\Eintle}{E_{\rm int}^{[l] }   }
\newcommand{\Eintlesig}{E_{\rm int,\sigma}^{[l] }   }
\newcommand{\Eintoesig}{E_{\rm int,\sigma}^{[0] }   }
\newcommand{\tEintlesig}{\tilde{E}_{\rm int,\sigma}^{[l] }   }
\newcommand{\bEintlesig}{\bar{E}_{\rm int,\sigma}^{[l] }   }
\newcommand{\Eintleo}{E_{\rm int,0}^{[l] }   }
\newcommand{\EintIeo}{E_{\rm int,1}^{[0] }   }
\newcommand{\Eintlei}{E_{\rm int,1}^{[l] }   }

\newcommand{\Eintoebsig}{\overset{\bullet}{E}{}_{\rm int,\sigma}^{[0] }   }

\newcommand{\EintIebsig}{\overset{\bullet}{E}{}_{\rm int,\sigma}^{[1] }   }
\newcommand{\Eintleb}{\overset{\bullet}{E}{}_{\rm int}^{[l] }   }
\newcommand{\Eintlebs}{\overset{\bullet}{E}{}_{\rm int,s}^{[l] }   }

\newcommand{\hEintleb}{\widehat{E}_{\rm int,\bullet}^{[l] }   }

\newcommand{\bEintleo}{\bar{E}_{\rm int,0}^{[l] }   }
\newcommand{\tEintleo}{\tilde{E}_{\rm int,0}^{[l] }   }
\newcommand{\tEintlpe}{\tilde{E}_{\rm int}^{[\elp] }   }
\newcommand{\tEintlpest}{\tilde{E}_{\rm int,*}^{[\elp] }   }
\newcommand{\bEintlpe}{\bar{E}_{\rm int}^{[\elp] }   }
\newcommand{\EEintlpe}{\mathbb{E}_{\rm int}^{[\elp] }   }

\newcommand{\kaplpe}{\varkappa^{[\elp]}}

\newcommand{\EElpe}{\EE^{[\elp]}}

\newcommand{\EERle}{\EEle_{\rm R}}
\newcommand{\ERle}{E^{[l]}_{\rm R}}
\newcommand{\ERleI}{E^{[l]}_{\rm R,1}}
\newcommand{\ERleIo}{E^{[0]}_{\rm R,1}}
\newcommand{\ERlesig}{E^{[l]}_{{\rm R},\sigma}}
\newcommand{\ERleo}{E^{[l]}_{\rm R,0}}

\newcommand{\ERleb}{\overset{\bullet}{E}{}^{[l]}_{\rm R}}

\newcommand{\ESle}{E^{[l]}_{\rm S}}

\newcommand{\ETle}{E_{\rm T}^{[l]}}
\newcommand{\ETleo}{E_{\rm T,0}^{[l]}}

\newcommand{\EToes}{E_{{\rm T},s}^{[0]}}
\newcommand{\ETIes}{E_{{\rm T},s}^{[1]}}
\newcommand{\ETles}{E_{{\rm T},s}^{[l]}}
\newcommand{\Ekinleo}{E_{\rm kin,0}^{[l]}}
\newcommand{\EkinleI}{E_{\rm kin,1}^{[l]}}

\newcommand{\Elpeii}{E_{\rm II}^{[\elp]}}

\newcommand{\Elpeoii}{E_{{\rm II},o}^{[\elp]}}
\newcommand{\Elpeist}{E_{\rm I,*}^{[\elp]}}
\newcommand{\Elpeiist}{E_{\rm II,*}^{[\elp]}}

\newcommand{\Ele}{E^{[l]}}

\newcommand{\tvphile}{\tilde{\varphi}^{[l]}}

\newcommand{\ta}{\tilde{a}}
\newcommand{\ba}{\bar{a}}

%% file: abstr.tex
\title{\textbf{Positronium in Relativistic Schrödinger Theory: Variational and Numerical Analysis}}
\author{M.\ Mattes and M.\ Sorg} 
\date{ }
\maketitle
\begin{abstract}

  This work develops a nonrelativistic RST description of positronium
  using a variational framework with a partially orthonormal lRST
  basis and optimized trial functions. Analytical and numerical
  consistency is demonstrated through equivalent interaction
  representations and independent SCF and Krylov calculations. For
  \mbox{$l=0,\ldots 3$}, the resulting energies differ by approximately
  7-13\% from conventional positronium reference values.

  \vspace{2.5cm}
 \noindent

\end{abstract}

%% file: kap1.tex
\section{Overview}
\indent

\textbf{Chapter 2 -- foundations of the RST-positronium model:}
A introduction of the coupled matter and gauge-field model for
positronium is presented, including boundary conditions,
normalization, and the energy formalism. In addition, the numerical
methods to be used later are introduced.

\textbf{Chapter 3 -- Approximative Method:}
We develop a approximative method using an lRST basis and an
optimized test ansatz. The incomplete $l=0$ basis limits convergence,
whereas $l\geq1$ yields significantly better results.

\textbf{Chapter 4 -- Variational approach and positronium spectrum::}
The RST model is investigated using a finite variational
approach. This reveals insufficient convergence for the ground state,
whereas higher angular momenta are described significantly better.

\textbf{Chapter 5 -- Higher order of variation:} The variational
approach is systematically extended to higher orders. This allows
multiple basis functions to be taken into account and the variational
solution to be improved.

\textbf{Chapter 6 -- Analytical investigation of the gauge field:} The
gauge field is decomposed into short-range and long-range components
and analyzed analytically. In particular, it is shown that both
representations yield the same interaction energy.

\textbf{Chapter 7 -- Dynamic Gauge Field:} The influence of the
self-consistently determined gauge field on the positronium energy is
investigated. The resulting energies show improvement over earlier
approximations but still deviate from the experimental ground-state
value.

\textbf{Chapter 8 -- Systematic Approximation:} It is shown that
matter and gauge fields must be treated at the same order of
approximation. This establishes the foundation for a
systematic and consistent refinement of the approximation.

\textbf{Appendix A -- Analytical Interaction Identity:} This appendix
 analytically proves the identity of the short- and long-range
interaction contributions and provides additional closed-form
reference values for the ground state.

\textbf{Appendix B -- Connection to the Hydrogen Problem:} The
relationship between the RST eigenvalue equation and the conventional
hydrogen problem is investigated. The hydrogen-like spectral structure
is derived analytically.

\textbf{Appendix C -- Partially Orthonormal Basis System:} Development
of the expansion using the partially orthonormal lRST basis and
construction of the corresponding projectors. Higher-order approximations
systematically improve the representation; in the limit of a complete
variational space, the projectors converge to the identity operator
in the Hilbert space sense.

\textbf{Appendix D -- Numerical Solution of the Schrödinger and
  Poisson Equations:} Numerical comparison of various SCF and Krylov
methods for $l=0,\ldots,3$. The methods yield consistent energies and
satisfy the specified energy identities; the results show a deviation
of approximately 7–13\% from the experimental reference spectrum.

%% file: kap2.tex
\section{Energy Eigenvalue Problem}
\indent

In the spherically symmetric and time-independent situation, the RST eigenvalue system consists of the matter-field
equations and of the equation for the gauge fields which mediate the interactions between the material ``particles'',
i.e.\  the electron and the positron in the present case.

Quite generally speaking, the Relativistic Schr\"odinger Theory is a theory for material particles and their
interactions via gauge fields. Therefore, for a first approach to this \emph{non-relativistic} electron-positron system,
one may be content to take into account only the static electromagnetic interactions which are described by two scalar
gauge fields, i.e.\ the potentials~$A_1(r)$ and~$A_2(r)$. Furthermore the matter degrees of freedom are described by two
scalar fields~$\Phi_1(r)$ and~$\Phi_2(r)$. Consequently, the present energy eigenvalue problem must consist of two
matter-field equations (for~$\Phi_1(r)$ and~$\Phi_2(r)$); and furthermore of two equations for the potentials~$A_1(r)$
and~$A_2(r)$; i.e.\ altogether of four field equations. The matter equations are the following two modified
Schr\"odinger equations~$(l=0,1,2,3\ldots)$
 \begin{subequations}
  \begin{align}
    \label{eq:II.1a}
-\frac{\hbar^2}{2M}\left(\frac{d^2\Phi_1(r)}{dr^2}+\frac{1}{r}\frac{d\Phi_1(r)}{dr}
    \right)+\left(\frac{\hbar^2}{2Mr^2}l^2-  A_2(r) \right)\Phi_1(r) &= E_1^{[l]}\,\Phi_1(r)\\*
   \label{eq:II.1b}
 -\frac{\hbar^2}{2M}\left(\frac{d^2\Phi_2(r)}{dr^2}+\frac{1}{r}\frac{d\Phi_2(r)}{dr}
    \right)+\left(\frac{\hbar^2}{2Mr^2}l^2-  A_1(r) \right)\Phi_2(r) &= E_2^{[l]}\,\Phi_2(r)
  \end{align}
  \centerline{\text{(presuming the same quantum number $l$ of angular momentum for both particles).}}
\end{subequations}

\noindent
 Here the second particle emits the potential~$A_2(r)$ which then acts on the first particle (\ref{eq:II.1a}) as an
 external force; and vice versa for the second particle (\ref{eq:II.1b}).
 
 This matter-field system (\ref{eq:II.1a})-(\ref{eq:II.1b}) must be complemented by some prescription of the way in which
 the material particles do generate the two potentials~$A_1(r)$ and~$A_2(r)$. But this is assumed to occur in the usual
 way, i.e.\ the sources of these gauge fields~$A_1(r)$ and~$A_2(r)$ are the material densities~$\Phi_1^2(r)$
 and~$\Phi_2^2(r)$ (modified Poisson equations):
 \begin{subequations}
   \begin{align}
     \label{eq:II.2a}
     \Delta_r A_1(r) &= -e^2\frac{\Phi_1^2(r)}{r}\\*
     \label{eq:II.2b}
     \Delta_r A_2(r) &= -e^2\frac{\Phi_2^2(r)}{r}\ .
   \end{align}
 \end{subequations}
 It is instructive to inspect this gauge-field system in some greater detail. Firstly, the solutions of both gauge-field
 equations are represented in integral form as
 \begin{subequations}
   \begin{align}
     \label{eq:II.3a}
     A_1(r) &= \frac{e^2}{4\pi} \int \frac{d^3\vr\,'}{r'} \, \frac{\Phi_1^2(r')}{||\vec{r}-\vec{r}\,'||}\\*
     \label{eq:II.3b}
     A_2(r) &= \frac{e^2}{4\pi} \int \frac{d^3\vr\,'}{r'}\, \frac{\Phi_2^2(r')}{||\vec{r}-\vec{r}\,'||}\ .
   \end{align}
 \end{subequations}
 This integral representation reveals the boundary conditions at infinity
 \begin{equation}
   \label{eq:II.4}
   \lim_{r\to\infty} A_1(r) = \lim_{r\to\infty} A_2(r) = \frac{e^2}{r}\ ,
 \end{equation}
 namely just on behalf of the (tacitly imposed) normalization conditions on the matter fields:
 \begin{subequations}
   \begin{align}
     \label{eq:II.5a}
     N_1\{\Phi_1\} &\doteqdot \int_0^\infty dr\,r \,\Phi_1^2(r) - 1 = 0\\*
     \label{eq:II.5b}
     N_2\{\Phi_2\} &\doteqdot \int_0^\infty dr\,r \,\Phi_2^2(r) - 1 = 0\ .
   \end{align}
 \end{subequations}

 For a physical interpretation of the matter-field equations (\ref{eq:II.1a})-(\ref{eq:II.1b}) one resolves them, under use of the
 normalization conditions (\ref{eq:II.5a})-(\ref{eq:II.5b}), for the energy eigenvalues~$E_1^{[l]}$ and~$E_2^{[l]}$
 yielding
 \begin{subequations}
   \begin{align}
     \label{eq:II.6a}
     E_1^{[l]} & = \frac{\hbar^2}{2M}\int_0^\infty dr\,r \left[\left(\frac{d\Phi_1(r)}{dr}\right)^2 +
                    l^2\frac{\Phi_1^2(r)}{r^2} \right] -\int_0^\infty dr\,r\,A_2(r)\Phi_1^2(r)\\*
     \label{eq:II.6b}
     E_2^{[l]} & = \frac{\hbar^2}{2M}\int_0^\infty dr\,r \left[\left(\frac{d\Phi_2(r)}{dr}\right)^2 +
                    l^2\frac{\Phi_2^2(r)}{r^2} \right] -\int_0^\infty dr\,r\,A_1(r)\Phi_2^2(r)\ .
   \end{align}
 \end{subequations}
 Evidently, the first integrals describe the kinetic energy of both particles, referring to the radial and longitudinal
 motions; and the second integrals describe the electrostatic interaction energy~$E_{\rm int}$ with either the other
 particle. Of course, one expects that both representations of the interaction energy~$E_{\rm int}$ are identical, i.e.
 \begin{equation}
   \label{eq:II.7}
   E_{\rm int} = -\int_0^\infty dr\,r\,A_1(r)\Phi_2^2(r) \equiv -\int_0^\infty dr\,r\,A_2(r)\Phi_1^2(r) \ .
 \end{equation}
 Indeed, this identity claim can easily be verified directly from both Poisson equations (\ref{eq:II.2a})-(\ref{eq:II.2b})
 by simply evoking the technique of integrating by parts.

 For further progress, one may reinterprete the 1-particle energies~$ E_1^{[l]}$ and~$ E_2^{[l]}$
 (\ref{eq:II.6a})-(\ref{eq:II.6b}) as functionals~$\EElpe_1,\EElpe_2$:
 \begin{subequations}
   \begin{align}
     \label{eq:II.8a}
        E_1^{[l]} &\Rightarrow \EEle_1\{\Phi_1,A_2\} \doteqdot \frac{\hbar^2}{2M}\int_0^\infty dr\,r
                    \left[\left(\frac{d\Phi_1(r)}{dr}\right)^2 +
                      l^2\frac{\Phi_1^2(r)}{r^2} \right]   \nonumber \\*
                     &  -\int_0^\infty dr\,r\,A_2(r)\Phi_1^2(r)  + \lambda_1 N_1\{\Phi_1\}\\*
     \label{eq:II.8b}
     E_2^{[l]} &\Rightarrow \EEle_2\{\Phi_2,A_1\} \doteqdot \frac{\hbar^2}{2M}\int_0^\infty dr\,r
                    \left[\left(\frac{d\Phi_2(r)}{dr}\right)^2 +
                    l^2\frac{\Phi_2^2(r)}{r^2} \right]  \nonumber \\*
                &- \int_0^\infty dr\,r\,A_1(r)\Phi_2^2(r) + \lambda_2 N_2\{\Phi_2\}\ .
   \end{align}
 \end{subequations}
 Here, the normalization conditions~$N_1\{\Phi_1\}$ and~$N_2\{\Phi_1\}$ (\ref{eq:II.5a})-(\ref{eq:II.5b}) have been
 included with the Lagrangean multipliers~$\lambda_1,\lambda_2$ so that the extremalization of any functional just
 yields the corresponding eigenvalue equation,i.e.
 \begin{subequations}
   \begin{align}
     \label{eq:II.9a}
     \frac{\delta \EEle_1\{\Phi_1,A_2\}}{\delta \Phi_1(r)} =0 &\Rightarrow \text{equation (\ref{eq:II.1a})}\\*
     \label{eq:II.9b}
     \frac{\delta \EEle_2\{\Phi_2,A_1\}}{\delta \Phi_2(r)} =0 &\Rightarrow \text{equation (\ref{eq:II.1b})}\ .
   \end{align}
 \end{subequations}

 Thus, both single-particle energies appear to have received a satisfactory definition; but for describing the energy
 spectrum of the two-particle system as a whole one has to define also the corresponding two-particle
 energy. A first intuitive idea is here surely the simple addition~$\EEle_+$ of both
 one-particle energies~$\EEle_1$ and~$\EEle_2$ (\ref{eq:II.8a})-(\ref{eq:II.8b}):
 \begin{equation}
   \label{eq:II.10}
    \EEle_+\{\Phi_1,\Phi_2;A_1,A_2\} \doteqdot \EEle_1\{\Phi_1,A_2\} + \EEle_2\{\Phi_2,A_1\}\ .
 \end{equation} 
 Indeed, both eigenvalue equations (\ref{eq:II.1a}) and (\ref{eq:II.1b}) do actually arise through extremalization of the
 proposal (\ref{eq:II.10}) with respect to the corresponding matter fields~$\Phi_1(r)$ and~$\Phi_2(r)$:
  \begin{subequations}
   \begin{align}
     \label{eq:II.11a}
     \frac{\delta \EEle_+\{\Phi_1,\Phi_2;A_1,A_2\}}{\delta \Phi_1(r)} = 0 &\Rightarrow \text{equation (\ref{eq:II.1a})}\\*
     \label{eq:II.11b}
     \frac{\delta \EEle_+\{\Phi_2,\Phi_2;A_1,A_2\}}{\delta \Phi_2(r)} = 0 &\Rightarrow \text{equation (\ref{eq:II.1b})}\ .    
   \end{align}
 \end{subequations}

 However, that proposal (\ref{eq:II.10}) of simple addition of both one-particle energies suffers of two deficiencies
 which both concern the gauge-field subsystem: Namely, since both one-particle energies (\ref{eq:II.8a}) and
 (\ref{eq:II.8b}) contain the electrostatic interaction energy~$\EE_{\rm int}$ (\ref{eq:II.7}), the sum~$\EEle_+$
 (\ref{eq:II.10}) of both energies would  contain twice that interaction energy~$\EE_{\rm int}$
 (\ref{eq:II.7}). Furthermore, \emph{the gauge-field equations} (\ref{eq:II.2a})-(\ref{eq:II.2b}) can not be deduced from
 extremalization of the simple sum proposal~$\EEle_+$ (\ref{eq:II.10})!

 Consequently, in order to remedy these two deficiencies, we evidently have to modify the gauge-field part of the sum
 construction (\ref{eq:II.10}) in such a way that the doubly counted interaction energy~$\EE_{\rm int}$ (\ref{eq:II.7}) becomes
 re-subtracted once; and simultaneously the gauge-field equations (\ref{eq:II.2a})-(\ref{eq:II.2b}) must then be deducible from
 the corrected two-particle energy. Fortunately, both goals can be attained in a rather simple way. Namely, again by
 means of the technique of integrating by parts, the former definition (\ref{eq:II.7}) of the interaction
 energy~$\EE_{\rm int}$ can be extended to
 \begin{equation}
   \label{eq:II.12}
   \EE_{\rm int} \doteqdot -\int_0^\infty dr\,r\,A_1(r)\Phi_2^2(r) \equiv -\int_0^\infty dr\,r\,A_2(r)\Phi_1^2(r)
   \equiv -\frac{1}{e^2}\int_0^\infty dr\,r^2 \,\frac{dA_1(r)}{dr}\cdot \frac{dA_2(r)}{dr}\ .
 \end{equation}
 Therefore, we can subtract the interaction energy~$\EE_{\rm int}$ in the third form from the simple sum~$\EEle_+$
 (\ref{eq:II.10}) and arrive thus at the final form~$\EERle$ of the two-particle energy functional:
 \begin{equation}
   \label{eq:II.13}
   \EERle\{\Phi_1,\Phi_2;A_1,A_2\} \doteqdot \EEle_+\{\Phi_1,\Phi_2;A_1,A_2\} +
   \frac{1}{e^2}\int_0^\infty dr\,r^2 \,\frac{dA_1(r)}{dr}\cdot \frac{dA_2(r)}{dr}\ .
 \end{equation}
 This corrective step of \emph{subtracting} the surplus part of the interaction energy may also be reeinterpreted as
 \emph{addition} of the direct interaction energy of both electrostatic fields~$A_1(r)$ and~$A_2(r)$, so that the
 resulting functional~$\EERle$ comprehends now all three types of field interaction
 energies:~$\Phi\Leftrightarrow\Phi;\Phi\Leftrightarrow A; A\Leftrightarrow A$.

 From the ultimate functional~$\EERle$ (\ref{eq:II.13}) it is now easy to see that all four RST equations,
 i.e. (\ref{eq:II.1a})-(\ref{eq:II.1b}) and (\ref{eq:II.2a})-(\ref{eq:II.2b}), can actually be obtained by local
 extremalization of that functional~$\EERle$
  \begin{subequations}
   \begin{align}
     \label{eq:II.14a}
     \frac{\delta \EERle}{\delta \Phi_1} = 0 &\Rightarrow \text{equation (\ref{eq:II.1a})}\\*
     \label{eq:II.14b}
     \frac{\delta \EERle}{\delta \Phi_2} = 0 &\Rightarrow \text{equation (\ref{eq:II.1b})}\\*
     \label{eq:II.14c}
     \frac{\delta \EERle}{\delta A_1} = 0 &\Rightarrow \text{equation (\ref{eq:II.2b})}\\*
     \label{eq:II.14d}
     \frac{\delta \EERle}{\delta A_2} = 0 &\Rightarrow \text{equation (\ref{eq:II.2a})}\ .
   \end{align}
 \end{subequations}

 Up to now, we considered positronium as a true \emph{two-particle} system. But the experimental data of the energy
 spectrum point to the hypothesis that the data can be best explained within the framework of a \emph{one-particle system.} In
 the conventional theory, one passes over to a 1-particle description by considering only the \emph{relative} motion of
 both particles. Thus the center-of-mass motion is neglected and one is left with the relative motion due to an apparent
 1-particle system. In the present fluid-dynamic approach, the transition to a 1-particle description occurs through the
 hypothesis that both particles (electron and positron) do occupy identical quantum states. Thus, both wave
 functions~$\Phi_1(r)$ and~$\Phi_2(r)$ collapse to a single wave function~$\Phi(r)$
 \begin{equation}
   \label{eq:II.15}
   \Phi_1(r) \equiv \Phi_2(r) \Rightarrow \Phi(r)\ ,
 \end{equation}
 and this inherits its normalization from both contraints (\ref{eq:II.5a})-(\ref{eq:II.5b})
 \begin{equation}
   \label{eq:II.16}
   N\{\Phi\} \doteqdot \int_0^\infty dr\,r \left(\Phi(r)\right)^2-1=0\ .
 \end{equation}
 And similarly, both potentials~$A_1(r)$ and~$A_2(r)$ became united to a single potential~$A(r)$
 \begin{equation}
   \label{eq:II.17}
   A_1(r) \equiv A_2(r) \Rightarrow A(r)\ .
 \end{equation}

 Consequently, both eigenvalue equations (\ref{eq:II.1a})-(\ref{eq:II.1b}) collapse to the same one-particle equation
 \begin{equation}
   \label{eq:II.18}
   -\frac{\hbar^2}{2M}\left(\frac{d^2\Phi(r)}{dr^2}+\frac{1}{r}\frac{d\Phi(r)}{dr}
    \right)+\left(\frac{\hbar^2}{2Mr^2}\,l^2- A(r) \right)\Phi(r) = \ESle \cdot\Phi(r)\ .
  \end{equation}
  Similarly both gauge-field equations (\ref{eq:II.2a})-(\ref{eq:II.2b}) become united to a single Poisson equation
  \begin{equation}
    \label{eq:II.19}
    \Delta_r A(r) = -e^2\frac{\Phi^2(r)}{r}\ .
  \end{equation}
 Since the two-particle eigenvalue problem is thus reduced formally to a one-particle problem, both one-particle
 functionals~$\EEle_1$ and~$\EEle_2$ (\ref{eq:II.8a})-(\ref{eq:II.8b}) become identical
 \begin{equation}
   \label{eq:II.20}
   \EEle_1\{\Phi_1,A_2\} \equiv \EEle_2\{\Phi_2,A_1\} \Rightarrow \EESle\{\Phi,A\}
 \end{equation}
 with the remaining one-particle functional~$\EESle\{\Phi,A\}$ emerging in the following form:
 \begin{equation}
   \begin{split}
   \label{eq:II.21} 
   \EESle\{\Phi,A\} &= \frac{\hbar^2}{2M}\int_0^\infty dr\,r \left[\left(\frac{d\Phile(r)}{dr}\right)^2 +
     l^2\frac{\left(\Phile(r)\right)^2}{r^2} \right]\\*
   &-\int_0^\infty dr\,r\,\Ale(r)\left(\Phile(r)\right)^2  + \lambda N\{\Phile(r)\}\ .
 \end{split}
 \end{equation}
 Of course, the extremal equation due to this one-particle functional consists of the present one-particle eigenvalue
 equation (\ref{eq:II.18}) under disregard of the Poisson equation (\ref{eq:II.19}).

 Concerning now the question of the physically relevant two-particle energy within such a one-particle formalism as
 (\ref{eq:II.21}), one applies the identifications (\ref{eq:II.15})-(\ref{eq:II.17}) to the precedent two-particle
 functional~$\EERle$ (\ref{eq:II.13}) which then adopts the following form:
 \begin{equation}
   \begin{split}
   \label{eq:II.22}
   \EERle &\Rightarrow 2\cdot\frac{\hbar^2}{2M}\int_0^\infty dr\,r \left[\left(\frac{d\Phile(r)}{dr}\right)^2 +
     l^2\frac{\left(\Phile(r)\right)^2}{r^2} \right]\\*
   &-2 \int_0^\infty dr\,r\,\Ale(r)\left(\Phile(r)\right)^2 + \frac{1}{e^2}\int_0^\infty dr\,r^2
   \left(\frac{d\Ale(r)}{dr}\right)^2  + 2 \lambda N\{\Phile(r)\} \\*
   &= 2\EESle + \frac{1}{e^2}\int_0^\infty dr\,r^2\left(\frac{d\Ale(r)}{dr}\right)^2  + 2 \lambda N\{\Phile(r)\}\ .
 \end{split}
\end{equation}
The extremalization of this functional with respect to the matter field~$\Phile(r)$ yields consistently the eigenvalue
equation (\ref{eq:II.18}) with the Lagrangean parameter~$\lambda$ being identical to the one-particle
energy~$\EESle\,(=-\lambda)$: 
\begin{equation}
  \label{eq:II.23}
   \frac{\delta \EERle\{\Phile(r),\Ale(r)\}}{\delta \Phile(r)} =0 \Rightarrow  \text{(\ref{eq:II.18})}\ .
 \end{equation}
 And similarly, the extremalization of~$\EERle\{\Phile(r),\Ale(r)\}$ (\ref{eq:II.22}) with respect to the gauge
 field~$\Ale(r)$ yields the Poisson equation (\ref{eq:II.19}) as expected
 \begin{equation}
   \label{eq:II.24}
   \frac{\delta \EERle\{\Phile(r),\Ale(r)\}}{\delta \Ale(r)} =0 \Rightarrow  \text{(\ref{eq:II.19})}\ .
 \end{equation}

%% file: kap3.tex
\section{ Approximative Procedure}
\indent

The energy functional is equipped with a further meaning which refers to the question of finding \emph{approximate}
solutions of the coupled equations (\ref{eq:II.18})-(\ref{eq:II.19}). Indeed it seems to be rather difficult to find
the exact solutions of these two coupled equations, so that one has to be content with certain approximations. One kind
of approximative procedure is the \emph{variational method} which consists in guessing some appropriate trial
fields~$\Phile_g(r)$ and~$\Ale_g(r)$ being equipped with a set of suitable \emph{variational parameters}~$\{g\}$. The
idea is here that these trial fields~$\Phile_g(r)$ and~$\Ale_g(r)$ could come as close as possible to the exact
solutions~$\Phile(r),\Ale(r)$ when one lets assume the variational parameters~$\{g\}$ those specific
values~$\{\gle_*\}$ which locally extremalize the associated energy function
\mbox{$\ERle(g)\doteqdot \EERle\{\Phile_g(r),\Ale_g(r)\}$:}
 \begin{equation}
   \label{eq:III.1}
   \frac{d\ERle(g)}{dg}\Bigg|_{g^{[l]}_*} = 0\ .
 \end{equation}
 The corresponding approximative value~$\ERlest$ of the energy function~$\ERle(g)$:
 \begin{equation}
   \label{eq:III.2}
   \ERlest = \ERle(g) \Big|_{g=\gle_*}
 \end{equation}
 may then be considered  an acceptable approximation to the exact energy spectrum~$\ERle$ when the guess for the trial
 fields~$\Phile_g(r),\Ale_g(r)$ is not too far away from the exact solutions~$\Phile(r),\Ale(r)$.

 This approximative method, to be applied subsequently, may be refined by conceiving the two-particle energy~$\EERle$
 (\ref{eq:II.22}) not as a functional of two independent fields~$\Phile(r),\Ale(r)$ but rather as a functional of only one
 field~$\Phile(r)$ where the second field~$\Ale(r)$ is itself understood as a functional~$\AAle\{\Phi(r)\}$ of the first
 field~$\Phile(r)$:
 \begin{equation}
   \label{eq:III.3}
   \AAle\{\Phi(r)\} = \frac{e^2}{4\pi}\int \frac{d^3\vec{r}\,'}{r'}\frac{\left(\Phile(r')\right)^2}{||\vec{r}-\vec{r}\,'||}\ .
 \end{equation}
 The action of this ``potential operator''~$\AAle\{\Phi(r)\}$ is to be substituted in the energy functional~$\EERle$
 (\ref{eq:II.22}) under regard of the identity (\ref{eq:II.12})
 \begin{equation}
   \label{eq:III.4}
   \int_0^\infty dr\,r A(r) \Phi^2(r) \equiv \frac{1}{e^2}\int_0^\infty dr\,r^2 \left(\frac{dA(r)}{dr}\right)^2\ ,
 \end{equation}
 so that the energy functional~$\EERle$ reappears now in a simplified form
 \begin{equation}
   \begin{split}
   \label{eq:III.5}
   \EERle &\Rightarrow  2\frac{\hbar^2}{2M}\int_0^\infty dr\,r \left[\left(\frac{d\Phile(r)}{dr}\right)^2 +
     l^2\frac{\left(\Phile(r)\right)^2}{r^2} \right]\\*
   &- \int_0^\infty dr\,r\,\AAle\{\Phile(r)\}\left(\Phile(r)\right)^2 +
   2 \lambda N\{\Phile(r)\}\ .
  \end{split}
 \end{equation}
 Subsequently, we will exemplify this procedure by means of a special choice of the trial field~$\Phile_g(r)$.
 In order to obtain some realistic trial function~$\Phile_g(r)$, as close as possible to the exact solution~$\Phile(r)$, we take
 the following route in three steps:
 \begin{description}
 \item[]\noindent
   \emph{Firstly}, the non-linear eigenvalue problem (\ref{eq:II.18}) is recast to the following form
\begin{equation}
  \label{eq:III.6}
   -\frac{\hbar^2}{2M}\left(\frac{d^2\Phile(r)}{dr^2}+\frac{1}{r}\frac{d\Phile(r)}{dr}
    \right)+\left(\frac{\hbar^2}{2Mr^2}\,l^2- \MAle(r)-\frac{e^2}{r} \right)\Phile(r) = \ESle \cdot\Phile(r)
  \end{equation}
  where the \emph{modified} potential~$\MAle(r)$ is defined as
  \begin{equation}
    \label{eq:III.7}
    \MAle(r) \doteqdot \Ale(r) - \frac{e^2}{r}\ .
  \end{equation}
 Since the original potential~$\Ale(r)$ adopts asymptotically the Coulomb form, i.e.
 \begin{equation}
  \label{eq:III.8}
  \lim_{r\to\infty} \Ale(r) = \frac{e^2}{r}\ ,
 \end{equation}
 the new potential~$\MAle(r)$ (\ref{eq:III.7}) surely is of short-range character.
\item[]\noindent \emph{Secondly}, the (still non-linear) eigenvalue equation (\ref{eq:III.6}) becomes now linearized by
  simply omitting the short-range potential~$\MAle(r)$ (\ref{eq:III.7}) so that we end up with the following
  \emph{linear} eigenvalue problem (putting~$\Phi(r)\Rightarrow \varphi(r)$)
 \begin{equation}
   \label{eq:III.9}
      -\frac{\hbar^2}{2M}\left(\frac{d^2\phile(r)}{dr^2}+\frac{1}{r}\frac{d\phile(r)}{dr}
    \right)+\left(\frac{\hbar^2}{2Mr^2}\,l^2-\frac{e^2}{r} \right)\phile(r) = \ETle\cdot\phile(r)\ .
 \end{equation}
\end{description}
This equation is very similar to the conventional eigenvalue equation for the hydrogen atom and can
therefore be solved by means of the same standard techniques see~(App.B). The result is a spectrum of
solutions~$\phile_s(r)\ (s=0,1,2,3,\ldots)$ with associated eigenvalues~$E^{[l]}_{ {\rm T},s}$. The eigenfunctions~$\phile_s(r)$
are of the following form
\begin{equation}
  \label{eq:III.10}
  \phile_s(r) = \frac{1}{\aB}\sum\limits_{n=0}^s v_{s,n}^{[l]}\cdot \left(\frac{r}{\aB}\right)^{l+n}
  \exp{\left(-\zeta^{[l]}_s\,\frac{r}{\aB}\right)}
\end{equation}
with the decay rate~$\zeta^{[l]}_s$ being given by
\begin{equation}
  \label{eq:III.11}
  \zeta^{[l]}_s = \frac{1}{l+s+\frac{1}{2}}\ ,
\end{equation}
and furthermore the coefficients~$v_{s,n}^{[l]}$ are found to obey the following recursion formula which is the RST
analogue of the conventional case (\ref{eq:b13}) in App.B:
\begin{equation}
  \label{eq:III.12}
  v_{s,n+1}^{[l]} = \frac{2}{l+s+\frac{1}{2}}\,\frac{n-s}{(n+1)(n+1+2l)}\,v_{s,n}^{[l]}\ .
\end{equation}
Through this recursion relation, all the coefficients~$v_{s,n}^{[l]} (0\le n\le s)$ may be led back to the lowest-order
one~$v_{s,0}^{[l]}$
\begin{equation}
  \label{eq:III.13}
  v_{s,n}^{[l]} = \left(-\frac{4}{2l+2s+1} \right)^n   \frac{\Gamma(s+1)}{\Gamma(s+1-n)}
  \frac{\Gamma(2l+1)}{\Gamma(2l+1+n)} \frac{v_{s,0}^{[l]}}{\Gamma(n+1)}\ .
\end{equation}
Furthermore, that lowest coefficient~$v_{s,0}^{[l]}$ serves for the normalization of the wave functions
  (\ref{eq:III.10}) and is given by
  \begin{equation}
  \label{eq:III.14}
    \begin{split}
      v_{s,0}^{[l]} &= \frac{1}{\Gamma(s+1)\Gamma(2l+1)}\left(\frac{4}{2l+2s+1} \right)^{l+1}    \cdot  \\
      &\cdot \left(\sum\limits_{j,k=0}^s\frac{(-1)^{j+k}}{\Gamma(j+1)\Gamma(k+1)}\cdot
    \frac{\Gamma(2l+2+j+k)}{\Gamma(s+1-j)\Gamma(s+1-k)\Gamma(2l+1+j)\Gamma(2l+1+k)}  \right)^{-\frac{1}{2}} \ .    
    \end{split}
  \end{equation}
The eigenfunctions~$\phile_s(r)$ (\ref{eq:III.10}) can be normalised to unity
\begin{equation}
  \label{eq:III.15}
  \int_0^\infty dr r\,  \phile_s(r)\cdot  \phile_t(r) = \delta_{st}
\end{equation}
and therefore the lRST eigenfunctions~$\phile_s(r)$ do constitute an orthonormal basis system.  More generally
speaking, the eigenfunctions~$ \phile_s(r)$ (\ref{eq:III.10}) of the linear problem do obey that orthogonality relation
(\ref{eq:III.15}) when the energy eigenvalues~$E^{[l]}_{{\rm T},s}$ and~$E^{[l]}_{{\rm T},t}$ in (\ref{eq:III.9}) are
different, i.e.\ more generally
\begin{gather}
  \label{eq:III.16}
 \int_0^\infty dr r\, \phile_s(r) \phike_t(r) = \frac{l^2-k^2}{\varepsilon^{[l]}_{{\rm T},s}-\varepsilon^{[k]}_{{\rm T},t}}\,\aB^2
 \int\frac{dr}{r}\, \phile_s(r) \phike_t(r)\\*
 \left( \frac{e^2}{2\aB} \varepsilon^{[l]}_{{\rm T},s}  \doteqdot E^{[l]}_{{\rm T},s} \right)\nonumber\ .
\end{gather}

The energy eigenvalues of this linearized formalism (``\emph{lRST}'') are found as
\begin{equation}
  \label{eq:III.17}
  \ETle \Rightarrow E_{{\rm T},s}^{[l]} = - \frac{e^2}{2\aB}\,\frac{1}{n_{\rm T}^2}
\end{equation}
with the ``principle quantum number''~$n_{\rm T}$ in the present lRST formalism being given by
\begin{equation}
  \label{eq:III.18}
  n_{\rm T} = l+s+\frac{1}{2}
\end{equation}
which obviously for integer~$l$ is a half-integer in contrast to the principal quantum number~$n_{\rm C}$ in the
conventional Schr\"odinger theory, see App.B. But just as in the conventional theory, the RST energy
levels~$E_{{\rm T},s}^{[l]}$ (\ref{eq:III.17}) are~$(l+s+1)$-fold degenerated.

Proceeding now to the \emph{third step}, we adopt that the wanted exact solution~$\Phile(r)$ is expandable with respect
to that orthonormalized basis-system~$\{\phile_s(r)\}$ (\ref{eq:III.10}) as
\begin{subequations}
\begin{gather}
  \label{eq:III.19a}
  \Phile(r) = \sum\limits_{s=0}^\infty g_s^{[l]}\cdot \phile_s(r)\ ,\\*
 \label{eq:III.19b}
  \Bigg(\text{e.g.}\ g_s^{[l]}\doteqdot \int_0^\infty dr\,r \Phile(r) \phile_s(r)  \Bigg)
\end{gather}
\end{subequations}
where the expansion coefficients~$ g_s^{[l]}$ will preliminary be left undetermined and will subsequently serve as our
variational parameters. Whether the right-hand side of (\ref{eq:III.19a}) can be actually identical to any arbitrary
function~$\Phile(r)$ on the left-hand side concerns the question of \emph{completeness} of our orthonormal basis
systems~$\phile_s(r)$ (\ref{eq:III.10}) and must be discussed separately (see below). But the construction
(\ref{eq:III.19a}) admits to introduce a hierarchy of ever finer approximations~$\Phile_\sigma(r)$ by stopping the
infinite sum (\ref{eq:III.19a}) at some finite value of~$s$ (at~$s=\sigma$, say) which then yields the
\emph{normalized}~$\sigma$-th approximation in the following form~$(\sigma=0,1,2,3\ldots)$
\begin{equation}
  \label{eq:III.20}
  \Phile_\sigma(r) = \sum\limits_{s=0}^\sigma  \fgsisle\cdot \phile_s(r)\ .
\end{equation}
More generally speaking, such an approximation may be based on any appropriate finite selection~$(s_{\rm min} \le s\le
s_{\rm max})$ of the infinitely many eigenfunctions~$\varphi^{[l]}_s(r)$. The normalization condition (\ref{eq:III.15}),
to be imposed on the wave function~$\Phile(r)$ or on its approximation~$\Phile_\sigma(r)$ (\ref{eq:III.20}), yields the
following constraint on the \emph{renormalized} expansion coefficients~$\fgsisle$
\begin{subequations}
 \begin{gather}
  \label{eq:III.21a}
  \int_0^\infty dr\,r\left(\Phile_\sigma(r)\right)^2 = \sum\limits_{s=0}^\sigma \left( \fgsisle \right)^2 = 1\\*
  \label{eq:III.21b}  
  \left(\fgsisle\doteqdot \frac{\gsle}{\sqrt{\sum_{t=0}^\sigma\limits \left(g_t^{[l]} \right)^2 }}, 0\le s\le \sigma \right)\ .
\end{gather} 
\end{subequations}
And thus the approximative wave functions~$\Phile_\sigma(r)$ (\ref{eq:III.20}) may be adopted to converge absolutely to
the exact normalized wave functions~$\Phile(r)$ (\ref{eq:III.19a}), provided the lRST eigenfunctions~$\phile_s(r)$ (\ref{eq:III.10})
do constitute a \emph{complete} orthonormal basis system, see below.

According to our approximation proposition (\ref{eq:III.1})-(\ref{eq:III.2}) we have to use now the chosen variational
ansatz~$ \Phile_\sigma(r)$ (\ref{eq:III.20}) in order to calculate the approximative energy~$\ERlesig$ (\ref{eq:III.5}) in
terms of the variational parameters~$\fgsisle$. Since the total energy~$\ERle$ consists of the \emph{kinetic energy} and
the \emph{interaction energy} we have to elaborate now separately both constituents.
\pagebreak

\centerline{\emph{\large Kinetic Energy}}
\vspace{5mm}

The kinetic energy function $\Ekinlesig(\mathfrak g)$ in the $\sigma$-th order of approximation is obtained by the action of
the kinetic energy functional~$\EEkinle$ (i.e.\ first part of the total energy functional~$\EERle$ (\ref{eq:III.5}) ) on
the $\sigma$-th order wave function~$\Phile_\sigma(r)$ (\ref{eq:III.20}):
\begin{equation}
  \label{eq:III.22}
    \EEkinle\{\Phile_\sigma(r)\} = \frac{\hbar^2}{2M}\int_0^\infty dr\,r \left[\left(\frac{d\Phile_\sigma(r) }{dr}\right)^2 + l^2
    \left(\frac{\Phile_\sigma(r)}{r} \right)^2\right]\ .
\end{equation}
Integrating here by parts, one obtains the following equivalent form
\begin{equation}
  \label{eq:III.23}
  \Ekinlesig \doteqdot \EEkinle\{\Phile_\sigma(r)\} =    \frac{\hbar^2}{2M}\int_0^\infty dr\,r
  \left[-\frac{d^2\Phile_\sigma(r) }{dr^2} - 
    \frac{1}{r} \frac{d\Phile_\sigma(r)}{dr}+ l^2 \left(\frac{\Phile_\sigma(r)}{r} \right)^2 \right]\ .
\end{equation}
Next, one substitutes here the approximate wave function~$\Phile_\sigma(r)$ in its proposed form (\ref{eq:III.20}) and
thus finds the corresponding kinetic energy function~$\Ekinle(\frak{g})$ in terms of the renormalized expansion
parameters~${\frak g}=\{\fgsisle\}$ as
\begin{equation}
  \label{eq:III.24}
  \Ekinlesig({\frak g}) = \frac{\hbar^2}{2M} \int dr\,r \Phile_\sigma(r) \sum_{s=0}^\sigma \fgsisle \left(
    -\frac{d^2 \phile_s(r)}{dr^2} - \frac{1}{r} \frac{d\phile_s(r)}{dr} + \frac{l^2}{r^2} \phile_s(r) \right)\ .
\end{equation}

Of course, this form of the kinetic energy function suggests now to eliminate the derivatives of the lRST
functions~$\phile_s(r)$ by means of the lRST eigenvalue equation (\ref{eq:III.9}) which then recasts that intermediate
result (\ref{eq:III.24}) to the following form
\begin{equation}
  \label{eq:III.25}
  \Ekinlesig({\frak g}) = \int_0^\infty dr\,  \Phile_\sigma(r) \sum_{s=0}^\sigma \fgsisle \left[
    \left(\ETles+\frac{e^2}{r} \right)\phile_s(r) \right]\ .
\end{equation}

Finally, one makes use once more of the decomposition (\ref{eq:III.20}) of the appropriate wave
function~$\Phile_\sigma(r)$ together with the orthonormality relation (\ref{eq:III.15}) and thus arrives at the final
form of the kinetic energy function as
\begin{equation}
  \label{eq:III.26}
  \Ekinlesig({\frak g}) =  \sum_{s=0}^\sigma \left(\fgsisle\right)^2 \ETles + \frac{e^2}{\aB} \sum_{s,t=0}^\sigma
  \Kstle\, \fgsisle\, \fgsitle\ .
\end{equation}
Here the lRST energy eigenvalues~$\ETles$ are specified by equation (\ref{eq:III.17}); and the (dimensionless) kinetic
coefficients~$\Kstle$ are defined through
\begin{equation}
  \label{eq:III.27}
  \Kstle \doteqdot \aB \int_0^\infty dr\, \phile_s(r) \phile_t(r)\ .
\end{equation}

The simplest realization of these results is the zeroth-approximation~$(\sigma=0)$. For this (almost trivial) case the
corresponding trial functions~$\Phile_\sigma(r)$ become simplified to the lowest-order lRST eigenfunction~$\phile_0(r)$
\begin{equation}
  \label{eq:III.28}
   \Phile_\sigma(r)\big|_{\sigma=0} \doteqdot  \Phile_0(r) = \phile_0(r)
 \end{equation}
 with the normalized lRST solutions~$\phile_0(r)$ being specified by equations (\ref{eq:III.10})-(\ref{eq:III.11}) as
 \begin{equation}
   \label{eq:III.29}
   \phile_0(r) = \frac{1}{\aB} \frac{\left(2\zetale_0\right)^{l+1}}{\sqrt{(2l+1)!}} \left(\frac{r}{\aB}\right)^l
   \exp{\left[-\zetale_0\frac{r}{\aB}\right]}\ .
 \end{equation}
 The associated lRST eigenvalues~$\ETleo$ are deduced from (\ref{eq:III.17}) as
 \begin{equation}
   \label{eq:III.30}
   \ETleo\doteqdot \ETles\big|_{s=0} = -\frac{e^2}{2\aB}\left(\frac{1}{l+\frac{1}{2}}\right)^2\ ,
 \end{equation}
and the kinetic coefficients~$\Kstle$ (\ref{eq:III.27}) are found as
 \begin{equation}
   \label{eq:III.31}
   \Kstle \Rightarrow K^{[l]}_{0,0} = \aB\int_0^\infty dr\,\left(\phile_0(r)\right)^2 =
   \left(\frac{1}{l+\frac{1}{2}}\right)^2\ .
 \end{equation}
 Consequently, the zero-order kinetic energy~$\Ekinleo$ (\ref{eq:III.26}) turns out as
 \begin{equation}
   \label{eq:III.32}
   \Ekinlesig\Big|_{\sigma=0} \doteqdot \Ekinlen = \ETleo + \frac{e^2}{2\aB}\,K^{[l]}_{0,0} =
   \frac{e^2}{2\aB}\left(\frac{1}{l+\frac{1}{2}}\right)^2\ .
 \end{equation}

 For the higher-order approximations~$(\sigma\ge 1)$ one may make use of the fact that the kinetic matrix~$\Kstle$ is
 symmetric~$(\Kstle=\Ktsle)$ and thus has~$\frac{(\sigma+1)(\sigma+2)}{2}$ independent elements. These may be calculated
 again by reference to the specific structure of the lRST eigenfunctions~$\phile_s(r)$ (\ref{eq:III.10}) which yields
 \begin{equation}
   \label{eq:III.33}
   \Kstle = \frac{1}{\left(\zetale_s+\zetale_t\right)^{2l+1}}\sum_{n=0}^s\sum_{m=0}^t
   \frac{\Gamma(2l+m+n+1)}{\left(\zetale_s+\zetale_t \right)^{m+n}}\, v_{s,n}^{[l]} v_{t,m}^{[l]} \ .
 \end{equation}
 Here, the exponential decay rates~$\zetale_s$ have already been specified by equation (\ref{eq:III.11}) and the
 coefficients~$v_{s,n}^{[l]}$ by equations (\ref{eq:III.13})-(\ref{eq:III.14}); for numerical values: see \textbf{App.~C}.

\vspace{5mm}
\centerline{\emph{\large Interaction Energy}}
\vspace{5mm}

After the kinetic energy (\ref{eq:III.26}) is expressed now in terms of the finite-order variational
parameters~$\fgsisle$, it is necessary to do the same for the interaction energy~$\Eintle$
(\ref{eq:II.12}) which reappears through the identifications (\ref{eq:II.15}) and (\ref{eq:II.17}) as
\begin{equation}
  \label{eq:III.34}
  \Eintle = - \int_0^\infty dr\,r \Ale(r)\left(\Phile(r)\right)^2\ .
\end{equation}

Since this interaction object is built up by the potential~$\Ale(r)$ and~the wave function $\Phile(r)$ one substitutes
herein both constituents in terms of both the variational ansatz~$\Phile_\sigma(r)$ (\ref{eq:III.20}) and the associated
potential~$\Ale_\sigma(r)$ in order to find then the~$\sigma$-th approximation~$\Ele_{\rm int,\sigma}$ of the
interaction energy in the following form 
\begin{equation}
  \label{eq:III.35}
  \Ele_{{\rm int},\sigma} = - \int_0^\infty dr\,r \Ale_\sigma(r) \left(\Phile_\sigma(r)\right)^2
\end{equation}
which one wants to have as a function of the variational parameters~$\fgsisle$. For this purpose, one obviously has first
to determine the potential~$\Ale_\sigma(r)$ in terms of the variational parameters. Of course, this goal can be achieved
by substituting the variational ansatz~$\Phile_\sigma(r)$ (\ref{eq:III.20}) in the integral representation
(\ref{eq:III.3}) of the potential, and then one finds the wanted approximation~$\Ale_\sigma(r)$ of the potential as a
quadratic expression of the variational parameters in the following form
\begin{equation}
  \label{eq:III.36}
  \Ale_\sigma(r) = \sum\limits_{s,t=0}^\sigma \fgsisle \fgsitle A_{s,t}^{[l]}(r)\ .
\end{equation}
Hereby the \emph{intermodal potentials}~$A_{s,t}^{[l]}(r)$ are defined through
\begin{equation}
  \label{eq:III.37}
  A_{s,t}^{[l]}(r) \doteqdot \frac{e^2}{4\pi} \int \frac{d^3\vec{r}\,'}{r'}
  \frac{\phile_s(r')\phile_t(r')}{||\vec{r}-\vec{r}\,' ||}\ .
\end{equation}
At infinity~$(r\to\infty)$ these potentials become by virtue of the orthonormality relation (\ref{eq:III.15})
\begin{equation}
  \label{eq:III.38}
  \lim_{r\to\infty} \Ale_{s,t}(r) = \frac{e^2}{r}\int_0^\infty dr'\,r' \phile_s(r')\phile_t(r') = \frac{e^2}{r}\,\delta_{st}\ .
\end{equation}
\indent
A special case of the intermodal potentials are the diagonal~$(s=t)$ elements~$a^{[l]}_s(r)$
\begin{equation}
  \label{eq:III.39}
  \ale_s(r) \doteqdot \Ale_{s,s}(r)
\end{equation}
which obey the Poisson equations
\begin{equation}
  \label{eq:III.40}
  \Delta_r a^{[l]}_s(r) = -\frac{\left(\phile_s(r) \right)^2}{r}\ .
\end{equation}
These \emph{single-mode potentials} work as the zeroth approximation~$(\sigma=0)$, i.e.\ when the higher
approximations~$\Phile_\sigma(r)$ (\ref{eq:III.20}) are reduced to only one mode~$\phile_s(r)$ such that there are no
``intermodal interferences'' of the potential.

A closer inspection of these intermodal potentials \textbf{(Sect.VI)} reveals that they may be considered the sum of a
short-range part~$\tAle_{s,t}$ and a long-range part~$\bAle_{s,t}$
\begin{equation}
  \label{eq:III.41}
  \Ale_{s,t}(r) =  \tAle_{s,t}(r) +  \bAle_{s,t}(r)\ .
\end{equation}
The short-range part is given by
\begin{equation}
  \label{eq:III.42}
   \tAle_{s,t}(r) = e^2\int_{r'=r}^\infty dr'  \phile_s(r')\phile_t(r')
 \end{equation}
 whereas the long-range part looks as follows
 \begin{equation}
   \label{eq:III.43}
    \bAle_{s,t}(r) = \frac{e^2}{r}\int_{r'=0}^r dr'\,r'   \phile_s(r')\phile_t(r')\ .
  \end{equation}
  Obviously the short-range part~$\tAle_{s,t}$ (\ref{eq:III.42}) vanishes at infinity
  \begin{equation}
    \label{eq:III.44}
    \lim_{r\to\infty}  \tAle_{s,t}(r) = 0
  \end{equation}
  whereas the long-range part~$ \bAle_{s,t}(r)$ carries alone the asymptotic behaviour of the intermodal potentials,
  cf.~(\ref{eq:III.38}), i.e.
  \begin{equation}
    \label{eq:III.45}
    \lim_{r\to\infty}  \bAle_{s,t}(r) = \frac{e^2}{r}\,\delta_{st}\ ,
  \end{equation}
  and this then ensures also the validity of the limit value (\ref{eq:III.8}) of the total potential~$\Ale_\sigma(r)$
  (\ref{eq:III.36}). For a closer inspection of the intermodal potentials see \textbf{Sect.~IV}.

Concerning now our original goal, i.e.\ the approximative interaction energy~$\Ele_{{\rm int},\sigma}$ (\ref{eq:III.35}), one
substitutes the decomposition (\ref{eq:III.36}) of both the~$\sigma$-th order potential~$\Ale_\sigma(r)$ and
the~$\sigma$-th order wave function (\ref{eq:III.20}) in the integral definition (\ref{eq:III.35}) of~$\Eintlesig$ and
thus finds the following fourth-order form of this desired object
\begin{equation}
  \label{eq:III.46}
  \Eintlesig = - \frac{e^2}{\aB}  \sum_{s,t,p,q=0}^\sigma I^{[l]}_{s,t,p,q} \fgsisle\fgsitle\fgsiple\fgsiqle
\end{equation}

with the \emph{interaction coefficients}~$I^{[l]}_{s,t,p,q}$ being defined through
\begin{equation}
  \label{eq:III.47}
  I^{[l]}_{s,t,p,q} \doteqdot  \frac{\aB}{e^2} \int_0^\infty dr\, r  \Ale_{s,t}(r) \phile_p(r) \phile_q(r)\ .
\end{equation}
This quartic form expresses the non-linear character of RST.

According to the splitting (\ref{eq:III.41}) of the intermodal potentials~$A_{s,t}^{[l]}(r)$ the \emph{interaction
  coefficients}~$I^{[l]}_{s,t,p,q}$ may also be split up as
\begin{equation}
  \label{eq:III.48}
  I^{[l]}_{s,t,p,q} = \tIle_{s,t,p,q}  +  \bIle_{s,t,p,q}
\end{equation}
with the individual contributions being defined through
\begin{subequations}
  \begin{align}
    \label{eq:III.49a}
    \tIle_{s,t,p,q} &\doteqdot \frac{\aB}{e^2} \int_0^\infty dr\, r  \tAle_{s,t}(r)\, \phile_p(r) \phile_q(r)\\*
    \label{eq:III.49b}
    \bIle_{s,t,p,q} &\doteqdot  \frac{\aB}{e^2} \int_0^\infty dr\, r  \bAle_{s,t}(r)\, \phile_p(r) \phile_q(r)\ .
  \end{align}
\end{subequations}
Accordingly, the interaction energy~$\Eintlesig$ (\ref{eq:III.46}) becomes also composed of two parts.
\begin{equation}
  \label{eq:III.50}
  \Eintlesig = \tEintlesig + \bEintlesig
\end{equation}
with the individual parts being given by
\begin{subequations}
  \begin{align}
    \label{eq:III.51a}
    \tEintlesig &= -  \frac{e^2}{\aB}  \sum_{s,t,p,q=0}^\sigma \tilde{I}^{[l]}_{s,t,p,q} \fgsisle\fgsitle\fgsiple\fgsiqle \\*
    \label{eq:III.51b}
    \bEintlesig &=  - \frac{e^2}{\aB} \sum_{s,t,p,q=0}^\sigma \bar{I}^{[l]}_{s,t,p,q}\fgsisle\fgsitle\fgsiple\fgsiqle\ .
  \end{align}
\end{subequations}
Both parts are numerically identical~(\textbf{Sect.~IV})
\begin{equation}
  \label{eq:III.52}
   \tEintlesig \equiv  \bEintlesig 
\end{equation}
which is possible only if both kinds of interaction coefficients are identical, i.e.\
\begin{equation}
  \label{eq:III.53}
  \tilde{I}^{[l]}_{s,t,p,q} \equiv \bar{I}^{[l]}_{s,t,p,q}\ .
\end{equation}

This numerical identity of the interaction coefficients may be reified by transcribing it to their definitions
(\ref{eq:III.49a})-(\ref{eq:III.49b}). Indeed with reference to the intermodal potentials~$\tAlpe_{s,t}(r)$
and~$\bAlpe_{s,t}(r)$ (\ref{eq:III.42})-(\ref{eq:III.43}) the interaction coefficients appear as
\begin{subequations}
  \begin{align}
    \label{eq:III.54a}
    \tilde{I}^{[l]}_{s,t,p,q} &=  \Braket{\phile_p\cdot\phile_q|\phile_s\phile_t}\\*
    \label{eq:III.54b}
    \bar{I}^{[l]}_{s,t,p,q} &=   \Braket{\phile_p\cdot\phile_q||\phile_s\phile_t}
  \end{align}
\end{subequations}
where the ``ket-vectors'' are defined through
\begin{subequations}
  \begin{align}
    \label{eq:III.55a}
    \Ket{\phile_s\phile_t} &\doteqdot\aB \int_{r'=r}^\infty dr'\,\phile_s(r')\phile_t(r')\\*
    \label{eq:III.55b}
    \Ket{\Big|  \phile_s\phile_t} &\doteqdot \frac{\aB}{r} \int_{r'=0}^r dr'\,r'\,\phile_s(r')\phile_t(r')\ .
  \end{align}
\end{subequations}
Furthermore the ``bra-vectors'' are acting as the corresponding functionals
\begin{equation}
  \label{eq:III.56}
  \Braket{\phile_p\cdot\phile_q| \ldots  } = \int_{r=0}^\infty dr\,r \phile_p(r) \phile_q(r) \Ket{\ldots}
\end{equation}
Thus in the language of these bracket terms the identity (\ref{eq:III.53}) reads
\begin{equation}
  \label{eq:III.57}
  \Braket{\phile_p\phile_q|\phile_s\phile_t} \equiv \Braket{\phile_p\phile_q||\phile_s\phile_t }\ .
\end{equation}

Concerning a convenient calculation of these interaction matrix elements~$I^{[l]}_{s,t,p,q}$ (\ref{eq:III.48}) one may
resort to the following form
\begin{equation}
  \label{eq:III.58}
    \mathcal{I}^{[l]}_{s,t,p,q} = 2\sum_{n=0}^s \sum_{m=0}^t \sum_{j=0}^p \sum_{k=0}^q \Gamma(4l+n+m+j+k+3) \cdot
  v^{[l]}_{s,n}\, v^{[l]}_{t,m}\, v^{[l]}_{p,j}\, v^{[l]}_{q,k}\, \mathcal{J}^{[l;s,t,p,q]}_{n,m,j,k}
\end{equation}
where the angular integrals~$\mathcal{J}^{[l;s,t,p,q]}_{n,m,j,k}$ are defined through
\begin{equation}
  \label{eq:III.59}
    \mathcal{J}^{[l;s,t,p,q]}_{n,m,j,k}  = \int_0^{\frac{\pi}{4}}  \frac{(\cos\omega)^{2l+n+m} (\sin\omega)^{2l+j+k+1}}
  {\left[\left(\zeta^{[l]}_s +\zeta^{[l]}_t\right)\cos\omega + \left(\zeta^{[l]}_p
        +\zeta^{[l]}_q\right)\sin\omega\right]^{4l+n+m+j+k+3}}\ .
\end{equation}

\vspace{5mm}
\centerline{\emph{\large Zero-Order Approximation}}
\vspace{5mm}

For a first preliminary estimate of the energy spectrum one is curious to see the prediction of the zeroth
order approximation. For this restricted situation one needs only the single-mode potentials~$\ale_s(r)$
(\ref{eq:III.39}). Moreover we are content at the moment with the further specialization to the modes
with~$s=0$. Clearly, this then yields only a certain restricted part of the whole energy spectrum. In order to solve the
corresponding Poisson equations (\ref{eq:III.40}) one may resort to the technique of splitting the wanted
potentials~$\ale_0(r)$ in a short-range part~$\tale_0(r)$ and a long-range part~$\bale_0(r)$ according to
\begin{equation}
  \label{eq:III.60}
  \ale_0(r) = \tale_0(r) + \bale_0(r)
\end{equation}
where the short-range part appears then in the following form,
\begin{equation}
  \label{eq:III.61}
  \tale_0(r) = e^2\int_{r`=r}^\infty dr'\left(\phile_0(r')\right)^2\equiv \frac{e^2}{\aB}\Ket{\left(\phile_0\right)^2}
\end{equation}
and similarly for the long-range part,
\begin{equation}
  \label{eq:III.62}
  \bale_0(r) = \frac{e^2}{r}\int_{r`=0}^r dr' r'\left(\phile_0(r')\right)^2 \equiv \frac{e^2}{\aB}\Ket{\Bigg|\left(\phile_0\right)^2}
\end{equation}
Here the (normalized) single-mode wave functions~$\phile_0(r)$ have already been specified in connection with the
computation of the kinetic coefficients, cf.~(\ref{eq:III.29}); and thus one finds the following results for the
ket-vectors (\ref{eq:III.55a})-(\ref{eq:III.55b}):
\begin{subequations}
  \begin{align}
    \label{eq:III.63a}
    \ket{(\phile_0)^2} &= \frac{e^2}{\aB} \frac{2\zetale_0}{2l+1}\left[\sum_{j=0}^{2l}\frac{1}{j!}\left(2\zetale_0\right)^j
    \left(\frac{r}{\aB}\right)^j\right] \exp{\left(-2\zeta_0^{[l]}\frac{r}{\aB}\right) }\\*
  \label{eq:III.63b}
   \ket{|(\phile_0)^2}  &= \frac{e^2}{r} \left[1-\sum_{j=0}^{2l+1}\frac{1}{j!}\left(2\zetale_0\right)^j
    \left(\frac{r}{\aB}\right)^j\right] \exp{\left(-2\zeta_0^{[l]}\frac{r}{\aB}\right) }\ .
\end{align}
\end{subequations}

Naturally, the splitting (\ref{eq:III.60}) of the single-mode potentials~$\ale_0(r)$ in a short range part~$\tale_0(r)$
(\ref{eq:III.61}) and a long-range part~$\bale_0(r)$ (\ref{eq:III.62}) entails a corresponding splitting of the
zero-order interaction energy
\begin{equation}
  \label{eq:III.64}
  \Eintlesig \Big|_{s=0} \doteqdot  \Eintleo = - \int_0^\infty dr\,r \ale_0(r) \left(\phile_0(r) \right)^2
\end{equation}
in a short-range part~$\tEintleo$, and a long-range part~$\bEintleo$:
\begin{equation}
  \label{eq:III.65}
  \Eintleo = \tEintleo + \bEintleo\ .
\end{equation}
Here, the short-range part is then of course defined through
\begin{equation}
  \label{eq:III.66}
   \tEintleo = -\int_0^\infty dr\,r\, \tale_0(r)\left(\phile_0(r)\right)^2 = -\frac{e^2}{\aB}\,\tIle_{0,0,0,0}\ ,
 \end{equation}
 and analogously for the long-range part
 \begin{equation}
   \label{eq:III.67}
   \bEintleo = -\int_0^\infty dr\,r\, \bale_0(r)\left(\phile_0(r)\right)^2 = -\frac{e^2}{\aB}\,\bIle_{0,0,0,0}\ . 
 \end{equation}
 Both parts are numerically identical, cf.~\textbf{Sect.~IV}
 \begin{equation}
   \label{eq:III.68}
 \tEintleo \equiv  \bEintleo = \frac{1}{2} \Eintleo\ .
\end{equation}
Substituting herein the zero-order potentials~$\tale_0(r)$ (\ref{eq:III.61}) or~$\bale_0(r)$ (\ref{eq:III.62}), resp.,
together with the zero-order wave functions~$\varphi^{[l]}_0(r)$ (\ref{eq:III.29}) yields the interaction energy
 (\ref{eq:III.64}) as
 \begin{equation}
  \label{eq:III.69}
   \begin{split}
  \Eintleo &= -\frac{2e^2}{\aB}\frac{1}{2^{2l}(2l+1)^2\,\Gamma(2l+2)} \sum_{n=0}^{2l}\frac{1}{2^n}\frac{\Gamma(2l+2+n)}{\Gamma(n+1)}\\*
  &\equiv -\frac{2e^2}{\aB}\left(\frac{1}{l+\frac{1}{2}}\right)^2 \left[1-\frac{1}{2^{4l+2}\,\Gamma(2l+1)}
  \sum_{n=0}^{2l+1} 2^n\frac{\Gamma(4l+2-n)}{\Gamma(2l+2-n)}\right]\ .
   \end{split}
\end{equation}
Of course, the second (i.e. negative) part within the bracket is due to the RST interaction potential~$\MAle_0(r)$ whereas
the first (i.e.\ positive) part is nothing else than \emph{twice} the usual one-particle Coulomb interaction
energy~$\Ecoullen$
\begin{equation}
  \label{eq:III.70}
  \Ecoullen = \int_0^\infty dr\,r \left(-\frac{e^2}{r} \right)\left(\phile_0(r) \right)^2\ .
\end{equation}
Combining this with the one-particle kinetic energy~$\Ekinlen$ (\ref{eq:III.32}) yields just the lRST energies~$\ETle$
(\ref{eq:III.17})
\begin{equation}
  \label{eq:III.71}
  \ETles\bigg|_{s=0} \doteqdot \ETleo = \Ekinleo + \Ecoullen = -\frac{e^2}{2\aB}\left(\frac{1}{l+\frac{1}{2}}\right)^2\ .
\end{equation}
This is what one expects when the RST potential~$\MAle(r)$ (\ref{eq:III.7}) is neglected so that only the Coulomb
potential~$(-\frac{e^2}{r})$ remains active in the lRST equation (\ref{eq:III.9}).

The following \textbf{Table~I} presents the corresponding numerical zero-order results for the total RST energy~$\ERleo$:
 \begin{equation}
   \label{eq:III.72}
  E^{[l]}_{\rm R,\sigma} \Big|_{\sigma=0} \doteqdot \ERleo = 2\Ekinlen+ \Eintleo\ .
\end{equation}
\pagebreak
\begin{flushleft}\label{table1}
  \begin{tabular}{|c||c|c|c|c|c|c|}
    \hline
    $l$ & $2\Ekinlen$\,[eV] & $\Eintleo$\,[eV]  & $ \ERleo$\,[eV]  & $\Econv^{[l]}$\,[eV] &
    $\frac{\ERleo-\Econv^{[l+1]}}{|\Econv^{[l+1]}|}[\%]$  \\[-2mm]
      $(=n-1) $  & (\ref{eq:III.32}) & (\ref{eq:III.68}) & (\ref{eq:III.72}) & (?) &  \\
    \hline\hline
0 &  108.84554 & -54.42277 &  54.42277 & -6.80285 & 900 \\ \hline  
1 &  12.09395 & -8.31459 &  3.77936 & -1.70071 & 322 \\ \hline  
2 &  4.35382 & -3.28237 &  1.07145 & -0.75587 & 242 \\ \hline  
3 &  2.22134 & -1.75603 &  0.46531 & -0.42518 & 209 \\ \hline  
4 &  1.34377 & -1.09454 &  0.24923 & -0.27211 & 192 \\ \hline  
5 &  0.89955 & -0.74826 &  0.15129 & -0.18897 & 180 \\ \hline  
6 &  0.64406 & -0.54424 &  0.09982 & -0.13883 & 172 \\ \hline  
7 &  0.48376 & -0.41387 &  0.06989 & -0.10629 & 166 \\ \hline  
8 &  0.37663 & -0.32547 &  0.05116 & -0.08399 & 161 \\ \hline  
9 &  0.30151 & -0.26274 &  0.03877 & -0.06803 & 157 \\ \hline  
10 &  0.24682 & -0.21661 &  0.03021 & -0.05622 & 154 \\ \hline  
20 &  0.06475 & -0.05906 &  0.00569 & -0.01543 & 137 \\ \hline  
30 &  0.02925 & -0.02714 &  0.00211 & -0.00708 & 130 \\ \hline  
40 &  0.01659 & -0.01555 &  0.00104 & -0.00405 & 126 \\ \hline  
50 &  0.01067 & -0.01007 &  0.00060 & -0.00262 & 123 \\ \hline  
  \end{tabular}
\end{flushleft}
\noindent
{\textbf{Table~I}\emph{\large\textbf{\  RST Energies~$\boldsymbol{\ERleo} $ (\ref{eq:III.72}) of Zero-Order
       $\boldsymbol{(\sigma=0}$) } } }

The zero-order predictions~$\ERleo$ are \emph{positive} (4th column) and therefore \emph{physically unacceptable}. The
deviations from the conventional results amount to some hundred percents (last column). In the non-relativistic domain,
binding energies are usually believed to be negative. The reason for such horribly false results as shown here in
\textbf{Table~I} is the zeroth order of approximation. As a matter of course, an efficient approximation procedure will
not start from such an unphysical zeroth order. Rather, by means of a certain physical intuition, one would like to
propose some test wave function ($\Phile_\bullet(r)$, say) which yields the positronium energies in an acceptable
neighbourhood of the conventional results~$\Econv^{(n)}$ (5th column), and one will then use the precedent approximation
scheme for further improvement of those RST results being due to the intuitively chosen test ansatz.

\vspace{5mm}
\centerline{\emph{\large More Realistic Energy Predictions}}
\vspace{5mm}

For some test configuration leading to the desired more realistic (especially negative) predictions we resort now to the
following type of normalized wave functions~$\Phile_\bullet$:
\begin{equation}
  \label{eq:III.73}
  \Phile_\bullet(r) = \frac{1}{\aB}\,\frac{\left(2\zetale_\bullet\right)^{l+1}}{\sqrt{\Gamma(2l+2) }}\,\left(\frac{r}{\aB}\right)^l
  \exp{\left[-\zetale_\bullet\frac{r}{\aB}\right]}\ .
\end{equation}
It remains to be shown whether this variational ansatz does fit or does not fit in our approximation sheme
(\ref{eq:III.19a}), so that the infinitely many expansion coefficients (\ref{eq:III.19b}) are given by
\begin{subequations}
\begin{gather}
  \label{eq:III.74a}
  \overset{\bullet}{g}{}^{[l]}_s = \int_0^\infty dr\, r\, \Phile_\bullet(r) \phile_s(r)\\*
  \label{eq:III.74b}
  \Bigg(\Phile_\bullet(r) = \sum\limits_{s=0}^\infty  \overset{\bullet}{g}{}^{[l]}_s \phile_s(r)  \Bigg)\ .
\end{gather}  
\end{subequations}
At first glance, this ansatz~$\Phile_\bullet(r)$ (\ref{eq:III.73}) appears to be a rather harmless modification of the
zero-order approximation~$\Phile_0(r)$ (\ref{eq:III.28}) which led us to those unrealistic predictions displayed in
\textbf{Table~I}. However, the crucial point here is that the decay rate~$\zetale_0$ of that former
ansatz~$ \Phile_0(r)$ (\ref{eq:III.28}) is modified here to the unspecified decay rate~$\zetale_\bullet$ which
subsequently will be fixed by extremalization of the corresponding energy~$\ERleb$
\begin{equation}
  \label{eq:III.75}
  \frac{d \ERleb(\zetale_\bullet)}{d\zetale_\bullet}\bigg|_{\hzetaleb} = 0
\end{equation}
where~$\hzetaleb$ is the energy extremalizing value of the ansatz parameter~$\zetale_\bullet$. In this way, the
locally extremalized energy~$\hERleb$ is then found as
\begin{equation}
  \label{eq:III.76}
  \hERleb \doteqdot \ERleb \Big|_{\zetale_\bullet = \hzetaleb}
\end{equation}
and is interpreted as the improved energy prediction.

Naturally, for this improvement procedure one has now first to look for the energy~$\ERleb$ as a function of the test
decay rate~$\zetale_\bullet$. According to the prescription (\ref{eq:III.5}), the latter energy is the sum of the
kinetic energy and the interaction energy
\begin{equation}
  \label{eq:III.77}
  \ERleb = 2 \Ekinleb + \Eintleb\ .
\end{equation}
Here, the kinetic energy is found in the form of a quadratic function of the decay rate~$\zetale_\bullet$:
\begin{equation}
  \label{eq:III.78}
  \Ekinleb = \frac{\hbar^2}{2M}\int_0^\infty dr\,r \left[\left(\frac{d\Phile_\bullet(r)}{dr}\right)^2 +
  l^2\left(\frac{\Phile_\bullet}{r} \right)^2 \right] \doteqdot \frac{e^2}{2\aB}\left(\zetale_\bullet\right)^2 \varkappa^{[l]}_\bullet
\end{equation}
with the kinetic coefficient~$\varkappa^{[l]}_\bullet$ being given by
\begin{equation}
  \label{eq:III.79}
  \varkappa^{[l]}_\bullet = 1\ .
\end{equation}
Similarly, the interaction energy~$\Eintleb$ turns out as a linear function of the decay rate~$\zetale_\bullet$
\begin{equation}
  \label{eq:III.80}
  \Eintleb \doteqdot -\int_0^\infty dr\,r\, \Ale_\bullet(r) \left(\Phile_\bullet(r) \right)^2 =
  -\frac{e^2}{\aB}\zetale_\bullet \varepsilon^{[l]}_\bullet
\end{equation}
where the interaction coefficient~$\varepsilon^{[l]}_\bullet$ looks as follows
\begin{equation}
  \label{eq:III.81}
  \varepsilon^{[l]}_\bullet = \frac{2}{l+\frac{1}{2}}\left(1-\frac{1}{2^{4l+2}\Gamma(2l+1) } \sum\limits_{j=0}^{2l+1}
  2^j\cdot \frac{\Gamma(4l+2-j)}{\Gamma(2l+2-j)}\right)\ .
\end{equation}

Thus the total energy~$\ERleb$ becomes
\begin{equation}
  \label{eq:III.82}
  \ERleb = \frac{e^2}{\aB} \left[ \varkappa^{[l]}_\bullet \cdot \left(\zetale_\bullet\right)^2 -
    \varepsilon^{[l]}_\bullet\cdot\zetale_\bullet  \right]\ ,
\end{equation}
and when this is subjected to the extremalization prescription (\ref{eq:III.75}) one gets for the
extremalizing value~$\hzetaleb$ of the variational parameter~$\zetale_\bullet$
\begin{equation}
  \label{eq:III.83}
  \hzetaleb = \frac{ \varepsilon^{[l]}_\bullet}{2\varkappa^{[l]}_\bullet} = \frac{\varepsilon^{[l]}_\bullet}{2}\ ,
\end{equation}
where the interaction coefficient~$\varepsilon^{[l]}_\bullet$ is given by equation (\ref{eq:III.81}). This recasts
the former ansatz (\ref{eq:III.73}) to its energy extremalizing form~$\hPhileb$
\begin{equation}
  \label{eq:III.84}
  \hPhileb(r) = \frac{1}{\aB}\frac{ (\varepsilon^{[l]}_\bullet)^{l+1}}{\sqrt{\Gamma(2l+2)}}\left(\frac{r}{\aB} \right)^l
  \exp\left[-\frac{\varepsilon^{[l]}_\bullet}{2}\frac{r}{\aB} \right]\ .
\end{equation}
Thus the interaction energy~$\Eintleb$ (\ref{eq:III.80}) becomes now for the extremal situation
\begin{equation}
  \label{eq:III.85}
  \hEintleb \doteqdot \Eintleb\Big|_{\zetale_\bullet=\hzetaleb} = -\frac{e^2}{2\aB}\left(\varepsilon^{[l]}_\bullet\right)^2 =
  -2\left(2\hEkinleb\right) 
\end{equation}
and therefore is minus twice the total kinetic energy~$(2\hEkinleb)$
\begin{equation}
  \label{eq:III.86}
  2\hEkinleb = \frac{e^2}{4\aB}\left(\varepsilon^{[l]}_\bullet \right)^2\ .
\end{equation}
This relationship (\ref{eq:III.85}) between the kinetic and interaction energy (viral theorem) will readily receive a
more thorough inspection~\textbf{(Sect.\,V)}. Furthermore, the binding energy~$\hERleb$ (\ref{eq:III.82}) becomes
\begin{equation}
  \label{eq:III.87}
  \hERleb = - \frac{e^2}{4\aB} \left(\varepsilon^{[l]}_\bullet \right)^2\ ,
\end{equation}
cf.~the following \textbf{Table~II}. Amazingly enough, the \emph{ground state} energy~$\hERneb$ does exactly agree with
its conventional counterpart~$E^{(1)}_{\rm conv}$ (\ref{eq:b17})
\begin{equation}
  \label{eq:III.88}
  \hERneb = - \frac{e^2}{4\aB}\left(\varepsilon^{[0]}_\bullet \right)^2 = - \frac{e^2}{4\aB}\equiv E^{(1)}_{\rm conv} =
  -6,80285\, \text{eV}\ .
\end{equation}

\begin{flushleft}\label{table2}
  \begin{tabular}{|c||c|c|c|c|c|c|c|c|}
    \hline
    $l$ & $\hzetaleb$  & $2\hEkinleb$[eV]  & $\hEintleb$[eV]  & $ \hERleb$[eV] & $E^{(n)}_{\rm conv} $ (\ref{eq:b17}) & $\frac{\hERleb-E^{(n)}_{\rm conv} }{E^{(n)}_{\rm conv} }$\\[-0.5mm]
              &  (\ref{eq:III.83}) &  (\ref{eq:III.86}) &  (\ref{eq:III.85}) & (\ref{eq:III.87}) & $(n=l+1)$  & \%  \\
    \hline\hline
0 &  0.50000 & 6.80285 &  -13.60569 & -6.80285 & -6.80285 & 0\\ \hline  
1 &  0.22917 & 1.42907 &  -2.85814 & -1.42907 & -1.70071 & -16\\ \hline  
2 &  0.15078 & 0.61865 &  -1.23730 & -0.61865 & -0.75587 & -18\\ \hline  
3 &  0.11293 & 0.34705 &  -0.69409 & -0.34705 & -0.42518 & -18\\ \hline  
4 &  0.09050 & 0.22288 &  -0.44577 & -0.22288 & -0.27211 & -18\\ \hline  
5 &  0.07562 & 0.15560 &  -0.31120 & -0.15560 & -0.18897 & -18\\ \hline  
6 &  0.06500 & 0.11497 &  -0.22995 & -0.11497 & -0.13883 & -17\\ \hline  
7 &  0.05704 & 0.08852 &  -0.17704 & -0.08852 & -0.10629 & -17\\ \hline  
8 &  0.05083 & 0.07031 &  -0.14063 & -0.07031 & -0.08399 & -16\\ \hline  
9 &  0.04586 & 0.05724 &  -0.11448 & -0.05724 & -0.06803 & -16\\ \hline  
10 &  0.04179 & 0.04752 &  -0.09505 & -0.04752 & -0.05622 & -15\\ \hline  
20 &  0.02225 & 0.01347 &  -0.02694 & -0.01347 & -0.01543 & -13\\ \hline  
30 &  0.01521 & 0.00630 &  -0.01259 & -0.00630 & -0.00708 & -11\\ \hline  
40 &  0.01157 & 0.00364 &  -0.00729 & -0.00364 & -0.00405 & -10\\ \hline  
50 &  0.00935 & 0.00238 &  -0.00475 & -0.00238 & -0.00262 & -9\\ \hline  
  \end{tabular}
\end{flushleft}
\noindent
{\textbf{Table~II}\emph{\large\textbf{\  RST Energy Predictions~$\boldsymbol{\hERleb} $ (\ref{eq:III.87}) } } }
\begin{quotation}
  In contrast to the naive zero-order approximation~$\Phile_0(r)$ (\ref{eq:III.28}), cf.\ \mbox{\textbf{Table~I}}, the
  optimized variational ansatz~$\hPhileb(r)$ (\ref{eq:III.84}) brings the corresponding energy
  predictions~$\hERleb$ (fifth column) in an acceptable vicinity to the conventional and experimental results: some ten
  percent of deviation, last column, in place of the some hundred percents of deviation in \textbf{Table~I}.
\end{quotation}
A striking effect occurs here with respect to the boundary conditions: since the RST potential~$\Ale(r)$ is required to
asymptotically approach the Coulomb potential, cf.~(\ref{eq:III.8}), the RST equation (\ref{eq:II.18}) asymptotically
degenerates there out to the lRST equation (\ref{eq:III.9}). This might one tempt to suppose that the exact
solution~$\Phile(r)$ should asymptotically approach one of the solutions of the lRST equation (\ref{eq:III.9}). But the
present results of \textbf{Table~I} and \textbf{Table~II} point to the opposite direction: Though the zero-order
approximation, cf.~(\ref{eq:III.28}), does agree \emph{everywhere} (not only at infinity~$r\to\infty$) with a lRST
solution~$\phile_0(r)$, the corresponding predictions (\textbf{Table~I}) are horribly wrong. On the other hand, the
energy-lowering test ansatz~$\hPhileb$ (\ref{eq:III.84}) does asymptotically~$(r\to\infty)$ not agree with some lRST
solution~$\phile_s(r)$ (\ref{eq:III.10}) because the decay rate~$\hzetaleb$ (\ref{eq:III.81}) does not agree with one of
the lRST decay rates~$\zetale_s$ (\ref{eq:III.11}). And nevertheless the predictions due to that wave
function~$\hPhileb(r)$ are much more realistic (\textbf{Table~II}) than those due to the zero-order approximation
(\textbf{Table~I}). For~$l=0$ the present energy prediction~$\hERleb$ does even agree exactly with the conventional
prediction (first line of the table). Thus it appears that the relationship between the kinetic and interaction energy,
i.e.~the ``virial theorem'' (\ref{eq:III.85}), is more relevant than the boundary conditions~$(r\to\infty)$ when one
looks for a test ansatz as realistic as possible.

\vspace{5mm}
\centerline{\emph{\large Incomplete Orthonormal Basis System~$(l=0)$}}
\vspace{5mm}

The precedent energy predictions~$\hERleb$ of \textbf{Table~II}, as acceptable as they may appear within the framework
of a a first estimate, are actually not obtained by application of our approximation formalism but they are the result
of a more or less fortunate trial ansatz for the wave function, see equation (\ref{eq:III.84}). However, those energy
predictions~$\hERleb$ may serve now as a kind of test case for our approximation technique; namely in the sense that one
considers that optimized variational ansatz~$\hPhileb(r)$ (\ref{eq:III.84}), presumably not being too far away from the
exact solution, as a \emph{model wave function} to be expanded in terms of our basis systems~$\{\phile_s(r)\}$
(\ref{eq:III.10}) up to a certain approximation order~$\sigma$. The corresponding approximative model energies
($\ERlesb$, say) can then be judged with respect to their approximation quality by comparison to the true model
energies~$\hERleb$ of \textbf{Table~II}. If it turns out that, with increasing order~$\sigma$, those approximative
energies~$\ERlesb$ come closer and closer to the \emph{true} model energies~$\hERleb$ of \textbf{Table II} then one may
feel legitimated to apply the proposed approximation technique also to the search for the exact energy
eigenvalues~$\ERle$ of our RST eigenvalue problem. Thus the question, to be clarified, is in mathematical terms: whether
(or not) that optimized variational ansatz~$\hPhileb(r)$ (\ref{eq:III.84}) is an element of the Hilbert
space~$\mathcal{H}^{[l]}$ being spanned by the lRST eigenfunctions $\phile_s(r)\,\\(0\le s\le\infty)$. Simultaneously one gets
an estimate of how many orders are necessary for obtaining a satisfying approximation result for the true RST
energy eigenvalues~$\ERle$.

Naturally, the crucial feature of any approximation technique concerns the question of its convergence towards the true
result. There are various aspects of the convergence phenomenon but the most important one refers to its
\emph{completeness}. For our present situation this hints at the problem whether \emph{any} bound wave
function~$\Phile(r)$ can be expanded in terms of the corresponding orthonormal basis system~$\{\phile_s(r)\}$
(\ref{eq:III.10}). As a matter of course, one does not want to resort to the use of an incomplete basis system for the
approximation formalism. Therefore it is important to clarify whether (or not) the orthonormal basis
systems~$\{\phile_s(r)\}$ are complete. However we readily demonstrate that the basis system~$\{\varphi^{[0]}_s(r)\}$
due to the lRST groundstate~$l=0$ is \emph{incomplete}. As a consequence, not even such a simple model wave function
as~$\hPhineb$ (\ref{eq:III.84}) can be expanded in terms of the basis functions~$\varphi^{[0]}_s(r)$ as claimed by our
approximation proposal (\ref{eq:III.19a})-(\ref{eq:III.19b}). This fact may be readily verified as follows.

Restricting ourselves to the groundstate~$(l=0)$, the starting point is the tentative expansion of our selected model
wave function~$\hPhileb(r)$ (\ref{eq:III.84}) for~$l=0$
\begin{equation}
  \label{eq:III.89}
  \hPhineb(r) = \frac{1}{\aB}\exp\left(-\frac{1}{2}\frac{r}{\aB}\right)\ ,  
\end{equation}
in terms of the basis set~$\{\varphi^{[0]}_s(r)\}$ (\ref{eq:III.10}):
\begin{equation}
  \label{eq:III.90}
  \hPhinebs(r) = \sum_{s=0}^\sigma \overset{\bullet}{\mathfrak{g}}{}^{[0]}_{\sigma,s}\, \varphi^{[0]}_s(r)\ .
\end{equation}
Here the \emph{renormalized} expansion coefficients~$\overset{\bullet}{\mathfrak{g}}{}^{[0]}_{\sigma,s}$ (\ref{eq:III.21b}) are
due to the \emph{original} coefficients~$\overset{\bullet}{g}{}^{[0]}_s$ (\ref{eq:III.19b})
\begin{subequations}
\begin{gather}
  \label{eq:III.91a}
  \overset{\bullet}{g}{}^{[0]}_s = \int_0^\infty dr\,r \hPhineb(r)\varphi^{[0]}_s(r)\\*
  \label{eq:III.91b}  
  \left(\text{renormalized form} \ \overset{\bullet}{\mathfrak{g}}{}_{\sigma,s}^{[0]} =
    \frac{\overset{\bullet}{g}{}^{[0]}_s}{\sqrt{\sum\limits_{t=0}^\sigma\left(\overset{\bullet}{g}{}^{[0]}_t \right)^2}
    } \right)\ .
\end{gather}
\end{subequations}
A simple calculation yields here
\begin{equation}
  \label{eq:III.92}
  \overset{\bullet}{g}{}^{[0]}_s = 16\,\frac{2s+1}{(2s+5)^2}
  \frac{\ds\sum_{n=0}^s (-1)^n \ds\frac{n+1}{n!(s-n)!}\left(\frac{8}{2s+5}\right)^n}
  {\left[ \ds \sum_{j,k=0}^s\frac{(-1)^{j+k}}{(j!)^2(k!)^2}\frac{(j+k+1)!}{(s-j)!(s-k)!}\right]^{\frac{1}{2}}}\ ,
\end{equation}
and consequently the corresponding \emph{renormalized} expansion
coefficients~$\overset{\bullet}{\mathfrak{g}}{}_{\sigma,s}^{[0]}$ may be specified as shown in the following numerical
list:

\begin{flushleft}\label{table3}
  \begin{tabular}{|c||c|c|c|c|c|c|c|}
    \hline
    $\sigma$ & $\overset{\bullet}{\mathfrak{g}}{}^{[0]}_{\sigma,0}$ &$ \overset{\bullet}{\mathfrak{g}}{}^{[0]}_{\sigma,1}$
    &$\overset{\bullet}{\mathfrak{g}}{}^{[0]}_{\sigma,2} $ &$ \overset{\bullet}{\mathfrak{g}}{}^{[0]}_{\sigma,3}$ &$ \overset{\bullet}{\mathfrak{g}}{}^{[0]}_{\sigma,4}$ &$\overset{\bullet}{\mathfrak{g}}{}^{[0]}_{\sigma,5}$ & $\overset{\bullet}{\mathfrak{g}}{}^{[0]}_{\sigma,6}$\\
\hline\hline
0  & 1.00000   & -  & -  & -  & -  & -  & - \\ 
1  & 0.66069   & -0.75066   & -  & -  & -  & -  & - \\ 
2  & 0.65834   & -0.74800   & -0.08414   & -  & -  & -  & - \\ 
3  & 0.65749   & -0.74703   & -0.08403   & -0.05104   & -  & -  & - \\ 
4  & 0.65710   & -0.74658   & -0.08398   & -0.05101   & -0.03446   & -  & - \\ 
5  & 0.65689   & -0.74634   & -0.08395   & -0.05099   & -0.03445   & -0.02526   & - \\ 
6  & 0.65676   & -0.74620   & -0.08394   & -0.05098   & -0.03444   & -0.02525   & -0.01954  \\
$\vdots$&$\vdots$ &$\vdots$ &$\vdots$ &$\vdots$ &$\vdots$ &$\vdots$ &$\vdots$ \\    
$\infty$   & 0.64000   & -0.72716   & -0.08179   & -0.04968   & -0.03356   & -0.02461   & -0.01904  \\
\hline
\end{tabular}
\end{flushleft}
{\textbf{Table~III}} \emph{\large{\textbf{\ Renormalized Expansion Coefficients $\boldsymbol{\overset{\bullet}{\mathfrak{g}}{}^{[0]}_{\sigma,s}}$ (\ref{eq:III.91b})}} }

The renormalized expansion coefficients $\overset{\bullet}{\mathfrak{g}}{}^{[0]}_{\sigma,s}$ must obey the limit relation\\
$\lim\limits_{\sigma\to\infty}\overset{\bullet}{\mathfrak{g}}{}^{[0]}_{\sigma,s} = \overset{\bullet}{g}{}^{[0]}_s$, see
last line. With these expansion coefficients the right-hand side of equation (\ref{eq:III.90}) is
definitively fixed but does not even approximately agree with the model function~$\hPhineb$ on the left-hand side!
The subsequent \textbf{Fig.~1} presents a graph of this discrepancy due to the low-order approximations $\sigma=0,1,3,6$.
\begin{flushleft}
  \label{figur1}
\includegraphics[height=15cm,width=15cm]{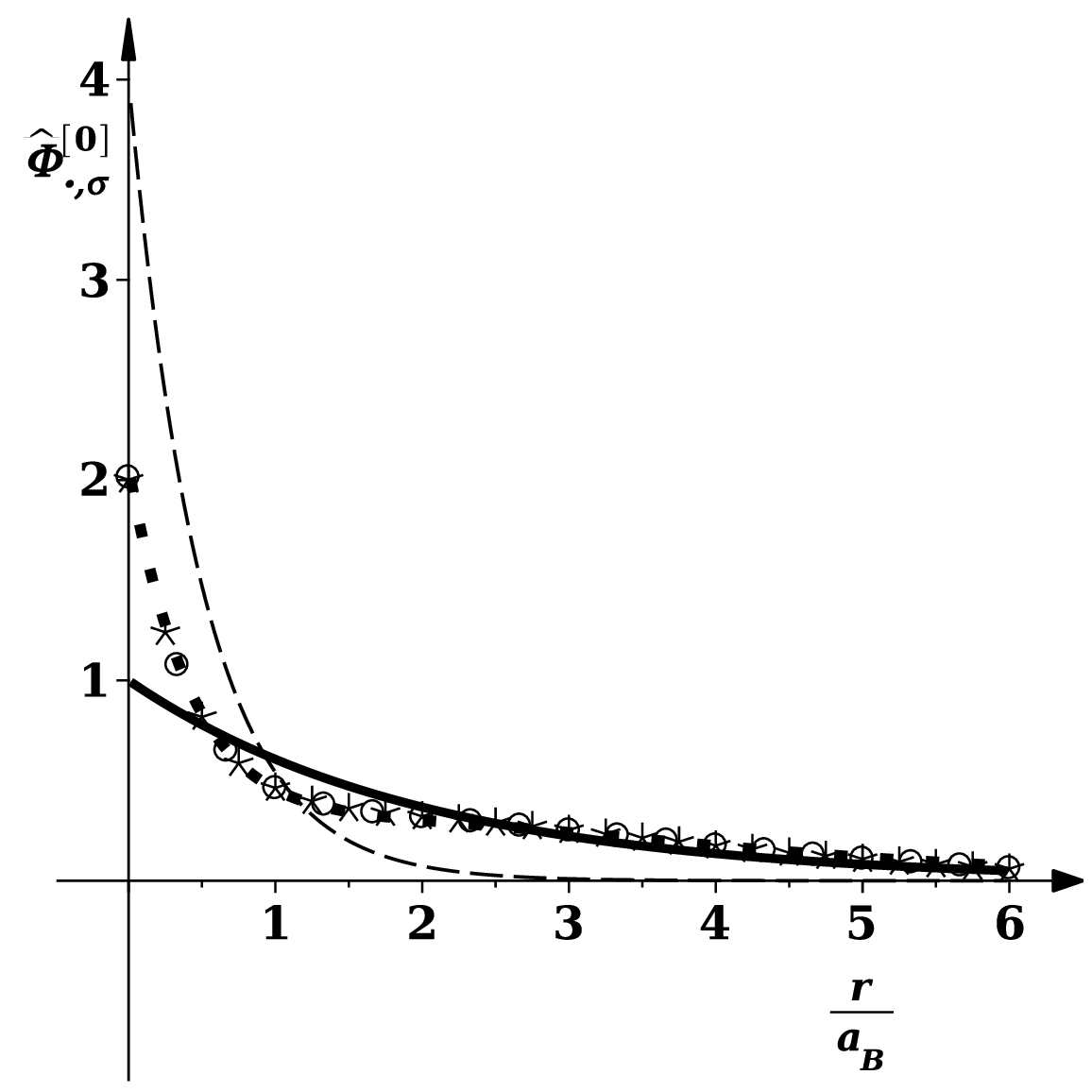}  
\end{flushleft}
{\large{\textbf{Fig.~1}} {\large\textbf{\ Low-Order Approximations~$\boldsymbol{\widehat{\Phi}^{[0]}_{\bullet,\sigma}(r)}$ (\ref{eq:III.90})}}}

$\boldsymbol{\sigma=0}$: broken line $\boldsymbol{---}$,~$\boldsymbol{\sigma=1}$: ${\small \blacksquare\blacksquare\blacksquare}$,
$\boldsymbol{\sigma=3}:$$\boldsymbol{\circ\circ\circ}$,~$\boldsymbol{\sigma=6}$: $\star\star\star$.

A peculiarity here is that already these lowest-order approximations come astonishingly close to the model
curve~$\widehat{\Phi}^{[0]}_{\bullet}(r)$ (\ref{eq:III.89}), \textbf{solid line}, but \emph{only in the outer region}
$r\gtrsim 2\aB$ where they are practically indistinguishable from the model curve which itself is
the proper goal of the approximation procedure. On the other hand, in the central region
$(r\lesssim 2\aB)$ the approximations seem to tend rapidly to some limit curve
$\widehat{\Phi}^{[0]}_{\bullet,\infty}(r)$ which however is \emph{not identical} to the model curve (solid line):
\begin{equation}
  \label{eq:III.93}
  \lim_{\sigma\to\infty} \widehat{\Phi}^{[0]}_{\bullet,\sigma}(r) \doteqdot \widehat{\Phi}^{[0]}_{\bullet,\infty}(r) =
  \sum_{s=0}^\infty \overset{\bullet}{g}{}^{[0]}_s \varphi^{[0]}_s(r)  \not\equiv
  \widehat{\Phi}^{[0]}_{\bullet}(r)\ .
\end{equation}
For a rough quantification of this peculiarity it may be sufficient to consider only the special values of the approximative
curves at the origin~$(r=0)$, i.e.\ $\hPhinebs(r) \Big|_{r=0}\doteqdot \hPhinebs(0)$
  \begin{equation}
    \label{eq:III.94}
    \hPhinebs(0) = \frac{1}{\aB}\sum_{s=0}^\sigma\overset{\bullet}{\mathfrak{g}}{}^{[0]}_{\sigma,s}\, v^{[0]}_{s,0}\ ,
  \end{equation}
  see the following compilation:
\begin{flushleft}\label{table4}
  \begin{tabular}{|c||c|c|c|c|c|c|c|}
    \hline
    $\sigma$ & $0$ &$1$ &$2$ &$3$ &$4$ &$5$ &$6$\\
    \hline\hline
    $\aB\hPhinebs(0)$&4,0000 &2,0649 &2,0274 &2,0138 &2,0045 &2,0041 & 2,0030\\
    \hline
  \end{tabular}
\end{flushleft}
\vspace{\lineskip}
{\textbf{Table~IV}}\ \emph{\large{\textbf{Center (r=0) Values (\ref{eq:III.94}) of the Low-Order \\ \phantom{Table .} Approximations} (\textbf{\ref{eq:III.90}})}}

Obviously, instead of tending to the true value~$\aB\hPhineb(0)=1$ due to the model curve~$\hPhineb(r)$
(\ref{eq:III.89}), the center values of the approximative curves (\ref{eq:III.90}) do tend (for increasing order~$\sigma$)
to the double value~$\aB\hPhinebs(0)\Rightarrow 2$. Thus the proposed model groundstate~$\hPhineb(r)$ does not turn out
as an element of the Hilbert Space~$\cal{H}^{[\sigma]}$. But, as we shall subsequently see, this deficiency is emerging mainly
for the groundstate~$(l=0)$.

In order to further clarify the singular situation for the groundstate, we have to reexamine our orthonormal basis
system~$\phile_s(r)$ (\ref{eq:III.10}). Obviously, it is \emph{not possible} to decompose our model wave function~$\hPhineb(r)$
(\ref{eq:III.89}) with respect to that basis system~$\{\varphi^{[0]}_s(r)\}$; or in other words, this orthonormal basis
system is \emph{not complete}. A complete system~$\{\varphi^{[l]}_s(r)\}$ for the set of localized field configurations
$\{\Phi(r) \}$ would generate a certain radial delta function~$\Delta^{[l]}(r,r')$
\begin{equation}
  \label{eq:III.95}
  \Delta^{[l]}(r,r') = \sum_{s=0}^\infty \phile_s(r)\phile_s(r')
\end{equation}
with the following properties
\begin{subequations}
  \begin{align}
      \label{eq:III.96a}
    &\Delta^{[l]}(r,r') = 0\ \ \text{for}\ \ r'\neq r\\*
  \label{eq:III.96b}    
    &\int_0^\infty dr'\,r' \Delta^{[l]}(r,r') = 1\ .
  \end{align}
\end{subequations}
In this case, the model wave function~$\hPhineb(r)$ would be reproduced by the "unity operator''~$\Delta^{[0]}(r,r')$
(\ref{eq:III.95}) in the form
\begin{equation}
  \label{eq:III.97}
  \int_0^\infty dr'\,r'\, \Delta^{[0]}(r,r')\, \hPhineb(r') \equiv \hPhineb(r)\ ,
\end{equation}
and its unnormalized~$\sigma$-th approximation~$\hPhinebs(r)$ would appear as
\begin{equation}
  \label{eq:III.98}
  \hPhinebs(r) = \int_0^\infty dr'\,r'\,\mathbb{P}^{[0]}_\sigma(r,r') \,\hPhineb(r')
\end{equation}
with the projector~$\mathbb{P}^{[0]}_\sigma(r,r')$ being defined by
\begin{equation}
  \label{eq:III.99}
  \mathbb{P}^{[0]}_\sigma(r,r') = \sum_{s=0}^\sigma \varphi^{[0]}_s(r)  \varphi^{[0]}_s(r')\ .
\end{equation}
The actual \emph{incompleteness} of our basis system~$\{\varphi^{[0]}_s(r)\}$ may now be expressed by
the fact that the limit of the projector~$\mathbb{P}^{[0]}_\sigma(r,r')$ does not agree with the delta function
$\Delta^{[0]}(r,r')$ (\ref{eq:III.96b})
\begin{equation}
  \label{eq:III.100}
  \lim_{\sigma\to\infty} \mathbb{P}^{[0]}_\sigma(r,r') \neq \Delta^{[0]}(r,r')\ ,
\end{equation}
see the graphical representation by \textbf{Fig.\,2} below.
\begin{flushleft}
  \label{figur2}
  \includegraphics[height=15cm,width=15cm]{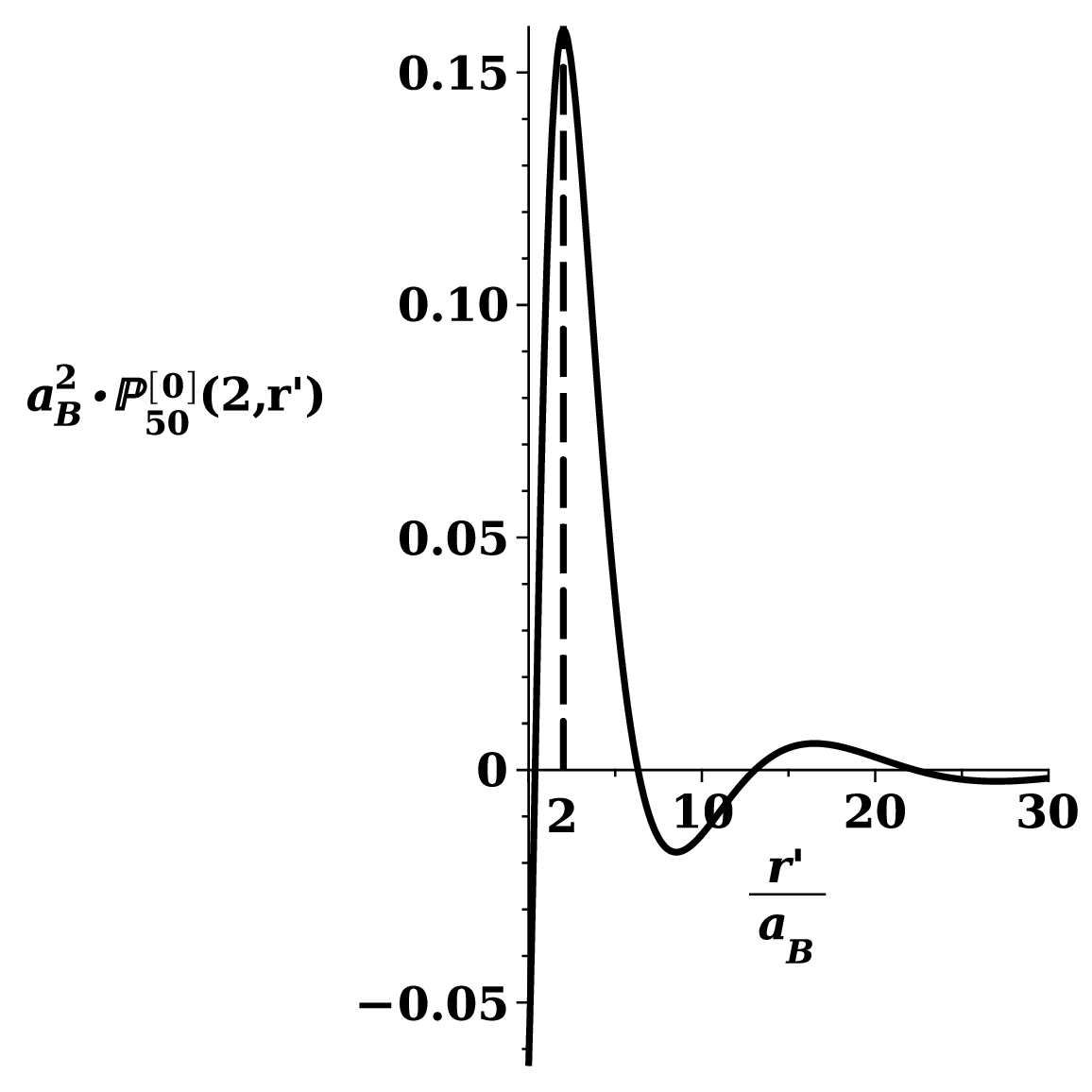}  
\end{flushleft}
{\large{\textbf{Fig.~2}} {\large\textbf{\ Projector~$\boldsymbol{ \mathbb{P}^{[0]}_\sigma(r,r') }$ (\ref{eq:III.99})
      for $\boldsymbol{r=2,\sigma=50}$  }}}

Though the projector~$\mathbb{P}^{[0]}_{\sigma}(r,r')$ (\ref{eq:III.99}) has its maximum properly
at~$r'=r\, \\(\text{here}\,r=2,\sigma=50)$, it does not develop the required form of a radial delta function of the type
(\ref{eq:III.96a})-(\ref{eq:III.96b}). Namely, for~$r' > r$ there remain non-vanishing oscillations even for large
values of the approximation order~$\sigma$ (here~$\sigma=50$) whereas the correct delta
function~$\Delta^{[0]}(r,r')\Big|_{r\neq r'}$ is required to vanish cf.~(\ref{eq:III.96a}). Furthermore it is true, the
maximum of the projector~$\mathbb{P}^{[0]}_\sigma(r,r')$ does correctly occur at~$r'=r \,(\Rightarrow 2\aB)$ but this
maximum does not become infinitely large for increasing~$\sigma$ as is required for satisfying the condition
(\ref{eq:III.96b}) under the prescription (\ref{eq:III.96a}). This may be seen by looking at that maximal value for
increasing approximation order~$\sigma$, \textbf{Table~V}:
  \begin{equation}
    \label{eq:III.101}
    \mathbb{P}^{[0]}_\sigma(r,r')\Big|_{r'=r=2} = \sum_{s=0}^\sigma\left(\varphi^{[0]}_s(2) \right)^2\ .
  \end{equation}
  \begin{flushleft}\label{table5}
  \begin{tabular}{|c||c|c|c|c|c|c|}
    \hline
    $\sigma$ & 0 & 5 & 10 & 20 & 30 \\
    \hline\hline
    $\aB^2 \mathbb{P}^{[0]}_{\sigma}(r',r) $ & 5.36740e-03  & 1.54770e-01  & 1.57849e-01    & 1.58795e-01  & 1.58989e-01  \\
     for $r'=r\,(\Rightarrow 2)$ & & & & &\\
    \hline
    \end{tabular}
\end{flushleft}
{\textbf{Table~V}}\ \ \emph{\large{\textbf{Maximum (\ref{eq:III.101}) of the Projector
      $\boldsymbol{\mathbb{P}^{[0]}_\sigma(r,r')\Big|_{r'=r\,(\Rightarrow 2\aB)}}$} }}

Finally, concerning the approximate RST energy~$\ERlesb$ due to the corresponding approximations~$\hPhilebs(r)$
(\ref{eq:III.90}) of the model wave function~$\hPhileb(r)$ (\ref{eq:III.89}), this object emerges as the sum of two
contributions, cf.~(\ref{eq:III.5})
\begin{equation}
  \label{eq:III.102}
  \ERlesb = 2\Ekinlebs+\Eintlebs
\end{equation}
Here the kinetic part is given for~$l=0$ by (cf.~(\ref{eq:III.26})
\begin{equation}
  \label{eq:III.103}
   \Ekinoebs =  \sum_{s=0}^\sigma \left(\fgsibsoe\right)^2 \EToes + \frac{e^2}{\aB} \sum_{s,t=0}^\sigma
  \Kstoe\, \fgsibsoe\, \fgsibtoe\ .
\end{equation}
and the interaction part by (cf.~(\ref{eq:III.46}))
\begin{equation}
  \label{eq:III.104}
  \Eintoebsig = - \frac{e^2}{\aB}  \sum_{s,t,p,q=0}^\sigma I^{[0]}_{s,t,p,q}\, \fgsibsoe\, \fgsibtoe\, \fgsibpoe\,
  \fgsibqoe\ .
\end{equation}
The resulting RST energies~$\ERoesb$ (\ref{eq:III.102}) are displayed in the subsequent
\textbf{Table~VI}.
\begin{flushleft}\label{table6}
  \begin{tabular}{|c||c|c|c|c|c|c|c|}
    \hline
    $\sigma\Rightarrow$ & &  & &  &  &  \\[-4mm]
     & $0$ & $1$ & $2$ & $3$ & $4$ & $5$  \\[-4mm]
    $\Elenbs \Downarrow$ &  &  &  &  &  &    \\
    \hline\hline
    \parbox{0.13\linewidth}{\vspace{1mm}$2\Ekinoebs$[eV]\vspace{-1mm} (\ref{eq:III.103})} & 108.84554 & 23.160025  & 22.230511 &21.89300  &21.738034 &21.654355   \\[5.5mm]
    \parbox{0.13\linewidth}{$\Eintoebsig $[eV]\vspace{-1mm}  (\ref{eq:III.104})} & -54.42277 &-13.351767 &-13.417450  &-13.43306  &-13.439578 & -13.44296  \\[5.5mm]
    \parbox{0.13\linewidth}{$\ERoesb$[eV]\vspace{-1mm}  (\ref{eq:III.102})} & 54.42277 &9.8082573  &8.813060  &8.45994 &8.29845  &8.21139 \\
\hline
  \end{tabular}
 \end{flushleft}
 {\textbf{Table~VI}}  \emph{\large{\textbf{\ Energy (\ref{eq:III.102}) due to the Model Wave Function $\hPhineb(r)$\\
      \phantom{Table. } (\ref{eq:III.90}) in the $\boldsymbol{\sigma-}$th Approximation Order } }}

The ``model energy'' $\ERoesb$ (\ref{eq:III.102}), third line, is the sum of the kinetic part $\Ekinoebs$ and the
interaction part $\Eintoebsig$. Since the~$\sigma$-th approximation~$\hPhinebs$ (\ref{eq:III.90}) of the model wave
function~$\hPhineb(r)$ (\ref{eq:III.84}) rapidly converges to some limit wave function
$\widehat{\Phi}^{[0]}_{\bullet,\infty}(r)$ (\ref{eq:III.93}) which however is \emph{not} identical to the original model
wave function~$\hPhineb(r)$, the \emph{approximative} model energies~$\ERoesb$ (\ref{eq:III.102}) do not tend to the
true model energy \mbox{$\hERneb=-6,80285$\,[eV].} Rather, the limit value is found in the range of 8\,[eV], third line
of the above table. Thus, the deviations
 \begin{equation}
   \label{eq:III.105}
   \Delta \ERoesb = \frac{(\ERoesb - \hERneb)}{\hERneb}
 \end{equation}
 amount to some hundred percents. (The first column~$\sigma=0$ of \textbf{Table VI} agrees of course with the first line
 of \textbf{Table~I} because the zero-order approximation is the same in both cases.)  Thus, as a consequence of the
 incompleteness of the groundstate basis system~$\{ \varphi^{[0]}_s(r)\}$, our approximation scheme cannot be applied to
 the groundstate~$(l=0)$. Naturally, this yields sufficient motivation to study now the analogous situation for the
 excited states~$(l=1,2,3\ldots)$.  
 \pagebreak
 
\centerline{\emph{\large Almost Complete Orthonormal Systems~$(l\ge 1)$}}

The undesired effect of incompleteness of the precedent basis system~$\{\varphi_s^{[0]}(r)\}$ for~$l=0$ becomes weakened
for the higher-order basis systems~$\varphi^{[l]}_s(r)\,(l=1,2,3\ldots)$, so that these ``almost complete'' systems
become appropriate for our goal of the approximate calculation of the positronium energy spectrum. For the simplest
demonstration of this welcome phenomenon, one first considers the case with~$l=1$ where the corresponding model wave
functions~$\hPhiIebs$ are deduced from the general case (\ref{eq:III.84}) as
\begin{equation}
  \label{eq:III.106}
    \hPhiIebs(r) = \frac{1}{\aB}\frac{ (\varepsilon^{[1]}_\bullet)^{2}}{\sqrt{6}}\left(\frac{r}{\aB} \right)
  \exp\left[-\frac{\varepsilon^{[1]}_\bullet}{2}\frac{r}{\aB} \right]\ .
\end{equation}
with the interaction coefficient~$\varepsilon^{[1]}_\bullet$ (\ref{eq:III.81}) being found as
\begin{equation}
  \label{eq:III.107}
  \varepsilon^{[1]}_\bullet = \frac{11}{24}\ .
\end{equation}

The further elaboration follows closely the precedent case with~$l=0$, i.e.\ one computes the~$l=1$
version~$\overset{\bullet}{g}{}^{[1]}_s$ of the~$l=0$ expansion coefficients~$\overset{\bullet}{g}{}^{[0]}_s$
(\ref{eq:III.91a})
\begin{subequations}
  \begin{gather}
  \label{eq:III.108a}
  \overset{\bullet}{g}{}^{[1]}_s = \int_0^\infty dr\,r\, \hPhiIneb(r)\varphi^{[1]}_s(r)\\*
  \label{eq:III.108b}
  \left(\text{renormalized form} \ \overset{\bullet}{\mathfrak{g}}{}_{\sigma,s}^{[1]} =
    \frac{\overset{\bullet}{g}{}^{[1]}_s}{\sqrt{\sum\limits_{t=0}^\sigma\left(\overset{\bullet}{g}{}^{[1]}_t \right)^2}
    } \right)\ ,
\end{gather}
\end{subequations}
and then one finds the corresponding renormalized versions~$\overset{\bullet}{\mathfrak{g}}{}^{[1]}_{\sigma,s}$ as displayed
by the following analogue of \textbf{Table~VII}:

\begin{flushleft}\label{table7}
  \begin{tabular}{|c||c|c|c|c|c|c|c|}
    \hline
    $\sigma$ & $\overset{\bullet}{\mathfrak{g}}{}^{[1]}_{\sigma,0}$ &$ \overset{\bullet}{\mathfrak{g}}{}^{[1]}_{\sigma,1}$
    &$\overset{\bullet}{\mathfrak{g}}{}^{[1]}_{\sigma,2} $ &$ \overset{\bullet}{\mathfrak{g}}{}^{[1]}_{\sigma,3}$ &$ \overset{\bullet}{\mathfrak{g}}{}^{[1]}_{\sigma,4}$ &$\overset{\bullet}{\mathfrak{g}}{}^{[1]}_{\sigma,5}$ & $\overset{\bullet}{\mathfrak{g}}{}^{[1]}_{\sigma,6}$\\
\hline\hline
0  & 1.00000   & -  & -  & -  & -  & -  & - \\ 
1  & 0.58667   & -0.80983   & -  & -  & -  & -  & - \\ 
2  & 0.58037   & -0.80113   & 0.14618   & -  & -  & -  & - \\ 
3  & 0.58037   & -0.80113   & 0.14618   & -0.00042   & -  & -  & - \\ 
4  & 0.58037   & -0.80112   & 0.14618   & -0.00042   & -0.00321 & -  & - \\ 
5  & 0.58036   & -0.80112   & 0.14618   & -0.00042   & -0.00321 & -0.00348 & - \\ 
6  & 0.58036   & -0.80111   & 0.14618   & -0.00042   & -0.00321 & -0.00348 & -0.00319  \\
$\infty$  & 0.57987   & -0.80043   & 0.14605   & -0.00041   & -0.00320 & -0.00347 & -0.00319 \\    
\hline
\end{tabular}
\end{flushleft}
{\textbf{Table~VII}} \emph{\large{\textbf{Renormalized Expansion Coefficients $\boldsymbol{\overset{\bullet}{\mathfrak{g}}{}^{[1]}_{\sigma,s}}$ (\ref{eq:III.108b})}} }

By means of these coefficients one may again built up the~$\sigma-$th approximations~$\hPhiIebs$ of the model
function~$\hPhiIneb(r)$ according to
\begin{equation}
  \label{eq:III.109}
  \hPhiIebs(r) = \sum^\sigma_{s=0} \overset{\bullet}{\mathfrak{g}}{}^{[1]}_{\sigma,s}\varphi^{[1]}_s(r)\ ,
\end{equation}
see the following \textbf{Fig.~3}:

\label{figur3}
\includegraphics[height=15cm,width=15cm]{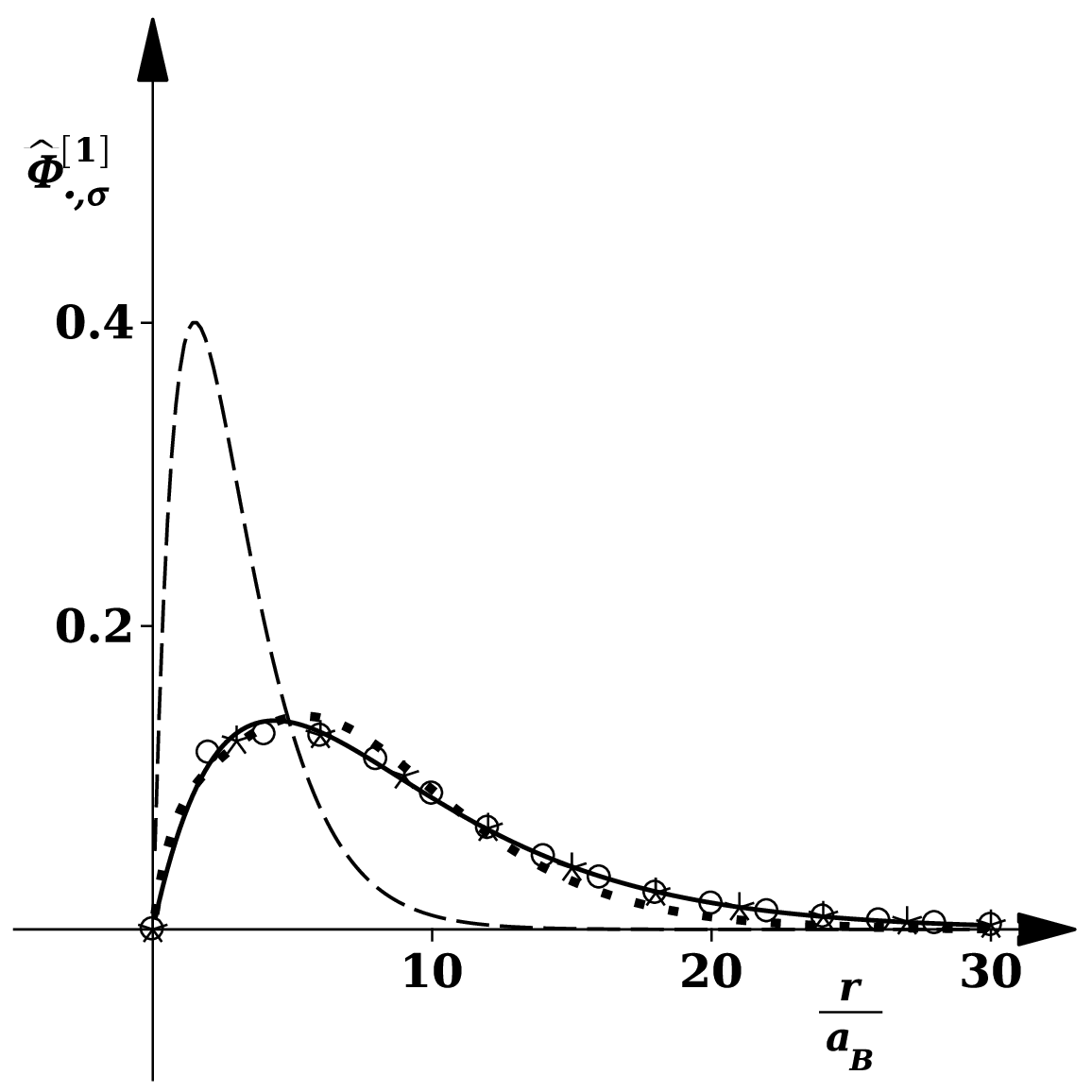}

{ \large{\textbf{Fig.~3}} {\large\textbf{\ Low-Order Approximations~$\boldsymbol{\widehat{\Phi}^{[1]}_{\bullet,\sigma}(r)}$ (\ref{eq:III.109})}}}

$\boldsymbol{\sigma=0}$: broken line $\boldsymbol{---}$,~$\boldsymbol{\sigma=1}$: ${\mathsmaller \blacksquare\mathsmaller\blacksquare\mathsmaller\blacksquare}$,
$\boldsymbol{\sigma=3}:$$\boldsymbol{\circ\circ\circ}$,~$\boldsymbol{\sigma=6}$: $\star\star\star$.

\noindent
In contrast to the precedent case~$l=0$ ({\bf Fig.~1}) the degree of approximation is here $(l=1)$ much more better,
i.e.\ for order $\sigma \geq 3$ the approximative curves~$\hPhiIebs$ do practically coincide with the model
curve~$\hPhiIneb(r)$ solid line. This endows the higher basis system~$\varphi^{[l]}_s(r),\,l \geq 1$ with a kind of
"almost completeness". In view of the close neighbourhood of the precedent approximative curves~$\hPhiIebs(r)$
(\ref{eq:III.109}) and the exact model curve~$\hPhiIneb(r)$ (\ref{eq:III.106}) one may expect that the corresponding
projectors~$\mathbb{P}^{[1]}_\sigma(r,r')$
\begin{equation}
  \label{eq:III.110}
    \mathbb{P}^{[1]}_\sigma(r,r') = \sum_{s=0}^\sigma \varphi^{[1]}_s(r)  \varphi^{[1]}_s(r')
  \end{equation}
  will approximate a little bit closer those properties (\ref{eq:III.96a})-(\ref{eq:III.96b}) of the ideal projector
  $\Delta^{[l]}(r,r')$. The following {\bf Fig.~4} presents a graph of the projector (\ref{eq:III.110}) for a large
  approximation order~$(\sigma=50)$
  \begin{flushleft}
    \label{figur4}
  \includegraphics[height=15cm,width=15cm]{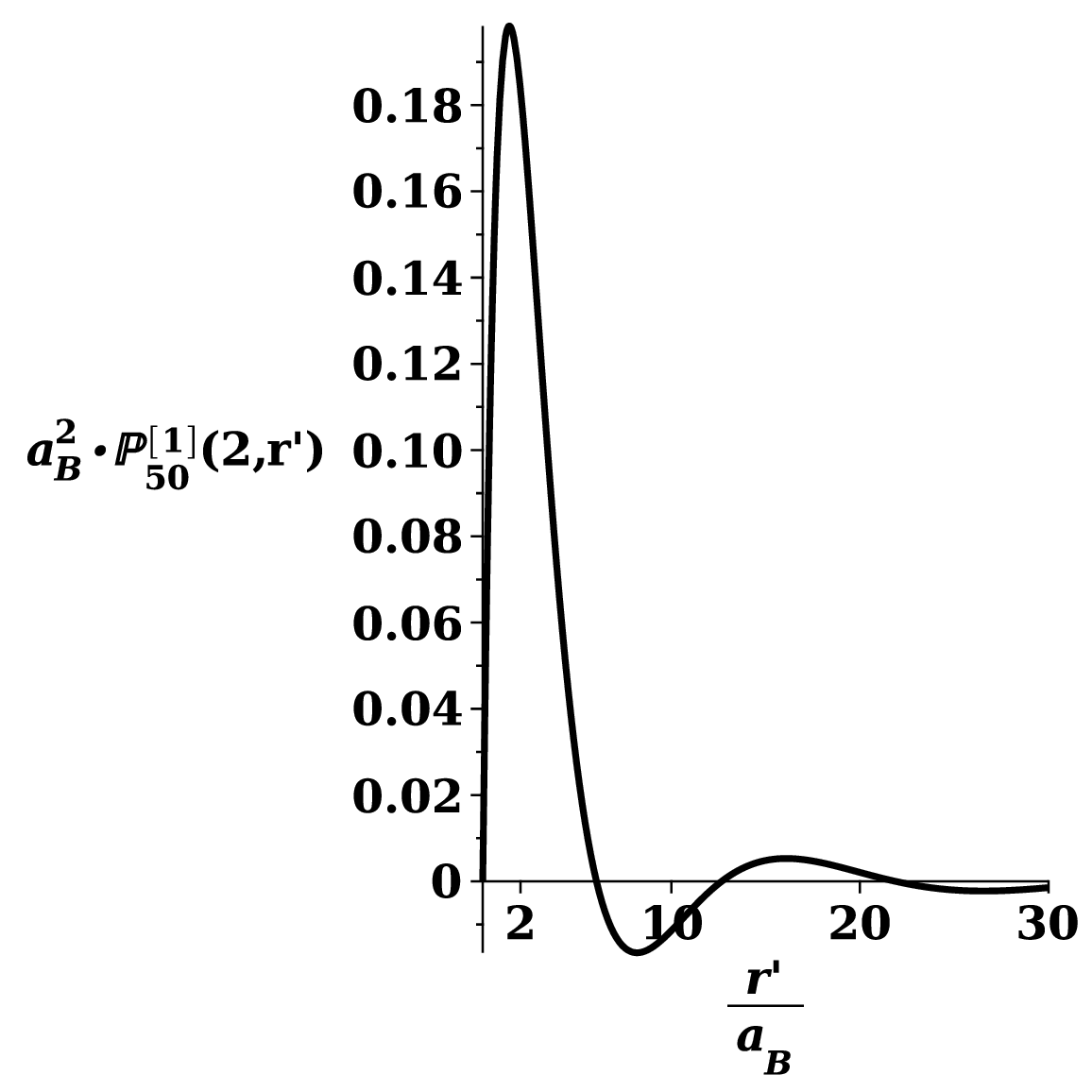}  
\end{flushleft}

{\large{\textbf{Fig.~4}} {\large\textbf{\ Projector~$\boldsymbol{\mathbb{P}_{50}^{[1]} (r,r')}$  (\ref{eq:III.110}) for
      $\boldsymbol{l=1,\sigma=50,r=2}$}}}

As a matter of course, when the approximative curves~$(l=1)$ are closer to the corresponding model curve, then one
expects that the associated energy approximations~$\ERIebsig$ (\ref{eq:III.102})
\begin{equation}
  \label{eq:III.111}
\ERIebsig = 2\EkinIebsig+\EintIebsig\ .
\end{equation}
will be also closer to the exact model energies~$\hERIeb$ (\ref{eq:III.87}), see \textbf{Table~II}.

The kinetic part is here the~$(l=1)$ analogue of the~$(l=0)$ counterpart~$\Ekinoebs$ (\ref{eq:III.103}),i.e.
\begin{equation}
  \label{eq:III.112}
    \EkinIebsig =  \sum_{s=0}^\sigma \left(\fgsibsIe\right)^2 \ETIes + \frac{e^2}{\aB} \sum_{s,t=0}^\sigma
  \KstIe\, \fgsibsIe\, \fgsibtIe\ , 
\end{equation}
and similarly the interaction part appears as the~$(l=1)$ analogue of its~$(l=0)$ counterpart~$\Eintoebsig$
(\ref{eq:III.104})
\begin{equation}
  \label{eq:III.113}
  \EintIebsig = - \frac{e^2}{\aB}  \sum_{s,t,p,q=0}^\sigma I^{[1]}_{s,t,p,q}\, \fgsibsIe\, \fgsibtIe\, \fgsibpIe\,
  \fgsibqIe\ .
\end{equation}
The corresponding numerical results are compiled in the following \textbf{Table~VIII}
 \begin{flushleft}\label{table8}
  \begin{tabular}{|c||c|c|c|c|c|c|c|}
    \hline
    $\sigma\Rightarrow$ & &  & &  &  &  \\[-4mm]
     & $0$ & $1$ & $2$ & $3$ & $4$ & $5$  \\[-4mm]
    $\overset{\bullet}{E}{}^{[1]}_{,\sigma} \Downarrow$ &  &  &  &  &  &    \\
    \hline\hline
    \parbox{0.13\linewidth}{\vspace{1mm}$\EkinIebsig$[eV]\vspace{-1mm} (\ref{eq:III.103})} &12.09394 &1.59754 &1.528984  &1.52886  &1.52811 &  1.52746 \\[5.5mm]
    \parbox{0.13\linewidth}{$\EintIebsig$[eV]\vspace{-1mm}  (\ref{eq:III.104})} &-8.31458 &-3.07274 &-2.83848  &-2.83862  &-2.83930 & -2.83982 \\[5.5mm]
    \parbox{0.13\linewidth}{$\ERIebsig$[eV]\vspace{-1mm}  (\ref{eq:III.102})} &3.77935  &-1.47519  &-1.30950  &-1.30976
  &-1.31118  & -1.31236 \\[5.5mm]
    \parbox{0.13\linewidth}{$\Delta\ERIebsig$ (\ref{eq:III.14})} &-364\% &3,2\% &-8,4\% &-8,3\% &-8,2\% & -8.1\%\\
\hline
  \end{tabular}
\end{flushleft}
 {\textbf{Table\,VIII}} 
 \emph{\large{\textbf{Energy (\ref{eq:III.102}) due to the Model Wave Function\\
       \phantom{TableVI} $\hPhiIneb(r)$
      (\ref{eq:III.109}) in the $\boldsymbol{\sigma-}$th Approximation Order } }}
\begin{description}
\item[]\noindent The zero-order approximation~${\overset{\bullet}{E}{}^{[1]}_{\rm{R},0}}$ (first column) is
  positive and therefor unacceptable, similarly as is the case with quantum number~$l=0$, see {\bf Table~VI}. But
  defining the deviations~$\Delta\ERIesb$ for~$l=1$ analogously to the precedent situation (\ref{eq:III.105}) for~$l=0$,
  i.e. 
  \begin{equation}
    \label{eq:III.114}
       \Delta \ERIesb = \frac{(\ERIesb - \hERIeb)}{\hERIeb}\ ,
  \end{equation}
  one finds now the energetic deviations in an acceptable range of less than 10\%, cf.~last line of the table.
\end{description}
  The conclusion is that the approximative model energies~$\ERlesb$ tend to the exact model energy~$\hERleb$
  (\ref{eq:III.87}) for increasing quantum number~$l$. But for low quantum numbers, the numerical agreement remains in
  the range of some few percent. A similar result may also be expected when we are now going to apply out proposed
  approximation procedure to the real energy spectrum of positronium.

%% file: kap4.tex
\section{RST Energy Spectrum }
\indent

After the approximation formalism is now sufficiently elaborated, one may turn to the explicit calculation of the
non-relativistic positronium spectrum. In contrast to the precedent model considerations, the renormalized expansion
coefficients~$\mathfrak{g}^{[l]}_{\sigma,s}$ become here determined not via those integral prescriptions (\ref{eq:III.19b})
but rather become fixed by extremalization of the RST energy functions~$\ERlesig$
\begin{equation}
  \label{eq:IV.1}
  \ERlesig(\mathfrak{g}) = 2\Ekinlesig(\mathfrak{g})+\Eintlesig(\mathfrak{g})
\end{equation}
with the kinetic part~$\Ekinlesig$ being given by equation (\ref{eq:III.26}) and the interaction part~$\Eintlesig$
(\ref{eq:III.46}). Concerning the deviations from the true RST energy values, one may conclude from the precedent model
considerations that these deviations will amount to some few percents for the higher quantum numbers~$(l\ge 1)$. For the
groundstate~$(l=0)$, the grave incompleteness of the corresponding basis system~$\varphi^{[0]}_s(r)$ spoils a meaningful
energy prediction.

\vspace{5mm}
\centerline{\emph{\large Groundstate\ $\boldsymbol{l=0,\sigma=1}$}}
\vspace{5mm}

Though the groundstate is not well included in our approximation scheme it may serve as an instructive demonstration of
the peculiarities of our approximation formalism just on account of its great simplicity and transparency. The
approximate wave function is of the form (\ref{eq:III.20})
\begin{equation}
  \label{eq:IV.2}
  \Phi^{[0]}_\sigma(r) = \sum_{s=0}^\sigma \mathfrak{g}^{[0]}_{\sigma,s} \varphi^{[0]}_s(r)
\end{equation}
where now the expansion coefficients~$\mathfrak{g}^{[0]}_{\sigma,s}$ serve for the extremalization of the RST
energy~$\ERoesig$ (\ref{eq:IV.1})
\begin{equation}
  \label{eq:IV.3}
  \ERoesig = 2\Ekinoesig + \Eintoesig\ ,
\end{equation}
with the kinetic part being deduced from (\ref{eq:III.26}) as
\begin{equation}
  \label{eq:IV.4}
  \Ekinoesig(\mathfrak{g}) = \sum_{s=0}^\sigma \left(\mathfrak{g}^{[0]}_{\sigma,s}\right)^2 \EToes + \frac{e^2}{\aB} 
  \sum_{s,t=0}^\sigma K^{[0]}_{s,t} \mathfrak{g}^{[0]}_{\sigma,s} \mathfrak{g}^{[0]}_{\sigma,t}\ .
\end{equation}
Since the expansion coefficients are here normalized to unity
\begin{equation}
  \label{eq:IV.5}
   \sum_{s=0}^\sigma \left(\mathfrak{g}^{[0]}_{\sigma,s} \right) = 1
\end{equation}
one may submit them to an angular reparametrization, e.g.\ for the first approximation order $\boldsymbol{\sigma = 1}$
\begin{subequations}
  \begin{align}
  \label{eq:IV.6a}
  \mathfrak{g}^{[0]}_{1,0} &= \cos{\chi}\\*
    \label{eq:IV.6b}
    \mathfrak{g}^{[0]}_{1,1} &= \sin{\chi}\\*
     \Big(0\le\chi& \le 2\pi \Big)\ .   \nonumber
  \end{align}
\end{subequations}

Through this reparametrization the first-order wave function~$\Phi^{[0]}_1(r)$ (\ref{eq:IV.2}) reappears as
\begin{equation}
  \label{eq:IV.7}
  \Phi^{[0]}_1(r) = \cos\chi\cdot\varphi^{[0]}_0(r)+\sin\chi\cdot\varphi^{[0]}_1(r)\ ,
\end{equation}
and similarly the kinetic energy (\ref{eq:IV.4}) becomes the following function of the angle~$\chi$
\begin{equation}
  \label{eq:IV.8}
  \Ekinoei(\chi) = \left(E^{[0]}_{\rm T,0}+\frac{e^2}{\aB} K^{[0]}_{0,0}\right) \cos^2\chi +
  2 \frac{e^2}{\aB}  K^{[0]}_{0,1}\cos\chi\sin\chi + \left(E^{[0]}_{\rm T,1}+\frac{e^2}{\aB} K^{[0]}_{1,1}\right)\sin^2\chi\ .
\end{equation}
Here the lRST energy eigenvalues~$E^{[0]}_{{\rm T},s}\,(s=0,1)$ have already been specified by equations
(\ref{eq:III.17})-(\ref{eq:III.18}); for a numerical list of the kinetic coefficients~$K^{[0]}_{s,t}$
see~\textbf{App.(?)}. Furthermore, the interaction part $\EintIeo$ (\ref{eq:III.46}) of the RST energy~$\ERleIo$
(\ref{eq:IV.3}) appears in reparametrized form as follows
\begin{equation}
  \begin{split}
  \label{eq:IV.9}
  \EintIeo(\chi) = &-\frac{e^2}{\aB}\left[I^{[0]}_{0,0,0,0} \cos^4\chi + I^{[0]}_{1,1,1,1} \sin^4\chi
    +2\cos^3\chi\sin\chi \left(I^{[0]}_{0,0,0,1}+I^{[0]}_{0,1,0,0} \right)\right.\\
    &+\left.\cos^2\chi\sin^2\chi \left(4 I^{[0]}_{0,1,0,1} + I^{[0]}_{0,0,1,1} +I^{[0]}_{1,1,0,0} \right)
    +2\cos\chi\sin^3\chi\left(I^{[0]}_{0,1,1,1}+I^{[0]}_{1,1,0,1} \right)\right]\ .
    \end{split}
  \end{equation}
Thus the angular reparametrization identifies the RST energy~$\ERleIo$ as a function of the angle~$\chi$ over
the one-dimensional sphere~$S^1$, i.e.\ a circle~$(0\le \chi\le 2\pi)$, see the subsequent \textbf{Fig.\,5}.
\begin{flushleft}
  \label{figur5}
\includegraphics[height=12cm,width=12cm]{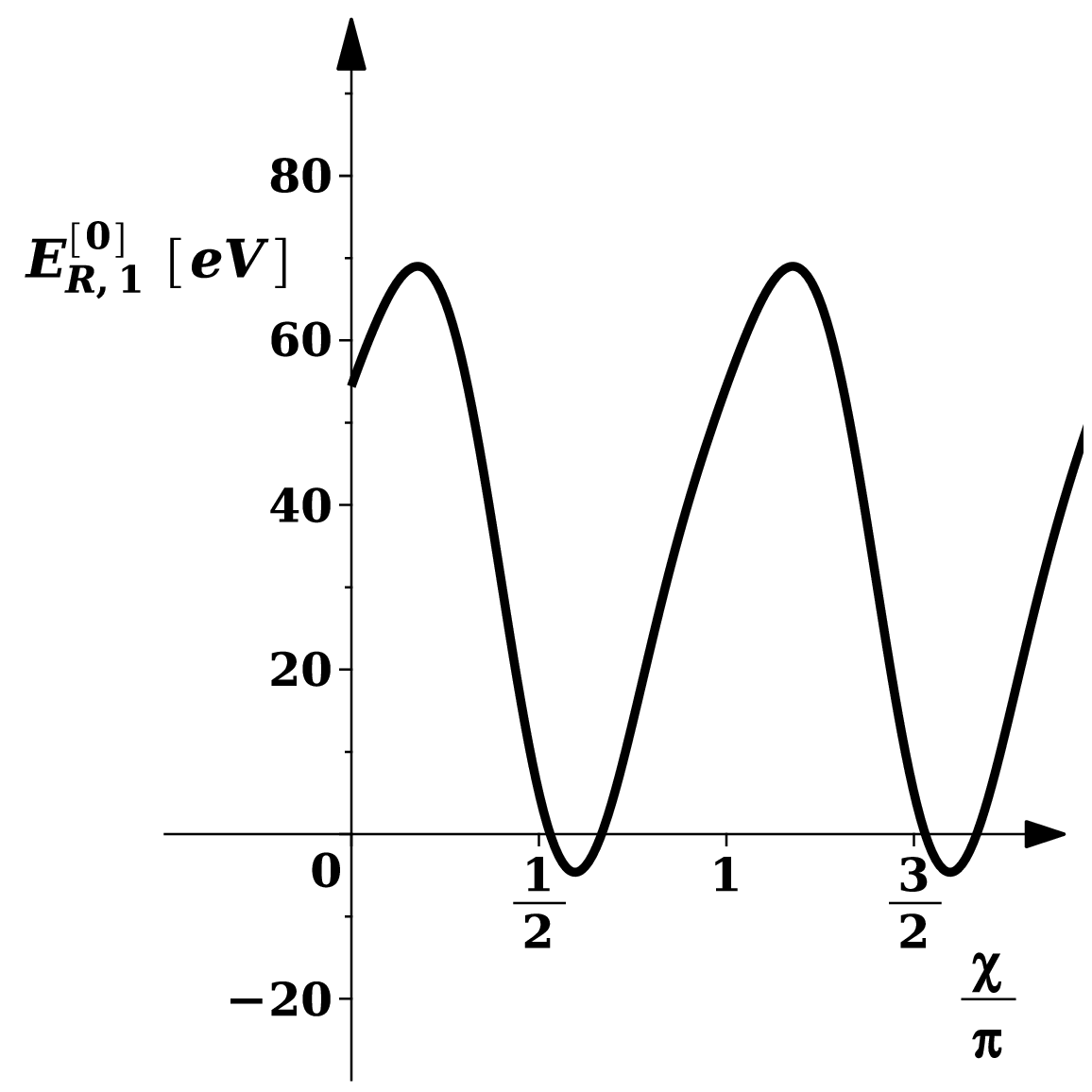}  
\end{flushleft}
{\large{\textbf{Fig.~5}} {\large\textbf{\ RST Energy~$\boldsymbol{\ERleIo}$ (\ref{eq:IV.3})}}}

The first-order energy function~$\ERleIo(\chi)$ (\ref{eq:IV.3}) has period~$\pi$; so that the second minimum is
at~$\chi_2=\chi_1+\pi$ with~$\chi_1=1.8743\ldots$. The corresponding groundstate
energy~$\ERleIo$ is here, as the minimum of the function~$\ERleIo(\chi)$
\begin{equation}
  \label{eq:IV.10}
  \ERleIo = -4,63099\ldots\text{eV}
\end{equation}
which is of course unacctebly far away from the experimental value of -6,80285\,eV. Since the minimum
values~$\chi_{1,2}$ differ by~$\pi$ both corresponding wave functions~$\Phi^{[0]}_1(r)$ (\ref{eq:IV.7}) differ merely in
sign and therefore do describe the same physical state, see~{\bf Fig.~6} below:

\begin{flushleft}
  \label{figur6}
\includegraphics[height=15cm,width=15cm]{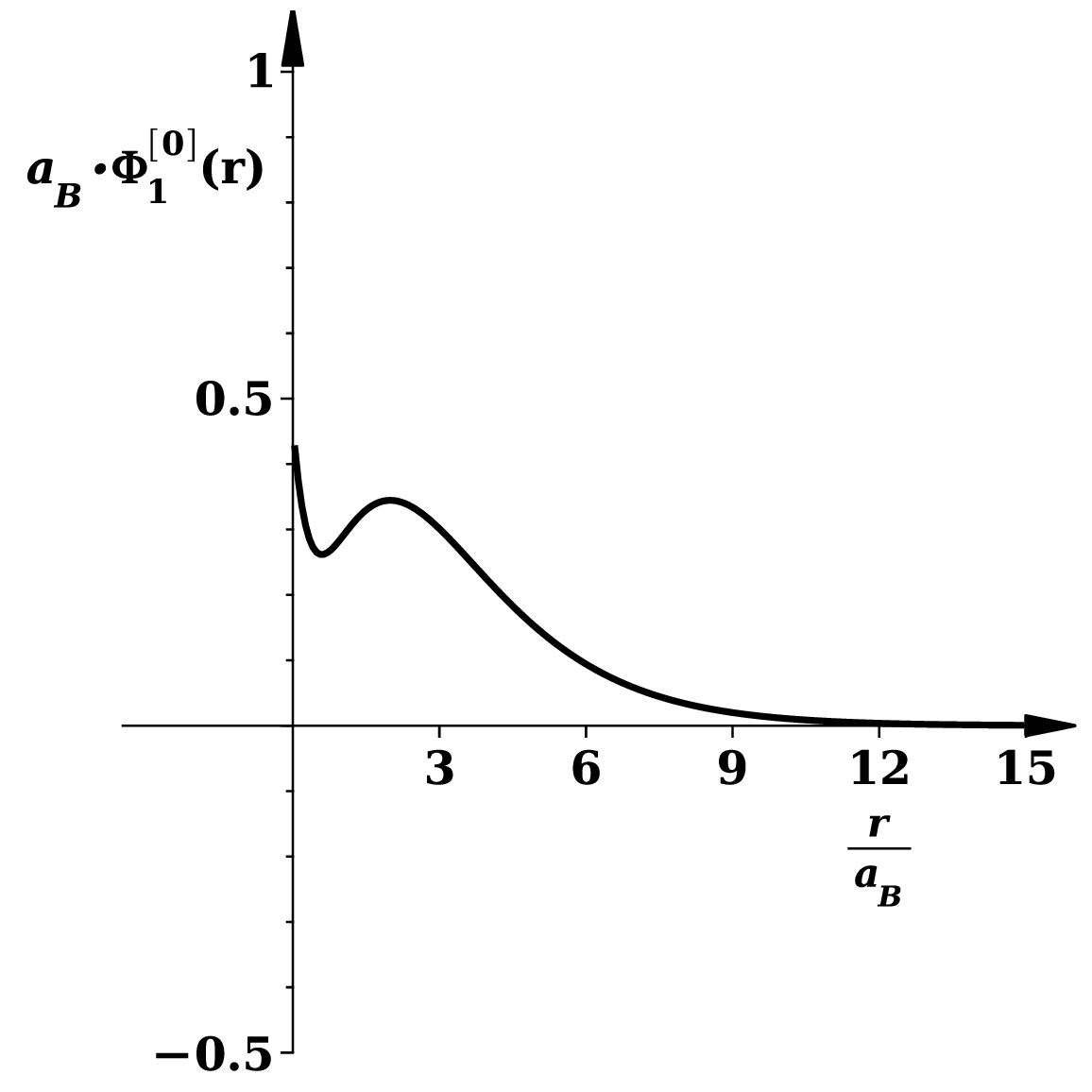}  
\end{flushleft}

{\large{\textbf{Fig.~6}} {\large\textbf{Approximate Groundstate Wave Function $\boldsymbol{\Phi^{[0]}_1(r)}$ (\ref{eq:IV.7})}}}

The unrealistic first-order energy prediction~$\ERleIo$ (\ref{eq:IV.10}) entails a similarly unrealistic first-order
wave-function~$\Phi^{[0]}_1(r)$ (\ref{eq:IV.7}) being due to the incompleteness of the basic
system~$\{\varphi^{[0]}_s(r)\}$. A better estimate of the groundstate energy is obtained by means of an other variational
technique: arXiv 1701.02659v1~(2016).

\newpage
\vspace{5mm}
\centerline{\emph{\large Second Approximation $\boldsymbol {l=0,\sigma=2}$ }}
\vspace{5mm}

For the next higher approximation~$(\sigma=2)$, the general wave function ansatz~$\Phi^{[0]}_\sigma(r)$ (\ref{eq:IV.2})
becomes specified to~$\Phi^{[0]}_2(r)$
\begin{equation}
  \label{eq:IV.11}
  \Phi^{[0]}_2(r) = \mathfrak{g}^{[0]}_{2,0}\cdot \varphi^{[0]}_0(r)+ \mathfrak{g}^{[0]}_{2,1} \cdot \varphi^{[0]}_1(r)+
  \mathfrak{g}^{[0]}_{2,2} \cdot \varphi^{[0]}_2(r)
\end{equation}
being subjected to the normalization condition
\begin{equation}
  \label{eq:IV.12}
  \int_0^\infty dr\,r \left(\Phi^{[0]}_2(r)\right)^2 = 1 \Leftrightarrow
  \left(\mathfrak{g}^{[0]}_{2,0}\right)^2 +  \left(\mathfrak{g}^{[0]}_{2,1}\right)^2 +
  \left(\mathfrak{g}^{[0]}_{2,2}\right)^2 = 1\ .
\end{equation}

This constraint suggests the following reparametrization by spherical coordinates
\begin{subequations}
  \begin{align}
    \label{eq:IV.13a}
    \mathfrak{g}^{[0]}_{2,0} &= \sin\gamma\cos\chi \\*
    \label{eq:IV.13b}
    \mathfrak{g}^{[0]}_{2,1} &= \sin\gamma\sin\chi\\*
     \label{eq:IV.13c}
    \mathfrak{g}^{[0]}_{2,2} &= \cos\gamma\\*
    \Big(0\le\gamma\le&\pi; 0\le\chi\le2\pi \Big)\nonumber
  \end{align}
\end{subequations}
from which it is seen that the corresponding energy function~$E^{[0]}_{\rm R,2}$ (\ref{eq:IV.1}) becomes now represented
by a function of the two angles~$\gamma$ and~$\chi$
\begin{equation}
  \label{eq:IV.14}
  E^{[0]}_{\rm R,2}(\gamma,\chi) =  E^{[0]}_{\rm kin,2}(\gamma,\chi) +  E^{[0]}_{\rm int,2}(\gamma,\chi)
\end{equation}
and thus may be conceived as a function on the two-sphere~$S^2$. The kinetic part (\ref{eq:III.26}) appears here in the
following form
\begin{multline}
  \label{eq:IV.15}
  E^{[0]}_{\rm kin,2}(\gamma,\chi) = \frac{e^2}{\aB}\Bigg[\sin^2\gamma\cos^2\chi (K^{[0]}_{0,0}-2) + \sin^2\gamma\sin^2\chi
  \left(K^{[0]}_{1,1}-\frac{2}{9}\right)+\cos^2\gamma\left(K^{[0]}_{2,2}-\frac{2}{25} \right) \\
  +2\sin\gamma \left(\sin\gamma\sin\chi\cos\chi K_{0,1}^{[0]}+\cos\gamma\cos\chi K_{0,2}^{[0]}+\cos\gamma\sin\chi K_{1,2}^{[0]}
  \right)\Bigg]\ .
  \end{multline}
  The corresponding interaction part~$E^{[0]}_{\rm int,2}(\gamma,\chi)$ may also be deduced from the general interaction
  form (\ref{eq:III.46}) and is found as
  \begin{equation}
    \label{eq:IV.16}
    E^{[0]}_{\rm int,2} = -\frac{e^2}{\aB}\sum^2_{s,t,p,q=0}\mathcal{I}_{s,t,p,q}\,
     \mathfrak{g}^{[0]}_{2,s}\mathfrak{g}^{[0]}_{2,t}\mathfrak{g}^{[0]}_{2,p}\mathfrak{g}^{[0]}_{2,q}
   \end{equation}
   which can also be rewritten down as a function of the angles~$\gamma$ and~$\chi$; but this yields a rather lengthy
   expression and is therefore not reproduced here.

After the second-order energy function~$E^{[0]}_{\rm R,2}$ (\ref{eq:IV.14}) is now principally known, one can turn to
their local extrem values which are identified with the  prositronium binding energies, provided these extremal values are
negative. Before plunging here into the numerical details, it is instructive to first consider the desired energies from
a more qualitative viewpoint. The following \textbf{Fig.7} presents a plot of the second-order energy
function~$E^{[0]}_{\rm R,2}$ (\ref{eq:IV.14}) over the 2-sphere~$S^2$.
\vspace{-1.5cm}
\begin{flushleft}
  \label{figur7}
  \includegraphics[scale=0.6]{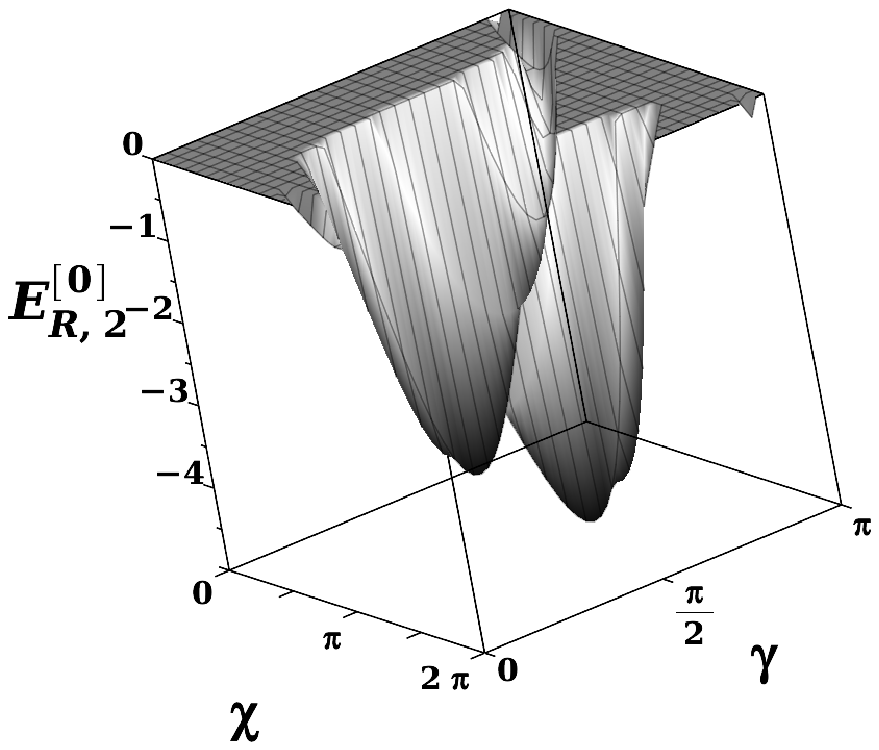}
\end{flushleft}
\vspace{-1.5cm}
{\large{\textbf{Fig.\,7}} {\ \large\textbf{Energy~$\boldsymbol{E^{[0]}_{R,2}}$ (\ref{eq:IV.14}) in Spherical
      Coordinates~$\boldsymbol{\gamma,\chi}$ }}}

The negative part of the energy profile~$E^{[0]}_{R,2}$ (\ref{eq:IV.14}) shows the occurence of two energy minima of
equal depth ($-4,637\ldots$\,eV) over the test space, i.e.\ the two-sphere\\ $S^2$
$(0\le\chi\le 2\pi;\ 0\le\gamma\le \pi)$, The equatorial circle~$S^1\,(\gamma=\frac{\pi}{2}; 0\le\chi\le 2\pi)$ carries
these two minima which are the same as for the first approximation order, at the same azimuthal angles~$\chi_1$
and~$\chi_1+\pi$, see \textbf{Fig.~5}. For an alternative overview of the positions of both global minima over the test
space~$S^2$ see \textbf{Fig.~8} below:
\begin{flushleft}
  \label{figur8}
  \includegraphics[scale=0.7]{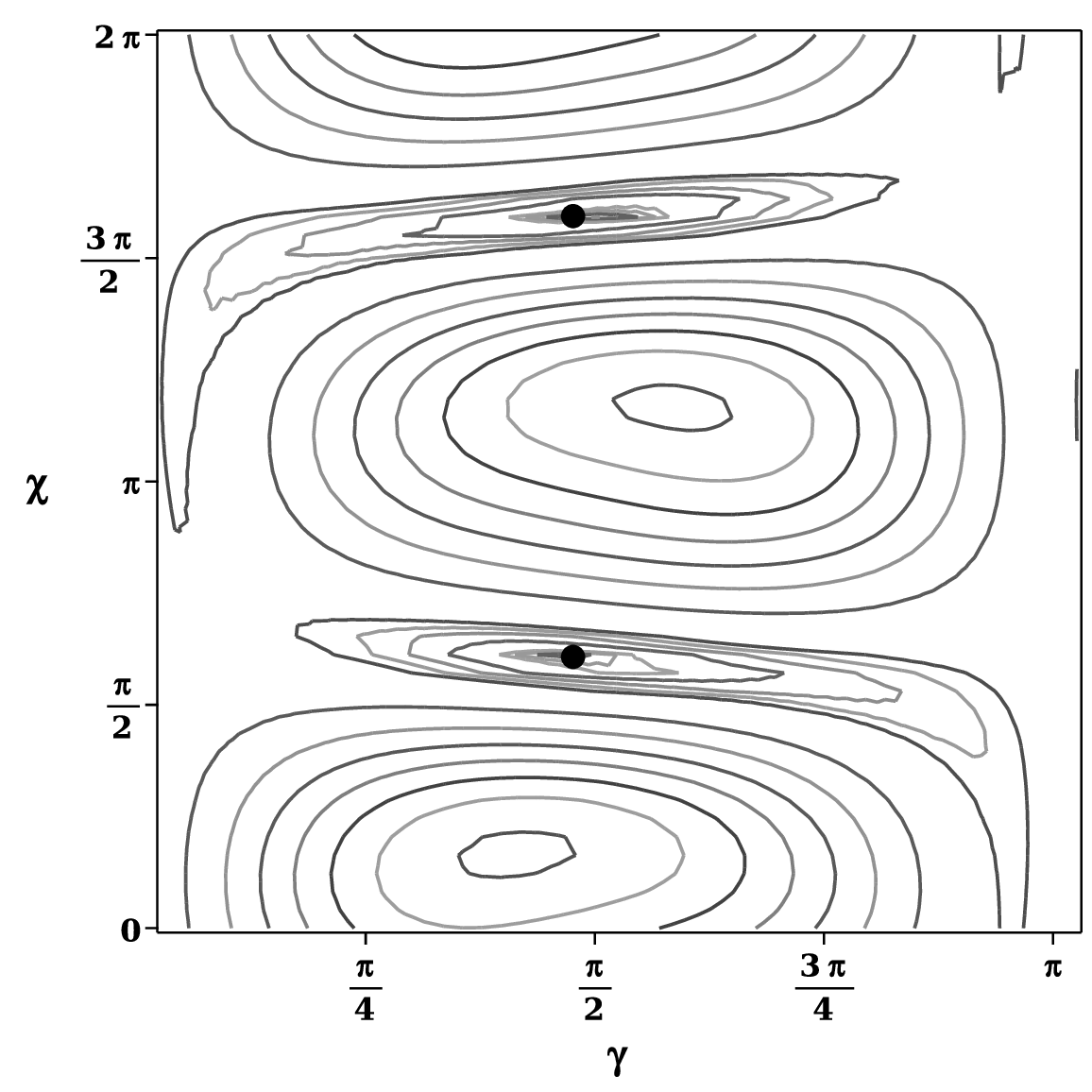}
\end{flushleft}
{\large{\textbf{Fig.~8}} {\large\textbf{Contour Line Representation of the Global \\\phantom{Fig.~8}Energy Minima over
      the Test Space}~$\boldsymbol{S^2}$}}

The spherical reparametrization (\ref{eq:IV.13a})-(\ref{eq:IV.13c}) of the renormalized expansion coefficients generates
the contour lines~$E_{\rm R}^{[0]}(\gamma,\chi)=\text{const.}$ which encircle the energy minima. Over the test
space~$S^2$ for the second approximation~$(\sigma=2)$ there occur only two energy minima~$(\bullet)$ which are situated on the
equatorial circle~$S^1\ (\gamma=\frac{\pi}{2})$ exactly as is the case with the first-order approximation,
\textbf{Fig.\,5}. Therefore the second-order wave function~$\Phi^{[0]}_2(r)$ (\ref{eq:IV.11}) is identical to the
first-order function~$\Phi^{[0]}_1(r)$ (\ref{eq:IV.7}), see \textbf{Fig.\,6}.

\vspace{5mm}
\centerline{\emph{\large Third Order Approximation $\boldsymbol{l=0,\sigma=3}$}}
\vspace{5mm}

After the second-order approximation~$(\sigma=2)$ did not yield a some excited energy level, with energy somewhat above
the groundstate~$(\sigma=1)$, one is now curious whether perhaps the next higher approximation~$(\sigma=3)$ is able to
create some higher energy level. To answer this question, one extends the second-order wave function by one term thus
constituting the third-order approximation as
\begin{equation}
  \label{eq:IV.17}
    \Phi^{[0]}_3(r) = \mathfrak{g}^{[0]}_{3,0}\cdot \varphi^{[0]}_0(r)+ \mathfrak{g}^{[0]}_{3,1} \cdot \varphi^{[0]}_1(r)+
  \mathfrak{g}^{[0]}_{3,2} \cdot \varphi^{[0]}_2(r) + \mathfrak{g}^{[0]}_{3,3} \cdot \varphi^{[0]}_3(r)\ .
\end{equation}
The usual normalization condition
\begin{equation}
  \label{eq:IV.18}
  1 = \int_0^\infty dr\,r \left(\Phi^{[0]}_3(r)\right)^2 = \sum_{s=0}^3 \left(\mathfrak{g}^{[0]}_{3,s}\right)^2
\end{equation}
suggests the following spheroidal re parametrization of the expansion coefficients~$\mathfrak{g}^{[0]}_{3,s}$
\begin{subequations}
  \begin{align}
\label{eq:IV.19a}
\mathfrak{g}^{[0]}_{3,0} &=  \sin\varkappa\sin\gamma\cos\chi \\*
\label{eq:IV.19b}
\mathfrak{g}^{[0]}_{3,1} &=  \sin\varkappa\sin\gamma\sin\chi \\*    
\label{eq:IV.19c}
\mathfrak{g}^{[0]}_{3,2} &= \sin\varkappa\cos\gamma \\*
\label{eq:IV.19d}
\mathfrak{g}^{[0]}_{3,3} &= \cos\varkappa\ .
\end{align}
\end{subequations}
This arrangement identifies the test space for the third approximation as the threedimensional
sphere~$S^3\,(0\le\chi\le 2\pi;\ 0\le\gamma\le\pi;\ 0\le\varkappa\le\pi)$ which contains the twodimensional test
space~$S^2$ of the second approximation as its equatorial sphere~$(\varkappa=\frac{\pi}{2})$, see the parametrization
(\ref{eq:IV.13a})-(\ref{eq:IV.13c}). Indeed, for~$\varkappa=\frac{\pi}{2}$ we are led back to that former spheroidal
parametrization. However, this \emph{spheroidal} arrangement (\ref{eq:IV.19a})-(\ref{eq:IV.19d}) is not the only
possibility. An alternative is the \emph{toroidal} counterpart
\begin{subequations}
  \begin{align}
\label{eq:IV.20a}
\mathfrak{g}^{[0]}_{3,0} &=  \sin\varkappa\cos\chi \\*
\label{eq:IV.20b}
\mathfrak{g}^{[0]}_{3,1} &=  \sin\varkappa\sin\chi \\*    
\label{eq:IV.20c}
\mathfrak{g}^{[0]}_{3,2} &= \cos\varkappa\sin\gamma \\*
\label{eq:IV.20d}
\mathfrak{g}^{[0]}_{3,3} &= \cos\varkappa\cos\gamma \\*
\Big(0\le&\{\gamma,\chi,\varkappa\} \le 2\pi\Big) \nonumber
\end{align}
\end{subequations}
which is topologically equivalent to $S^1\times S^1\times S^1$. As a consequence, the extremal values (local or global)
of the RST energy (\ref{eq:IV.1}) may be determined either in the spheroidal test space (\ref{eq:IV.19a})-(\ref{eq:IV.19d}) or
in the toroidal space (\ref{eq:IV.20a})-(\ref{eq:IV.20d}). As a  consequence of this peculiarity, the third-order
energy~$E^{[0]}_{\rm R,3}$
\begin{equation}
  \label{eq:IV.21}
  E^{[0]}_{\rm R,3}(\varkappa,\gamma,\chi) = 2 E^{[0]}_{\rm kin,3}(\varkappa,\gamma,\chi) +
  E^{[0]}_{\rm int,3}(\varkappa,\gamma,\chi)
\end{equation}
may be written in two different forms, i.e.\ the \emph{spheroidal} form and the \emph{toroidal} form. Restricting
ourselves again to the kinetic part, the spheroidal form is the immediate generalization of its second-order version
(\ref{eq:IV.15}) i.e.
\begin{equation}
  \label{eq:IV.22}
  \begin{split}
    E_{\rm kin,3}^{[0]} &= \frac{e^2}{\aB}\Bigg[\sin^2\varkappa\sin^2\gamma\cos^2\chi \left(K^{[0]}_{0,0}-2\right)+
    \sin^2\varkappa\sin^2\gamma\sin^2\chi \Bigg(K^{[0]}_{1,1}-\frac{2}{9}\Bigg)\\*
    &+\sin^2\varkappa\cos^2\gamma \Bigg(K^{[0]}_{2,2}-\frac{2}{25}\Bigg)+
    \cos^2\varkappa\Bigg(K^{[0]}_{3,3}-\frac{2}{49}\Bigg)\\*
    &+2\sin\varkappa\Bigg(\sin\varkappa\sin^2\gamma\cos\chi\sin\chi K^{[0]}_{0,1} +
      \sin\varkappa\cos\gamma\sin\gamma\cos\chi K^{[0]}_{0,2}\\*
    &+ \cos\varkappa\sin\gamma\cos\chi  K^{[0]}_{0,3} +
      \sin\varkappa\sin\gamma\cos\gamma\sin\chi K^{[0]}_{1,2} \\*
    &+ \cos\varkappa\sin\gamma\sin\chi K^{[0]}_{1,3}
    +\cos\varkappa\cos\gamma K^{[0]}_{2,3}
       \Bigg) \Bigg]\ .
  \end{split}
\end{equation}
Clearly, for~$\varkappa=\frac{\pi}{2}$ this spheroidal result collapses to its former second-order
counterpart~$E^{[0]}_{\rm kin,2}(\gamma,\chi)$ (\ref{eq:IV.15}). On the other hand, the \emph{toroidal} form of the
kinetic energy is found to appear as follows
\begin{equation}
  \label{eq:IV.23}
  \begin{split}
    E_{\rm kin,3}^{[0]} &= \frac{e^2}{\aB}\Bigg[\sin^2\varkappa\cos^2\chi \left(K^{[0]}_{0,0}-2\right)+
    \sin^2\varkappa\sin^2\chi \Bigg(K^{[0]}_{1,1}-\frac{2}{9}\Bigg)\\*
    &+\cos^2\varkappa\sin^2\gamma \Bigg(K^{[0]}_{2,2}-\frac{2}{25}\Bigg)+
    \cos^2\varkappa\cos^2\gamma\Bigg(K^{[0]}_{3,3}-\frac{2}{49}\Bigg)\\*
    &+2\Bigg(\sin^2\varkappa\cos\chi\sin\chi K^{[0]}_{0,1} +
      \sin\varkappa\cos\varkappa\sin\gamma\cos\chi K^{[0]}_{0,2}\\*
    &+ \cos\varkappa\sin\varkappa\cos\gamma\cos\chi  K^{[0]}_{0,3} +
      \cos\varkappa\sin\varkappa\sin\gamma\sin\chi K^{[0]}_{1,2} \\*
    &+ \cos\varkappa\sin\varkappa\cos\gamma\sin\chi K^{[0]}_{1,3}
    +\cos^2\varkappa\cos\gamma\sin\gamma K^{[0]}_{2,3}
       \Bigg) \Bigg]\ .
  \end{split}
\end{equation}
In contrast to the spheroidal form~$E_{\rm kin,3}^{[0]}$ (\ref{eq:IV.22}) the precedent toroidal form (\ref{eq:IV.23})
can not be reduced immediately to the second-order case~$E_{\rm kin,2}^{[0]}$ (\ref{eq:IV.15}). A similar
incompatibility may be expected also for both interaction parts~$E_{\rm int,3}^{[0]}$ and~$E_{\rm int,2}^{[0]}$ not being
explicitely written down here.

As far as the third-order RST energies~$E_{\rm R,3}^{[0]}$ are concerned, one may resort to the original energy
function~$E_{\rm R,3}^{[0]}(\mathfrak{g})$ (\ref{eq:IV.1}) which does not respect the subdivision in spheroidal and
toroidal subcases, or one may look for the extremal energy values within anyone of both three-dimensional test spaces
by relying on the corresponding parametrizations such as (\ref{eq:IV.22}) and (\ref{eq:IV.23}) for the kinetic
energy. Our numerical program finds the following energetical extrema for the spheroidal~[S] and toroidal~[T] cases:
\begin{flushleft}
  \begin{tabular}{|c||c|c|c|c|c|c|}
    \hline
    top.\ type & $E^{[0]}_{\rm kin,3}$ &  $E^{[0]}_{\rm int,3}$ &  $E^{[0]}_{\rm R,3}$ & $\varkappa$ & $\gamma$ & $\chi$\\*
     &[eV]&[eV] &[eV] & & &\\*
    \hline\hline
    Spher&1.4905 &-7.6212 &-4.6400    &1.533726 &0.507948 &1.880823 \\* \hline
    Tor&1.4905 &-7.6212 &-4.6400    &1.533726 &3.649541 &5.022416 \\* \hline 
  \end{tabular}
\end{flushleft}
\vspace{5mm}
\pagebreak
\centerline{\emph{\large Excited States\ $\boldsymbol{l\ge 1,\sigma=1}$}}
\vspace{5mm}

Once the groundstate energy function~$\ERleIo(\chi)=\Ekinoei(\chi)+\EintIeo(\chi)$ has been established for~$l=0$, see the
kinetic part (\ref{eq:IV.8}) and the interaction part (\ref{eq:IV.9}), it is now a simple matter to write down the analogous
expressions for the excited states due to~$l\ge1,\sigma=1$. Indeed from the kinetic part~$\Ekinoei$ (\ref{eq:IV.8}) one
easily generalizes the corresponding result for arbitrary~$l$ as
\begin{equation}
  \label{eq:IV.24}
  \EkinleI = \frac{e^2}{\aB}\Bigg[\frac{1}{2}\left(K_{0,0}^{[l]}-\frac{2}{(2l+1)^2}\right)\left(1+\cos2\chi \right) +
\frac{1}{2}\left(K_{1,1}^{[l]} - \frac{2}{(2l+3)^2}\right)(1-\cos2\chi) +K_{0,1}^{[l]}\sin2\chi\Bigg]\ .
\end{equation}
Analogously, the interaction part~$\EintIeo$ (\ref{eq:IV.9}) becomes generalized to
\begin{equation}
  \label{eq:IV.25}
  \begin{split}
    \Eintlei = &-\frac{e^2}{\aB}\Bigg[ \mathcal{I}_{0,0,0,0}^{[l]}\Bigg(\frac{3}{8}+\frac{1}{2}\cos(2\chi)+\frac{1}{8}\cos{4\chi}\Bigg)
 +\frac{1}{2} \left(\mathcal{I}_{0,0,0,1}^{[l]}+\mathcal{I}_{0,1,0,0}^{[l]} \right)\left(\sin(2\chi)+\frac{1}{2}\sin(4\chi)\right)\\*
 &+\frac{1}{8}\Big(\mathcal{I}_{0,0,1,1}^{[l]}+4\mathcal{I}^{[l]}_{0,1,0,1}+\mathcal{I}^{[l]}_{1,1,0,0}\Big)\Big(1-\cos(4\chi)\Big)+
   \frac{1}{2}\left(\mathcal{I}^{[l]}_{0,1,1,1}+\mathcal{I}^{[l]}_{1,1,0,1}\right)\left(\sin(2\chi)-\frac{1}{2}\sin{4\chi}\right)\\*
&+\frac{1}{2}\mathcal{I}^{[l]}_{1,1,1,1} \left(\frac{3}{4}-\cos(2\chi)+\frac{1}{4}\cos(4\chi)\right)\Bigg]
  \end{split}
\end{equation}

with both the kinetic part (\ref{eq:IV.24}) and the interaction part (\ref{eq:IV.25}) being now explicitly known, one may
consider the first-order RST energy~$\ERlesig$
\begin{equation}
  \label{eq:IV.26}
   \ERleI = 2\Ekinlei+\Eintlei\ ,
\end{equation}
\begin{flushleft}
  \label{figur9_a}
\includegraphics[height=12cm,width=12cm]{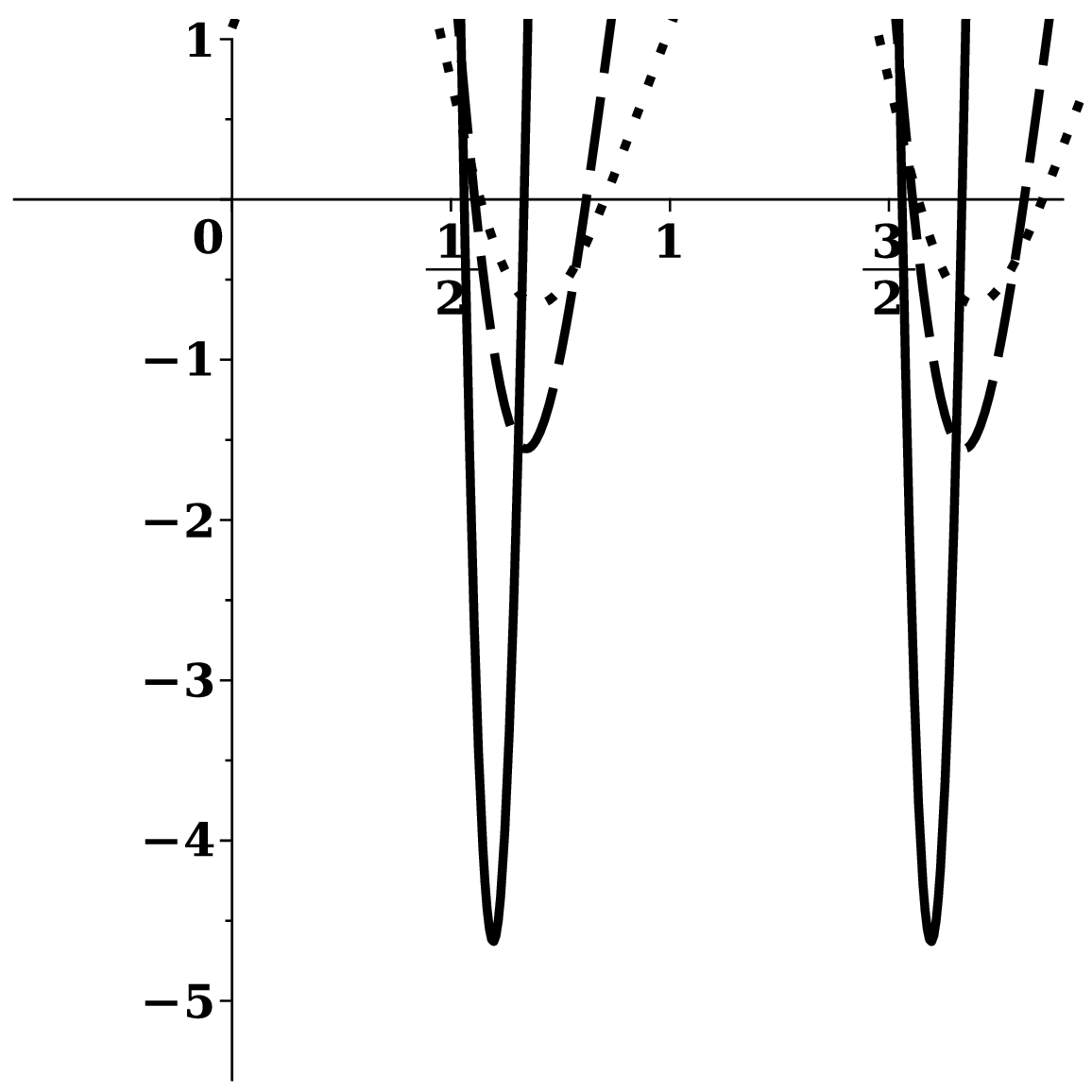}  
\end{flushleft}
{\large{\textbf{Fig.~9}} {\large\textbf{\ Negative Part of the First-Order RST Energy~$\boldsymbol{\ERleI}$ (\ref{eq:IV.26})}}}

The negative Part of the First-Order RST Energy~$\ERlesig$ is plotted for quantum numbers~$l=0$,
(solid),~$l=1$~(broken), and~$l=2$~(dotted). Within the relevant angular region~$(0\le\chi\le 2\pi)$ there do ocur only
two negative energy minima for any~$l$. The distance between these global minima of equal amount is~$\pi$ due to the
period of the energy function~$\ERlesig(\chi)$. The energy minimum for~$l=0$ is false and amounts to~$-4,63099$ eV, see
\textbf{Fig.5}. The reason for this is the incompleteness of the basis system~$\varphi^{[0]}(r)$, see the discussion
below \textbf{Table IV}. But for higher values of~$l$ (i.e.~$l\ge 1$) one gets quite realistic results:
$l=1: E^{[1]}_{\rm R,1}=?$ eV ($\rightarrow$ ? \%) of deviation from the conventional prediction
\pagebreak
For the precise determination of the first-order energy values~$\ERlesig$ one looks for the first derivative of the
energy function and arrives at the following equation
\begin{equation}
  \label{eq:IV.27}
\frac{\partial\ERleI }{\partial\chi}   = 2\frac{\partial\Ekinlei}{\partial\chi} + \frac{\partial\Eintlei}{\partial\chi}
\end{equation}
Here, the kinetic part is deduced from (\ref{eq:IV.24}) as
\begin{equation}
  \label{eq:IV.28}
  \frac{\partial \EkinleI}{\partial\chi} = 2\frac{e^2}{\aB}\left[\frac{1}{2}\left(K_{1,1}^{[l]}-K_{0,0}^{[l]} +
    \left(\frac{1}{2l+1} \right)^2 - \left(\frac{1}{2l+3}\right)^2 \right)\sin(2\chi)+K_{0,1}^{[l]}\cos(2\chi)\right]
\end{equation}
and similarly the interaction part may be deduced from (\ref{eq:IV.25}) as
\begin{equation}
  \label{eq:IV.29}
  \begin{split}
    \frac{\partial\Eintlei}{\partial\chi} 
    &= -\frac{a^2}{\aB}\Bigg[-\mathcal{I}^{[l]}_{0,0,0,0}\left(\sin(2\chi)+\frac{1}{2}\sin(4\chi)\right) +
    \Bigg(\mathcal{I}^{[l]}_{0,0,0,1} + \mathcal{I}^{[l]}_{0,1,0,0} \Bigg)\Big(\cos(2\chi) + \cos(4\chi)\Big)+\\*
    &+\frac{1}{2} \Bigg(\mathcal{I}^{[l]}_{0,0,1,1} + \mathcal{I}^{[l]}_{1,1,0,0} + + 4\mathcal{I}^{[l]}_{0,1,0,1}\Bigg)\sin{4\chi}
    +\Bigg(\mathcal{I}^{[l]}_{0,1,1,1} + \mathcal{I}^{[l]}_{1,1,0,1} \Bigg)\Big(\cos(2\chi)-\cos(4\chi)\Big))+\\*
    &+\mathcal{I}^{[l]}_{1,1,1,1} \left(\sin(2\chi)-\frac{1}{2}\sin(4\chi) \right) 
    \Bigg]
  \end{split}
\end{equation}

The solutions~$\chi_1^{[l]}$ of this equation and the corresponding energies~$\ERleI$ are compiled in the following list

\begin{flushleft}
  \begin{tabular}{|c||c|c|c|c|c|c|}
    \hline
    $l$ &$\chi_1^{[l]}$ & $\EkinleI$ &$\Eintlei$ &$\ERleI$ &$E_{\rm konv}$ & $\Delta_1^{[l]}$\\*
     & &[eV] &[eV] &[eV] &[eV] &\% \\*
    1& 2.10990 &0.68376 &-2.92367 &-1.55614 &-1.70071 &-8.5 \\*
    2& 2.19090 &0.44906 &-1.55203 &-0.65390 &-0.75587 &-13.4 \\*
    3& 2.23261 &0.31329 &-0.96419 &-0.33760 &-0.42517 &-20.5\\*
    8& 2.30940 &0.09292 &-0.23287 &-0.04703 &-0.08398 &-44.0\\*
    \hline\hline                   
  \end{tabular}
\end{flushleft}

%% file: kap5.tex
\section{Second-Order Approximation ($\mathbf{\sigma=2}$)}
\indent

The next higher approximation~$\sigma=2$ follows closely the precedent first-order approximation~$(\sigma=1)$. Thus the
second-order wave function~$\Phi^{[l]}_2(r)$ is the extension of the first-order wave function~$\Phi^{[l]}_1(r)$
(\ref{eq:III.87}) and reads, cf.~(\ref{eq:III.21a})- (\ref{eq:III.21b})
\begin{equation}
  \label{eq:V.1}
  \Phi^{[l]}_2(r) = \widehat{\mathfrak{g}}^{[l]}_{2,0} \varphi^{[l]}_0(r) + \widehat{\mathfrak{g}}^{[l]}_{2,1}
  \varphi^{[l]}_1(r) + \widehat{\mathfrak{g}}^{[l]}_{2,2} \varphi^{[l]}_2(r)
\end{equation}
Furthermore, the normalization (\ref{eq:III.21a})-(\ref{eq:III.21b}) becomes now specified to
\begin{equation}
  \label{eq:V.2}
  \left(\widehat{\mathfrak{g}}^{[l]}_{2,0}\right)^2 + \left(\widehat{\mathfrak{g}}^{[l]}_{2,1}\right)^2 +
  \left(\widehat{\mathfrak{g}}^{[l]}_{2,2}\right)^2 = 1
\end{equation}
which then suggests to work with the 2-parametrization
\begin{subequations}
  \begin{align}
    \label{eq:V.3a}
    \widehat{\mathfrak{g}}^{[l]}_{2,0} &= \cos\chi_0\\*
    \label{eq:V.3b}
    \widehat{\mathfrak{g}}^{[l]}_{2,1} &= \sin\chi_0\cos\chi_1\\*
    \label{eq:V.3c}
    \widehat{\mathfrak{g}}^{[l]}_{2,2} &= \sin\chi_0\sin\chi_1
  \end{align}
\end{subequations}
This recasts the second-order wave function~$\Phi^{[l]}_2(r)$ to the following form
\begin{equation}
  \label{eq:V.4}
  \Phi^{[l]}_2(r) = \cos\chi_0\varphi^{[l]}_0(r) + \sin\chi_0\cos\chi_1\varphi^{[l]}_1(r)
  +\sin\chi_0\sin\chi_1\varphi^{[l]}_0(r)\ .
\end{equation}

Accordingly, the second-order RST energy~$E^{[l]}_{\rm R,2}$ will be found to be a function of the two angular
variational parameter~$\chi_0$ and~$\chi_1$
\begin{equation}
  \label{eq:V.5}
  E^{[l]}_{\rm R,2}(\chi_0,\chi_1) = 2 E^{[l]}_{\rm kin,2}(\chi_0,\chi_1) + E^{[l]}_{\rm int,2}(\chi_0,\chi_1)
\end{equation}
with the second-order kinetic energy (\ref{eq:III.26}) the the generalization of the first-order energy
(\ref{eq:III.92})
\begin{equation}
  \label{eq:V.6}
  E^{[l]}_{\rm kin,2}(\mathfrak{g}) = \sum_{s=0}^2 \left(\mathfrak{g}^{[l]}_{2,s} \right)^2 E^{[l]}_{{\rm T},s}
  +\frac{e^2}{\aB}\sum_{s,t=0}^2 K_{s,t}^{[l]}\, \mathfrak{g}^{[l]}_{2,s} \mathfrak{g}^{[l]}_{2,t} \ ,
\end{equation}
i.e.\ in terms of the variational parameters~$\chi_0,\chi_1$
\begin{equation}
  \label{eq:V.7}
  \begin{split}
  E^{[l]}_{\rm kin,2}(\chi_0,\chi_1) &= \frac{e^2}{2\aB}\left\{ \frac{\cos^2\chi_0}{(l+\frac{1}{2})^2}
+\frac{\sin^2\chi_0\cos^2\chi_1}{(l+\frac{3}{2})^2}+\frac{\sin^2\chi_0\sin^2\chi_1}{(l+\frac{5}{2})^2} \right\}+\\*
 &+\frac{e^2}{\aB}\Big\{\cos^2\chi_0K^{[l]}_{0,0}+\sin^2\chi_0\cos^2\chi_1K^{[l]}_{1,1} +\sin^2\chi_0\sin^2\chi_1K^{[l]}_{2,2}+
  \\*
 &+2\left(\cos\chi_0\sin\chi_0\cos\chi_1K^{[l]}_{0,1}+\cos\chi_0\sin\chi_0\sin\chi_1K^{[l]}_{0,2}
   +\sin\chi_0\sin\chi_1\cos\chi_1K^{[l]}_{0,1}\right)\Big\}
\end{split}
\end{equation}
Obviously, those first-order kinetic coefficients (\ref{eq:IV.24}) being contained in the
first-order kinetic energy (\ref{eq:III.92}) do also emerge here in the second approximation and the additional new
coefficients~$K^{[l]}_{0,2},K^{[l]}_{1,2},K^{[l]}_{2,2}$ are the following, cf.~(\ref{eq:III.27})) and (\ref{eq:III.33})!

%% file: kap6.tex
\section{Gauge-Field Subsystem}
\indent

The gauge-field subsystem has some interesting properties which help to solve the RST eigenvalue system approximately,
whereas an exact solution seems to be very difficult to obtain.

The gauge-field system is described in the present spherically symmetric case by the single equation (\ref{eq:II.19})
for the potential~$A(r)$, with the solution being given in integral form through equation (\ref{eq:III.3}).For that
integral representation of A(r), the angular integrations can be performed easily and the remaining radial integration
splits up in two parts
\begin{equation}
  \label{eq:VI.1}
  A(r) = \tA(r) + \bA(r)
\end{equation}
with the short-range part~$\tA(r)$ being found as
\begin{equation}
    \label{eq:VI.2}
  \tA(r) \doteqdot e^2\int_{r'=r}^\infty dr'\,\Phi^2(r')
\end{equation}
and the long-range part~$\bA(r)$ as
\begin{equation}
  \label{eq:VI.3}
  \bA(r) = \frac{e^2}{r}\int_{r'=0}^r dr'\,r' \Phi^2(r')\ .
\end{equation}
Naturally, the short-range part~$\tA(r)$ (\ref{eq:VI.2}) vanishes at infinity
\begin{equation}
  \label{eq:VI.4}
  \lim_{r\to\infty} \tA(r) = 0\ ,
\end{equation}
whereas the long-range part~$\bA(r)$ adopts the Coulomb form (\ref{eq:III.8}) at infinity
\begin{equation}
  \label{eq:VI.5}
    \lim_{r\to\infty} \bA(r) = \frac{e^2}{r}\ ,
\end{equation}
namely just on account of the normalization condition (\ref{eq:II.16}). Adding both limits (\ref{eq:VI.4}) and
(\ref{eq:VI.5}) yields consistently the right limit for the total potential~$A(r)$ (\ref{eq:VI.1})
\begin{equation}
  \label{eq:VI.6}
  \lim_{r\to\infty} A(r) = \lim_{r\to\infty} \tA(r) +  \lim_{r\to\infty} \bA(r) = \frac{e^2}{r}
\end{equation}

Surely, the integral representations (\ref{eq:VI.2}) and (\ref{eq:VI.3}) provide the simplest method for calculating
both parts~$\tA(r)$ and~$\bA(r)$, but they give also rise to corresponding simple differential equations, i.e.\ for the
short-range part
\begin{gather}
  \label{eq:VI.7}
  \frac{d\tA(r)}{dr} = -e^2\Phi^2(r)\\*
  \left(\text{initial condition:}\ \tA(0) = e^2\int_0^\infty dr\,\Phi^2(r)\right)\ , \nonumber
\end{gather}
and similarly for the long-range part
\begin{gather}
  \label{eq:VI.8}
  \frac{d\bA(r)}{dr} + \frac{1}{r}\bA(r) = e^2\Phi^2(r)\\*
   \left(\text{initial condition:}\ \bA(0) = 0 \right)\ . \nonumber  
\end{gather}
For a consistency check of these first-order equations one may differentiate them once more and end up with the
corresponding second-order equations
\begin{subequations}
  \begin{align}
    \label{eq:VI.9a}
    \Delta_r\tA(r) &= -2e^2\left(\Phi(r)\cdot\frac{d\Phi(r)}{dr}+\frac{\Phi^2(r)}{r} \right)\\*
    \label{eq:VI.9b}
    \Delta_r\bA(r) &= 2e^2\Phi(r)\cdot\frac{d\Phi(r)}{dr}+e^2 \frac{\Phi^2(r)}{r}\ .
  \end{align}
\end{subequations}
Adding up here both second-order equations actually yields the Poisson equation (\ref{eq:II.19}) as expected. On the
other hand, adding up both first-order equations (\ref{eq:VI.7}) and (\ref{eq:VI.8}) yields
\begin{equation}
  \label{eq:VI.10}
  \frac{dA(r)}{dr} = -\frac{1}{r}\bA(r)\ .
\end{equation}

Concerning now the interaction energy~$\EEint$ (\ref{eq:II.12}) for the considered system of two particles with
identical masses~$M$ and charges~$(\pm e)$
\begin{equation}
  \label{eq:VI.11}
  \EEint \{\Phi;A\}=-\int_0^\infty dr\,r A(r) \Phi^2(r)\ ,
\end{equation}
the splitting (\ref{eq:VI.1}) of the potential~$A(r)$ in a long-range and a short-range part entails quite naturally a
corresponding splitting of the interaction energy~$\EEint$ (\ref{eq:VI.11}) in a ``short-range'' part~$\tEEint$ and a
``long-range'' part~$\bEEint$:
\begin{equation}
  \label{eq:VI.12}
   \EEint\{\Phi;A\} = \tEEint\{\Phi;A\} + \bEEint\{\Phi;A\}
 \end{equation}
 with the self-evident identifications
 \begin{subequations}
   \begin{align}
     \label{eq:VI.13a}
     \tEEint\{\Phi;\tA\} &= -\int_0^\infty dr\,r \tA(r) \Phi^2(r)\\*
      \label{eq:VI.13b}
     \bEEint\{\Phi;\bA\} &= -\int_0^\infty dr\,r \bA(r) \Phi^2(r)\ .
   \end{align}
 \end{subequations}
 
A somewhat amazing effect emerges here in the fact that both energy contributions~$\tEEint$ (\ref{eq:VI.13a})
and~$\bEEint$ (\ref{eq:VI.13b}) are \emph{numerically identical}, irrespective of whether the wave function~$\Phi(r)$ is an
exact solution or merely some variational ansatz~$\Phi_g(r)$; i.e.
\begin{equation}
  \label{eq:VI.14}
  \tEEint \equiv \bEEint\ .
\end{equation}
For a proof of this claim one multiplies through the differential equations (\ref{eq:VI.7}) or (\ref{eq:VI.8})
with~$\bA(r)$ or~$\tA(r)$ and subsequently integrates over by parts. One may use this identity (\ref{eq:VI.14}) as a
consistency check for the determination of the interaction energy (\ref{eq:VI.12}). Finally, observe also that the
interaction energy can be written as, cf. (\ref{eq:II.12})
\begin{equation}
  \label{eq:VI.15}
  \EEint = -\frac{1}{e^2}\int_0^\infty dr\,r^2\left(\frac{dA(r)}{dr}\right)^2\ ,
\end{equation}
or by use of equation (\ref{eq:VI.10})
\begin{equation}
  \label{eq:VI.16}
  \EEint = -\frac{1}{e^2}\int_0^\infty dr\bA^2(r)\ .
\end{equation}
By means of a similar reasoning one shows that an analogous relation does also hold for the short-range
potential~$\tilde{A}(r)$, i.e.
\begin{equation}
  \label{eq:VI.17}
  \Eint = -\frac{1}{e^2}\int_0^\infty dr \left(\tilde{A}(r)\right)^2\ .
\end{equation}
Thus the interaction energy~$\Eint$, being originally defined by equation (\ref{eq:VI.11}) is calculable in
several ways: cf.\ (\ref{eq:VI.12})-(\ref{eq:VI.13b}),  (\ref{eq:VI.15})-(\ref{eq:VI.16}), and (\ref{eq:VI.17}).
Observe also that equation (\ref{eq:VI.15}) says that the interaction energy~$\EEint$ just equals the self-energy of the
gauge field.

The splitting technique for the total potential~$A(r)$ in a short-range part~$\tA$ (\ref{eq:VI.2}) and a long-range
part~$\bA(r)$ (\ref{eq:VI.3}) may also be used in order to calculate explicitly the intermodal potentials~$A_{s,t}$
(\ref{eq:III.39}). For instance, the short-range part~$\tAle_{s,t}(r)$ (\ref{eq:III.42}) reads explicitly, by use of the lRST wave
functions~$ \phile_s(r)$ (\ref{eq:III.10})
\begin{gather}
  \label{eq:VI.18}
  \tAle_{s,t} = \frac{e^2}{\aB} \sum_{n=0}^s \sum_{m=0}^t v^{[l]}_{s,n} v^{[l]}_{t,m} B^{\{p\}}_q (r)\\*
  \Big( p \doteqdot 2l+n+m,\ q \doteqdot \zeta^{[l]}_s + \zeta^{[l]}_t \Big)\nonumber
\end{gather}
where the dimensionsless \emph{basis potentials}~$ B^{\{p\}}_q$ are defined through
\begin{equation}
  \label{eq:VI.19}
   B^{\{p\}}_q (r) \doteqdot \int_{r'=\frac{r}{\aB}}^\infty dr'\,r'^p \cdot e^{-qr'}\ .
 \end{equation}
 These basis potentials can be calculated most conveniently by means of the following recursion relation
 \begin{equation}
   \label{eq:VI.20}
   B_q^{\{p+1\}}(r)= -\frac{d}{dq}\,B^{\{p\}}_q(r)\ .
 \end{equation}
 The solution is here
 \begin{equation}
   \label{eq:VI.21}
   B_q^{\{p\}}(r) = \left(\sum_{j=0}^p \frac{ \left(\frac{r}{\aB}\right)^{p-j}  }{q^{j+1}}\cdot\frac{p!}{(p-j)!} \right)
   \exp{\left(-q \frac{r}{\aB}\right)}\ .
 \end{equation}
Quite analogously, the long-range intermodal potentials~$\bAle_{s,t}(r)$ read explicitly by use of the lRST wave
functions~$\phile_s(r) $ (\ref{eq:III.10}):
\begin{gather}
  \label{eq:VI.22}
  \bAle_{s,t}(r) = \frac{e^2}{r}\left(\delta_{s,t} - \sum_{n=0}^s\sum_{m=0}^t  v^{[l]}_{s,n} v^{[l]}_{t,m}
    B^{\{p+1\}}_q(r) \right)\\*
  \Big( p = 2l+n+m;\ q = \zeta^{[l]}_s + \zeta^{[l]}_t \Big)\nonumber\ .
\end{gather}
Obviously, this kind of intermodal potential is of long-range character only for~$s=t$, otherwise of short-range
character.

It should be obvious from the splitting of the intermodal potentials~$\Ale_{s,t}$ in a short-range part~$\tAle_{s,t}(r)$
and a long-range part~$\bAle_{s,t}(r)$,~cf.~(\ref{eq:III.39}), that also their diagonal elements~$(s=t)$, i.e. the
single-mode potentials~$a^{[l]}_s(r)$ (\ref{eq:III.37}), may be split up in a similar way
\begin{equation}
  \label{eq:VI.23}
  \ale_s(r) =  \tale_s(r) + \bale_s(r)
\end{equation}
where both constituents are deducible from their original objects~$\tAle_{s,t}$ (\ref{eq:VI.18}) and $\bAle_{s,t}(r)$
(\ref{eq:VI.22}), i.e.\ for the short-range part
\begin{gather}
  \label{eq:VI.24}
  \tale_s(r) = \frac{e^2}{\aB} \sum_{n,m=0}^s v^{[l]}_{s,n} v^{[l]}_{s,m} B^{\{p\}}_q (r)\ \\*
   \Big( p = 2l+n+m;\ q = 2\zeta^{[l]}_s  \Big)\ ,   \nonumber
 \end{gather}
 and analogously for the long-range part
 \begin{gather}
  \label{eq:VI.25}
  \bale_s(r) = \frac{e^2}{r}\left(1- \sum_{n,m=0}^s v^{[l]}_{s,n} v^{[l]}_{s,m} B^{\{p+1\}}_q (r) \right)    \ \\*
   \Big( p = 2l+n+m;\ q = 2\zeta^{[l]}_s  \Big)\nonumber
 \end{gather}

The simplest case of those \emph{single-mode potentials} is obtained for~$s=0$, i.e.\ there is only the simplest
mode~$\varphi^{[l]}_0(r)$ active for the approximation~$\Phile_\sigma(r)$~(\ref{eq:III.18}),
cf.~(\ref{eq:III.26})-(\ref{eq:III.27}). For this simplest case (zero approximation~$\sigma=0$) the corresponding
single-mode potentials (\ref{eq:VI.24})-(\ref{eq:VI.25}) become~$(p\Rightarrow 2l)$
\begin{subequations}
\begin{align}
\label{eq:VI.26a}
\tale_0(r) &= \frac{e^2}{\aB}\left(v_{0.0}^{[l]} \right)^2 B^{\{2l\}}_q(r) = \frac{e^2}{\aB}
\frac{\left(2\zeta_0^{[l]}\right)^{2l+2}}{(2l+1)!}\cdot\sum_{j=0}^{2l} \frac{(\frac{r}{\aB})^{{2l-j}}}{(2\zeta_0^{[l]})^{j+1}}
\frac{(2l)!}{(2l-j)!} \exp{\left(-2\zeta_0^{[l]}\frac{r}{\aB}\right) }\\*
\label{eq:VI.26b}
\bale_0(r) &= \frac{e^2}{r} \left[1-\left(v_{0.0}^{[l]} \right)^2 B^{\{2l+1\}}_q(r)\right] = \frac{e^2}{r}\left[
1-\frac{\left(2\zeta_0^{[l]}\right)^{2l+2}}{(2l+1)!}\cdot\sum_{j=0}^{2l+1} \frac{(\frac{r}{\aB})^{{2l+1-j}}}{(2\zeta_0^{[l]})^{j+1}}
             \frac{(2l+1)!}{(2l+1-j)!} \cdot \right. \\*
  &\hspace{7cm}\left.\cdot\exp{\left(-2\zeta_0^{[l]}\frac{r}{\aB}\right) }\right]\ .  \nonumber
  \end{align}
\end{subequations}

Here one may wish to see how the single-mode potentials look like. To this end we consider the three potentials
for~$l=0,s=0;\ l=0;\ s=1$ and~$l=2,s=2$ which are generated by the single modes~$\phi^{[0]}_0(r),\phi^{[0]}_1(r)$
and~$\phi^{[2]}_2(r)$ being presented in \textbf{App.~B},see \textbf{Fig.~B2}:

\centerline{{$\mathbf{l=0,s=0}$}}
\vspace{-5mm}
\begin{subequations}
  \begin{align}
   \label{eq:VI.27a}
      \tilde{a}^{[0]}_0(r) &= \frac{(2e)^2}{\aB}\exp{\left(-4\frac{r}{\aB}\right)}\\*
      \label{eq:VI.27b}
      \bar{a}_0^{[0]}(r)  &= \frac{e^2}{r}  \left[1-\left(4\frac{r}{\aB}+1 \right)\exp{\left(-4\frac{r}{\aB}\right)} \right]\\*
      \label{eq:VI.27c}
      a_0^{[0]}(r) &= \tilde{a}^{[0]}_0(r) +  \bar{a}_0^{[0]}(r) = \frac{e^2}{r}\left[1-\exp{\left(-4\frac{r}{\aB}\right)}\right]
    \end{align}
  \end{subequations}
  
  \centerline{{$\mathbf{l=0,s=1}$}}
 \vspace{-5mm}
  \begin{subequations}
    \begin{align}
      \label{eq:VI.28a}
      \tilde{a}^{[0]}_1(r) &= \frac{4}{9}\left[1+\frac{16}{9}\left(\frac{r}{\aB}\right)^2 \right]
                             \exp{\left(-\frac{4}{3}\frac{r}{\aB}\right)}\\*
       \label{eq:VI.28b}
      \bar{a}_1^{[0]}(r) &= \frac{e^2}{r} - \frac{e^2}{\aB}\left[\frac{64}{81}\left(\frac{r}{\aB}\right)^2 +
                           \frac{16r}{27\aB} + \frac{4}{3}+\frac{\aB}{r} \right] \exp{\left(-\frac{4}{3}\frac{r}{\aB}\right)}\\*
       \label{eq:VI.28c}
      a_1^{[0]}(r) &= \tilde{a}^{[0]}_1(r) +  \bar{a}_1^{[0]}(r) =  \frac{e^2}{r}-\frac{e^2}{\aB}
                     \left[\frac{16r}{27\ab}+\frac{8}{9}+\frac{\aB}{r}\right] \exp{\left(-\frac{4}{3}\frac{r}{\aB}\right)}
    \end{align}
  \end{subequations}
  
  \vspace{5mm}
  \centerline{{$\mathbf{l=2,s=2}$}}
  
  For this case of non-zero quantum numbers it would be somewhat intricate for a graphical representation, when we would
  refer again to the use of the basis potentials~$B^{\{p\}}_q(r)$ (as was done above for the treatment of the
  cases~$l=0,s=0$ and~$l=0,s=1$). Rather it is more convenient to refer to the corresponding integral representations,
  cf.~(\ref{eq:III.40})-(\ref{eq:III.41})
\begin{subequations}
  \begin{align}
    \label{eq:VI.29a}
    \tilde{a}^{[2]}_2(r) &= e^2\int_{r'=\frac{r}{\aB}}^\infty dr'\,\left(\varphi^{[2]}_2(r') \right)^2\\*
    \label{eq:VI.29b}
    \bar{a}^{[2]}_2(r) &= \frac{e^2}{r} \int_{r'=0}^{r'=\frac{r}{\aB}}  dr'\,r'\,\left(\varphi^{[2]}_2(r') \right)^2
  \end{align}
\end{subequations}
Here the lRST wave function~$\varphi^{[2]}_2(r)$ is specified in \textbf{App.~B}, see equation (\ref{eq:b24c}). The
total potential~$a^{[2]}_2(r)$
\begin{equation}
  \label{eq:VI.30}
  a^{[2]}_2(r) = \tilde{a}^{[2]}_2(r) + \bar{a}^{[2]}_2(r)
\end{equation}


%% file: kap7.tex
\section{Effect of the Gauge-Field Energy}
\indent

If the gauge field, mediating the interaction force between ``particles'', is taken as the rigid Coulomb potential, cf.\
equations (\ref{eq:III.21a})-(\ref{eq:III.21b}) and (\ref{eq:III.24}), then the resulting energies are horribly far away from both the
experimental data and the conventional predictions (see \textbf{Table~I}). The RST hypothesis says here that when the
gauge field is taken into account as a field degree of freedom of its own, then the corresponding gauge-field energy
should bring the energy predictions in the vicinity of their conventional counterparts. In the ideal situation, when the
exact solution of the RST eigenvalue problem is at hand, one can test this hypothesis rigorously; but when we have to
resort to some approximate solution, we would be content with predictions which deviate from their conventional
counterparts by some few percents~$(\lesssim 10\%)$ but not by some hundred percents as in the case of the
rigid Coulomb potential~(\textbf{Table~I}).

In order to test that hypothesized effect of the gauge field~$A(r)$, we are satisfied with a rather simple variational
ansatz~$\Philpe_g(r)$ which admits to calculate exactly all necessary quantities; especially we want to test the claim
(\ref{eq:VI.14}) of the numerical identity of the long-range and the short-range interaction energy. Thus, our choice
for the (normalized) variational ansatz~$\Philpe_g(r)$ is:
\begin{gather}
  \label{eq:VII.1}
  \Philpe_g(r) = \frac{2^{\elp}}{\sqrt{(2\elp+1)!\,\Z(2\elp+1)}}\,\frac{g}{\aB}\,\frac{\left(g\frac{r}{\aB}\right)^{\elp}
  }{\cosh(g\frac{r}{\aB})}\\*
  \Bigg(\int_0^\infty dr\,r\left(\Philpe_g(r)\right)^2 = 1 \Bigg)\ . \nonumber
\end{gather}
Here the function~$\Z(x)$ is related to the Riemannian~$\zeta$-function~\cite{NISTZeta} through
\begin{gather}
    \label{eq:VII.2}
  \Z(x) = \left(1-2^{1-x}\right)\zeta(x)\\*
  \Big(\Z(1)=\ln 2 = 0,69314718\ldots\Big)\ . \nonumber
\end{gather}
Obviously, the variational parameter~$g$ plays here the part of the dilatation parameter~$\beta$ in the virial theorem
(Sect.~III). Observe also that both boundary conditions, i.e.\ (\ref{eq:III.18}) at the center $(r=0)$ and the
exponential decay (\ref{eq:III.28}) at infinity~$(r\to\infty)$ are satisfied by our present variational
ansatz~$\Philpe_g(r)$ (\ref{eq:VII.1}).

\vspace{5mm}
\centerline{\emph{\large Kinetic Energy }}
\vspace{5mm}

After the variational ansatz has been made precise now, one can proceed to the next task, i.e.\ the calculation of the
kinetic~$\EEkinlpe\{\Phi\}$ (\ref{eq:III.15}). Substituting therein the selected variational ansatz~$\Philpe_g(r)$
(\ref{eq:VII.1}) lets appear the corresponding kinetic function~$\Ekinlpe$ in the following form
\begin{equation}
  \label{eq:VII.3}
  \Ekinlpe(g) = g^2 \frac{e^2}{4\aB}\kaplpe\ ,
\end{equation}
with the kinetic coefficient~$\kaplpe$ being given by
\begin{equation}
  \label{eq:VII.4}
  \kaplpe =
  \begin{cases}
    \dfrac{1+2\Z(1)}{3\Z(1)} = 1,147565\ldots  \hspace{5mm} ;& \elp=0\\[5mm]
    \dfrac{2}{3}\left(1+2\,\dfrac{\Z(2\elp-1)}{\Z(2\elp+1)}\right) ;& \elp=1,2,3\ldots 
  \end{cases}
\end{equation}

\vspace{5mm}
\centerline{\emph{\large Interaction Potential }}
\vspace{5mm}

Next, one wishes to see the interaction potential~$\Alpe_g(r)$ which is due to our variational ansatz~$\Philpe_g(r)$
(\ref{eq:VII.1}). This object~$\Alpe_g(r)$ is most easily obtained by observing its splitting (\ref{eq:IV.1}) in two
parts, where the short-range part~$\tAlpe_g(r)$ (\ref{eq:IV.2})
\begin{equation}
  \label{eq:VII.5}
  \tAlpe_g(r) = e^2\int_{r'=r}^\infty dr'\,\left(\Philpe_g(r') \right)^2
\end{equation}
appears then in the following form:
\begin{gather}
  \label{eq:VII.6}
  \tAlpe_g(r) = \frac{2^{2\elp}}{(2\elp+1)!\cdot\Z(2\elp+1)}\,\left(\frac{ge^2}{\aB}\right)\MAlpe(\rho)\\*
  \Big(\rho \doteqdot \frac{g\, r}{\aB}\Big) \nonumber
\end{gather}
with the potential form-factor~$\MAlpe(\rho)$ being given by
\begin{equation}
  \label{eq:VII.7}
  \MAlpe(\rho)\doteqdot \int_{\rho'=\rho}^\infty d\rho'\frac{\rho'\,^{2\elp}}{\cosh^2(\rho')}\ ,
\end{equation}
i.e.\ explicitly
\begin{gather}
  \label{eq:VII.8}
  \MAlpe(\rho) = \frac{(2\elp)!}{2^{2\elp-1}}\sum_{n=0}^\infty (-1)^n \frac{e^{-2(n+1)\rho}}{(n+1)^{2\elp}}\cdot
  \MAlpe_n(\rho)\\*
  \Big(\MAlpe_n(\rho) \doteqdot\sum_{j=0}^{2\elp}\frac{[2(n+1)\rho]^j}{j!}  \Big)\ .\nonumber
\end{gather}
Quite analogously, the long-range potential~$\bAlpe_g(r)$ (\ref{eq:IV.3}) reads for our variational
ansatz $\Philpe_g(r)$ (\ref{eq:VII.1})
\begin{equation}
  \label{eq:VII.9}
  \bAlpe_g(r) = \frac{g e^2}{\aB}\,\frac{1}{\rho}\int_{\rho'=0}^\rho d\rho'\,\rho' \left(\Phi_g(\rho') \right)^2
\end{equation}
and is found in terms of the potential form-factor~$\MAlpe(\rho)$ as
\begin{equation}
  \label{eq:VII.10}
  \bAlpe_g(r) =  \frac{ge^2}{\aB\rho}\left(1 -  \frac{2^{2\elp}}{(2\elp+1)!\, \Z(2\elp+1)}\cdot
    \mathcal{A}^{[\elp+\frac{1}{2}]}(\rho)\right)\ ,
\end{equation}
i.e.\ explicitly
\begin{equation}
  \label{eq:VII.11}
  \bAlpe_g(r) =  \frac{g e^2}{\aB}\frac{1}{\rho}\left(1 - \frac{1}{\Z(2\elp+1)}\sum_{n=0}^\infty (-1)^n
    \frac{e^{-2(n+1)\rho}}{(n+1)^{2\elp+1}}  \mathcal{A}^{[\elp+\frac{1}{2}]}_n(\rho)\right)\ .
\end{equation}
From these explicit results for both constituents of the interaction potential~$\Alpe_g(r)$ (\ref{eq:IV.1}) i.e.
\begin{equation}
  \label{eq:VII.12}
  \Alpe_g(r) = \tAlpe_g(r) + \bAlpe_g(r)
\end{equation}
one may of course verify also the corresponding boundary conditions at the origin, cf.~(\ref{eq:IV.7}) and
(\ref{eq:IV.8}), with
\begin{subequations}
  \begin{align}
    \label{eq:VII.13a}
   \tAlpe_g(0) &= e^2\int_0^\infty dr\,\left(\Philpe_g(r) \right)^2 = \frac{2g}{\aB} e^2 \frac{\Z(2\elp)}{(2\elp+1)\cdot\Z(2\elp+1)}\\*
    \label{eq:VII.13b}
    \bAlpe_g(0) &= 0\ .
  \end{align}
\end{subequations}
Similarly, the vanishing of the short-range potential~$\tAlpe_g(r)$ (\ref{eq:VII.6}) at infinity
\begin{equation}
  \label{eq:VII.14}
  \lim_{r\to\infty}\tAlpe_g(r) = 0
\end{equation}
follows immediately from the corresponding vanishing of the potential form factor~$\MAlpe(\rho)$; and furthermore the
boundary behaviour for the long-range potential~$\bAlpe_g(r)$ (\ref{eq:VII.10}) is also immediately evident from its
pre-cursor form (\ref{eq:VII.9}) as
\begin{equation}
  \label{eq:VII.15}
  \lim_{r\to\infty}\bAlpe_g(r) = \frac{e^2}{r}\ .
\end{equation}

Thus we possess now a variational ansatz~$\Philpe_g(r)$ (\ref{eq:VII.1}) which generates an interaction
potential~$\Alpe_g(r)$ (\ref{eq:VII.2}) with just the right boundary conditions. This allows us now to calculate the
energy carried by this potential, i.e.\ the interaction energy~$\EEintlpe(g)$, cf. (\ref{eq:IV.11}):
\begin{equation}
  \label{eq:VII.16}
  \EEintlpe(g) = - \int_0^\infty dr\,r \Alpe_g(r) \left(\Philpe_g(r) \right)^2\ .
\end{equation}

\pagebreak

\begin{center}
  \label{figur9}
\includegraphics[height=10cm]{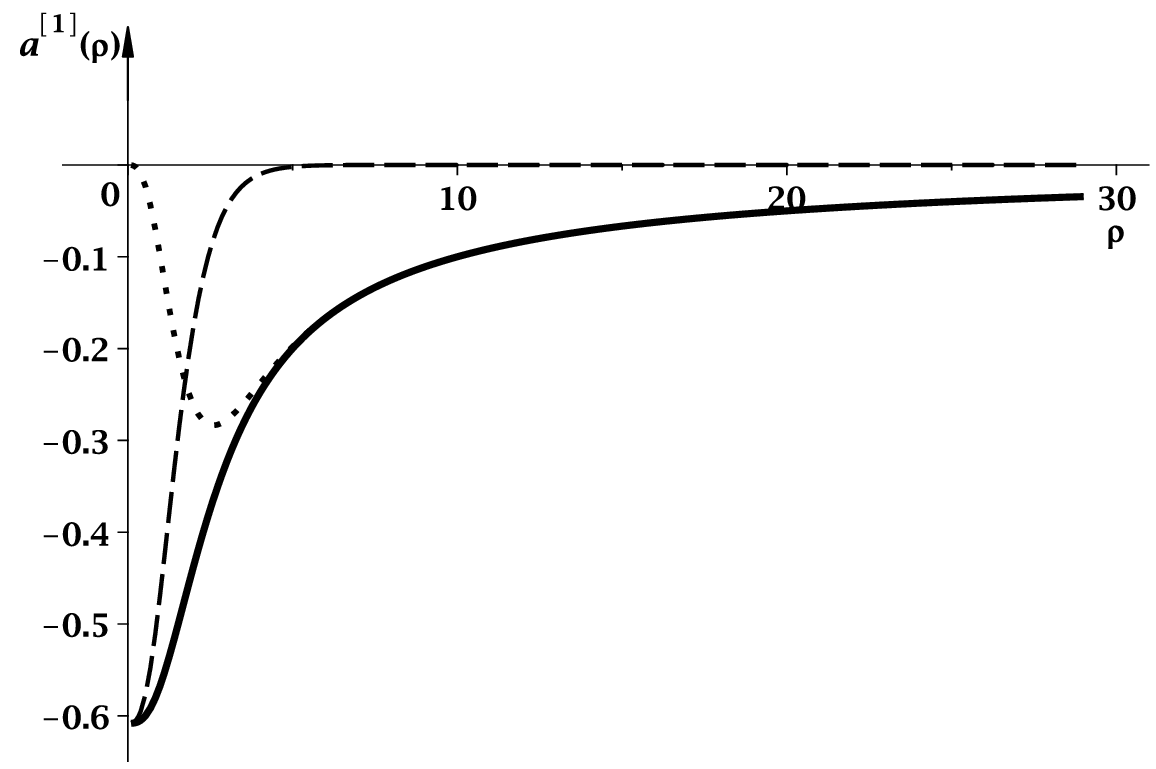}
\end{center}
{\textbf{Fig.7}\hspace{5mm} \emph{\large\textbf{Short-Range and Long-Range Potential,}}\ \
  \large\boldmath{$\elp=1$}  }

\begin{description}
\item[]\noindent
  \hspace{-1ex}Both potentials $\tAlpe_g(r)$ (\ref{eq:VII.6}) and $\bAlpe_g(r)$ (\ref{eq:VII.10}) are represented in rescaled form as
  $\ta^{[1]}(\rho)$ (broken line) and~$\ba^{[1]}(\rho)$ (dotted) with their sum
  $a^{[1]}(\rho)=\ta^{[1]}(\rho)+\ba^{[1]}(\rho)$ \textbf{boldface}. These rescaled forms~$\ta^{[1]}(\rho)$ and
  $\ba^{[1]}(\rho)$ read
\begin{equation}
    \begin{split}
      \label{eq:VII.17}
    \ta^{[1]}(\rho) &\doteqdot -\frac{\tA^{[1]}_g(\rho)}{\left(\frac{ge^2}{\aB}\right) } = -\frac{2}{3Z(3)}\int_{\rho'=\rho}^\infty d\rho'\,
    \frac{\rho'^2}{\cosh^2(\rho')}\\*
      &=-\frac{2}{3Z(3)}\sum_{n=0}^\infty (-1)^n e^{-2(n+1)\rho} \cdot \left(\frac{1}{(n+1)^2}+\frac{2\rho}{n+1}+2\rho^2 \right)
\end{split}
\end{equation}
and
\begin{equation}
  \begin{split}
  \label{eq:VII.18}
   \ba^{[1]}(\rho) &\doteqdot  -\frac{\bA^{[1]}_g(\rho)}{\left(\frac{ge^2}{\aB}\right) }=
   -\frac{2}{3Z(3)}\frac{1}{\rho}\int_{\rho'=0}^\rho d\rho'\frac{\rho'^3}{\cosh^2(\rho')}\\*
   &= -\frac{1}{\rho}\left(1-\frac{1}{Z(3)} \sum_{n=0}^\infty (-1)^n e^{-2(n+1)\rho}
     \left[\frac{1}{(n+1)^3}+\frac{2\rho}{(n+1)^2} + \frac{2\rho^2}{n+1}+\frac{4}{3}\rho^3 \right] \right)\ .
  \end{split}
\end{equation}
Both partial potentials $\ta^{[1]}(\rho)$ (\ref{eq:VII.7}) and $\ba^{[1]}(\rho)$ (\ref{eq:VII.8}) have their own
characteristic properties: The short-range part~$\ta^{[1]}(\rho)$ (broken line) vanishes \emph{very rapidly} for
increasing~$\rho$, cf.~(\ref{eq:VII.17}), but is non-zero at the origin (\ref{eq:VII.13a}), and thus defines
the ground of the total potential well~$a^{[1]}(\rho) = \ta^{[1]}(\rho)+ \ba^{[1]}(\rho)$ (bold face). On the other
hand, the long-range part~$\ba^{[1]}$ (dotted) vanishes at the origin, (\ref{eq:VII.13b}), but adopts the Coulomb form
(\ref{eq:VII.5}) at infinity and thus dominates there out the asymptotic behaviour of the total potential~$a^{[1]}(\rho)$.
\end{description}

For a more profound point of view, this electrostatic arrangement of potentials must be complemented by including
also the centrifugal potential~$(\sim 1/r^2)$. The point here is that the interaction potential
$A^{[1]}_g(r)(=\tA^{[1]}_g(r)+\bA^{[1]}_g(r))$ adopts its minimum at the origin~$(r=0)$ whereas the wave
function~$\Phi^{[1]}_g(r)$, generating that potential~$A^{[1]}_g(r)$, has its maximum far away from the origin, see
\textbf{Fig.8} below.

Surely, it is plausible that the interaction energy~$\Eint$ of the wavefunction~$\Phi(r)$ and the effective
potential~$\mathbb{A}(r)$ will be as small as possible when that potential~$\mathbb{A}(r)$ adopts its \emph{minimum}
just in that region where~$\Phi(r)$ has its \emph{maximum}. This logical arrangement comes up to a
\emph{self-consistency} problem: the effective potential~$\mathbb{A}(r)$ balls up the wave
function~$\Phi(r)$ in such a way that this wave function conversely generates just that balling potential~$\mathbb{A}(r)$
namely via the Poisson equation (\ref{eq:II.18}) for its electrostatic constituent~$A(r)$, see
\textbf{Fig.8} below.
\begin{center}
  \label{figur10}
\includegraphics[height=10cm,width=15cm]{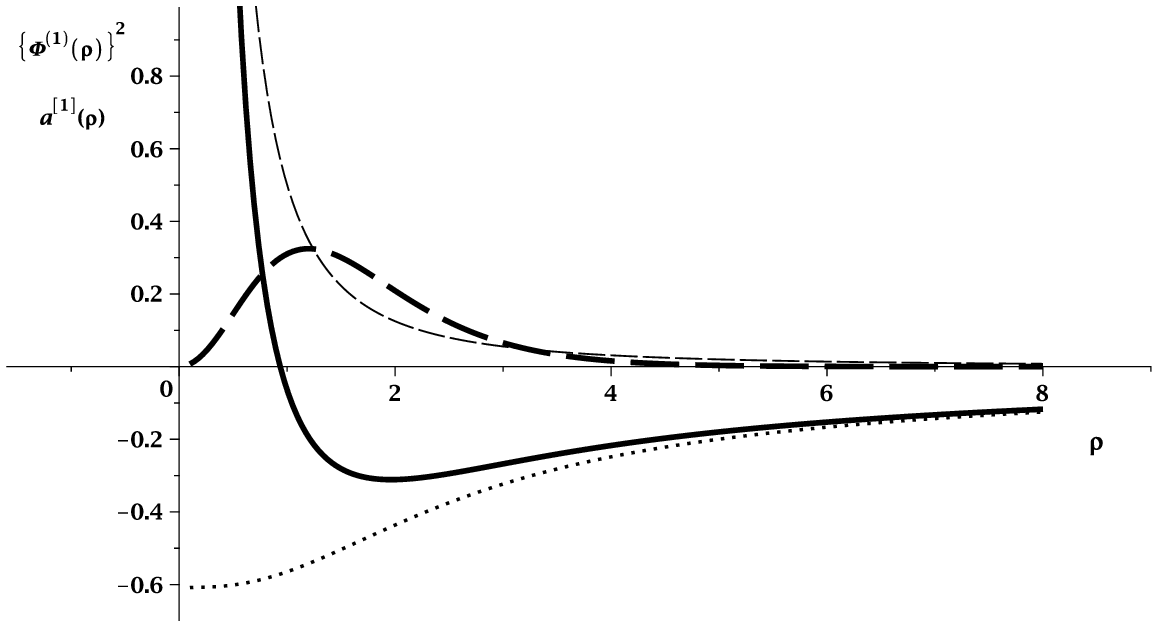}
\end{center}
{\textbf{Fig.8}\hspace{5mm} \emph{\large\textbf{Effective Potential}}\ \
  \large\boldmath{$\mathbb{A}^{[1]}(\rho)$}  \emph{\large\textbf{and Wave Function}}
  \large\boldmath{$\left(\Phi^{[1]}_g(\rho)\right)^2$}   }

The wave function~$(\Phi_g^{[1]})^2$ (\ref{eq:VII.1}), boldface broken line, generates the total electrostatic
potential~$a^{[1]}(\rho)=\ta^{[1]}(\rho)+\ba^{[1]}(\rho)$, dotted line, which adopts its minimum at the
origin$\rho=0$. The sum of this electrostatic potential~$a^{[1]}(\rho)$ and the centrifugal
potential~$\sim \frac{1}{\rho^2}$, thin broken line, yields the effective
potential~$a^{[1]}(\rho) = \frac{\mathbb{A}^{[1]}(\rho)}{\frac{ge^2}{\aB}}$, \textbf{boldface solid line}, which in turn
is responsible for concentrating the generating wave function~$\Phi^{[1]}(\rho)$ around its minimum. Observe however,
that this mechanism of self-containment is an artificial effect being due to the reduction of the 2-particle problem
(positronium) to a 1-particle problem, cf.~(\ref{eq:II.15}).

\pagebreak
\centerline{\emph{\large Energy Spectrum }}
\vspace{5mm}

With both the short-range and long-range potentials~$\tAlpe_g(r)$ (\ref{eq:VII.6}) and~$\bAlpe_g(r)$ (\ref{eq:VII.1}) being
explicitly known, one has now all prerequisites at hand in order to calculate the energy spectrum~$\Elpeist(g)$
(\ref{eq:III.14}).

Here it is helpful to recall the fact that the interaction energy~$\Eintlpe(g)$ (\ref{eq:VII.6}) has been revealed as the
sum of two numerically identical parts, i.e.\ the ``short-range'' part~$\tEintlpe(g)$, cf.~(\ref{eq:IV.13a}) and the
``long-range'' part~$\bEintlpe$ (\ref{eq:IV.13b}). Therefore it is sufficient to calculate only the short-range
part~$\tEintlpe(g)$ yielding
\begin{equation}
  \label{eq:VII.19}
  \Eintlpe(g) = 2\tEintlpe = -2\int_0^\infty dr\,r \tAlpe_g(r) \left( \Philpe_g(r)\right)^2\ .
\end{equation}
Substituting herein our present variational ansatz~$\Philpe_g(r)$ (\ref{eq:VII.1}) lets appear this ``short-range''
interaction energy in the following form
\begin{equation}
  \label{eq:VII.20}
  \tEintlpe(g)  = g\cdot\tEintlpe(1) =  -\left(\frac{2^{2\elp}}{(2\elp+1)!Z(2\elp+1)}
  \right)^2\frac{ge^2}{\aB}\teeintlpe\ .
\end{equation}
Here, the ``short-range'' interaction coefficient~$\teeintlpe$ is defined through the following double integral
\begin{equation}
  \label{eq:VII.21}
  \teeintlpe \doteqdot \int_0^\infty d\rho\, \frac{\rho^{2\elp+1}}{\cosh^2\rho}\MAlpe(\rho)\ ,
\end{equation}
which may be expressed also in terms of a finite sum of infinite double sums~$\tMDlpe_j$:
\begin{equation}
  \label{eq:VII.22}
   \teeintlpe = 2^{1-4\elp}(2\elp)!\sum_{j=0}^{2\elp} \frac{(2\elp+j+1)!}{j!}\,\tMDlpe_j
 \end{equation}
 with the double sums~$\tMDlpe_j$ being given here by
 \begin{equation}
   \label{eq:VII.23}
   \tMDlpe_j = \sum_{m,n=1}^\infty (-1)^{m+n}\frac{1}{n^{2\elp-j}}\cdot \frac{m}{(m+n)^{2\elp+j+2}}\ .
 \end{equation}

 The kinetic energy~$\Ekinlpe(g)$ (\ref{eq:VII.3}) and the interaction energy~$\tEintlpe(g)$ (\ref{eq:VII.20}) build now up
 the total energy~$\Elpeii(g)$ in the following form
 \begin{equation}
   \label{eq:VII.24}
   \Elpeii(g) =  2\Ekinlpe(g) + \Eintlpe(g) = 2g^2\Ekinlpe(1)+2g\tEintlpe(1)\ .
 \end{equation}
 The energy-minimalizing value~$g_*$ of the variational (i.e.\ dilatational) parameter~$g$ is thus found as
 \begin{equation}
   \label{eq:VII.25}
   g_*^{[\elp]} = -\frac{\tEintlpe(1)}{2\Ekinlpe(1)} = \sqrt{-2\,\frac{\aB}{e^2}\frac{\Elpeiist}{\kaplpe}  }\ ,
 \end{equation}
 and the corresponding minimal energy~$\Elpeiist$ is then given by
 \begin{equation}
     \label{eq:VII.26}
     \Elpeiist = -\frac{2e^2}{\aB}\left(\frac{2^{2\elp}}{(2\elp+1)!\,Z(2\elp+1)} \right)^4\frac{\left(\teeintlpe\right)^2}{\kaplpe}\ .
 \end{equation}
The kinetic energy~$\Ekinlpest$ in the state of minimal energy is half the value of the interaction
 energy~$\tEintlpest$
 \begin{equation}
   \label{eq:VII.27}
   \Ekinlpest = -\frac{1}{2}\tEintlpest
 \end{equation}
 so that the energy~$\Elpeiist$ is revealed as minus the kinetic energy
 \begin{equation}
   \label{eq:VII.28}
   \Elpeiist = -2\Ekinlpest = \tEintlpest\ .
 \end{equation}
 The following \textbf{Table~IX} presents the numerical results:
\fontsize{10pt}{12.2pt}\selectfont
\begin{flushleft}
  \label{table9}  
  \begin{tabular}{|c||c|c|c|c|c|c|}
    \hline
    $\lP\ (=n-1)$ & $Z(2\elp+1)$ & $\teeintlpe$ & $\kaplpe$ & $ \Elpeiist$ [eV] & $E^{(n)}_{\rm conv}$ [eV] & $\frac{\Elpeiist-E^{(n)}_{\rm conv}}{E^{(n)}_{\rm conv}}$, \%  \\
    & (\ref{eq:VII.2}), (\ref{eq:a11a}) & (\ref{eq:VII.22})-(\ref{eq:VII.23}) & (\ref{eq:VII.4}) & (\ref{eq:VII.26}) & (\ref{eq:b17}) &  \\
    \hline\hline
0 & 0.50000 & 1.93147e-01 & 1.14757 & -7.6644 & -6.8028 & 12.66 \\ \hline  
1 & 0.69315 & 3.96967e-01 & 1.69179 & -1.5158 & -1.7007 & -10.87 \\ \hline  
2 & 0.82247 & 7.90743e+00 & 1.90320 & -0.6328 & -0.7559 & -16.29 \\ \hline  
3 & 0.90154 & 6.87779e+02 & 1.97250 & -0.3496 & -0.4252 & -17.78 \\ \hline  
4 & 0.94703 & 1.81017e+05 & 1.99265 & -0.2234 & -0.2721 & -17.92 \\ \hline  
5 & 0.97212 & 1.14775e+08 & 1.99810 & -0.1557 & -0.1890 & -17.61 \\ \hline  
6 & 0.98555 & 1.50184e+11 & 1.99952 & -0.1150 & -0.1388 & -17.18 \\ \hline  
7 & 0.99259 & 3.63111e+14 & 1.99988 & -0.0884 & -0.1063 & -16.81 \\ \hline  
  \end{tabular}
\end{flushleft}
\fontsize{12pt}{16.8pt}\selectfont

 \pagebreak
\centerline{\emph{\large Limited Usefulness of the Variational Method }}
\vspace{5mm}

The results of the above \textbf{Table~IV} do meet with the expectations in one respect; but on the other hand one
cannot be satisfied with these results. Firstly, the comparison with the former results of \textbf{Table~I} shows that
the deviations (last column) from the conventional predictions have been lowered from some \emph{hundred} percents to
some \emph{ten} percents. Undoubtedly, this effect is due to the regard of the interaction potential as a proper
dynamical quantity as opposed to the use of the rigid Coulomb potential~$(\frac{e^2}{r})$ within the conventional
formalism such as the Schr\"odinger-like eigenvalue equation (\ref{eq:III.25}). But secondly, the still large
deviations of some ten percents may well be considered unacceptable when RST is claimed to have something to do with
physical reality. Observe also that the energy prediction of -7,6644 eV for the groundstate~$(\elp=0)$ is \emph{below}
the conventional counterpart (-6,8029 eV) whereas the predictions for the excited states~$(\elp\ge 1)$ are \emph{above}
their conventional analogues. Are these remaining deficiencies to be considered a failure of the theory itself (i.e.\
RST); or is this merely a consequence of the choice of an unapt variational ansatz (i.e.~(\ref{eq:VII.1}))?  Indeed it
seems to us that rather the latter viewpoint is the right one. To show this we used two different non-variational
algorithms (a Self-Consistent Field approximation and a Krylov Eigenwert Solver) to solve the collapsed
eigenvalue equations~(\ref{eq:II.18})-(\ref{eq:II.19}) and also the full non-collapsed equations
(\ref{eq:II.1a})-(\ref{eq:II.2b}) see {\bf Appendix~D}, which gave a remarkable good accordance within an error of about
10-17\% stemming from the spherical approximation of the schrödinger equations and their poissons
companians (\ref{eq:II.1a})-(\ref{eq:II.2b})~\cite{MaSo2}. 

The reason for this conclusion is that even the optimal choice~$g_*^{[\elp]}$ (\ref{eq:VII.25}) for the asymptotic
behaviour can not bring our selected ansatz~$\Philpe_g(r)$ (\ref{eq:VII.1}) to an acceptable neighborhood of the exact
solution for our positronium problem (\ref{eq:II.1a})-(\ref{eq:II.2b}). Indeed, such a criterion for an acceptable
approximation to the exact solution may be based on a comparison of the asymptotic forms of the wave functions at
infinity~$(r\to\infty)$. More concretely, one will demand that the exponential ``decay rate''~$ g_*^{[\elp]}$
(\ref{eq:VII.25}) of any variational ansatz, such as~$\Philpe_g(r)$ (\ref{eq:VII.1}), should at least approximately agree
with the decay rate~$g_o^{[\elp]}$ of the asymptotically exact solution~$\Phiolpe(r)$ (\ref{eq:III.28}):
\begin{equation}
  \label{eq:VII.29}
  g_o^{[\elp]}=\frac{1}{\elp+\frac{1}{2}}\ .
\end{equation}
Of course when both decay rates~$g_*^{[\elp]}$ and~$g_o^{[\elp]}$ are distinctly different, one will not accept the selected
ansatz~$\Philpe_g(r)$ as a sufficiently good approximation of the exact solution~$\Philpe(r)$. The following \textbf{Table~X} presents
a comparison of the decay rates:

\begin{flushleft}
  \label{table10}
  \begin{tabular}{|c||c|c|c|c|c|c|c|c|}
    \hline
    $\elp$ &0 &1 &2 &3 &4 &5 & 6 & 7 \\ \hline\hline
    $g_o^{[\elp]}$ (\ref{eq:VII.29}) &2,000 &0,666 &0,400 &0,286 &0,222 &0,182 &0,154 & 0,133\\ \hline
    $g_*^{[\elp]}$ (\ref{eq:VII.25}) &0,701 &0,267 &0,156 &0,114 &0,091 &0,076 &0,065 & 0,057\\ \hline
    $\frac{g_o^{[\elp]}-g_*^{[\elp]}}{g_o^{[\elp]}}\,\%$ &65 &61 &61 &60 &59 &58 &58 & 57\\ \hline      
  \end{tabular}
\end{flushleft}
{  {\large \textbf{Table~X}}\hspace{5mm} \emph{\large\textbf{Comparison of the Decay Rates of the Variational Ansatz}}
  \large\boldmath{$\Philpe_g(r)$} \emph{\large\textbf{ (\ref{eq:VII.1})  and the asymptotically Exact Solution   } 
  \boldmath{$\Phiolpe(r)$} { \textbf{(\ref{eq:III.20})}} }}\\*

\indent The results, shown in the above \textbf{Table~III}, demonstrate that the decay rates~$g_o^{[\elp]}$
(\ref{eq:VII.30}) and~$g_*^{[\elp]}$ (\ref{eq:VII.25}) differ by some 60 percent. This is a considerable deviation so that
one is not willing to accept the underlying variational ansatz~$\Philpe_g(r)$ (\ref{eq:VII.1}) as an acceptable
approximation to the unknown exact solution~$\Philpe(r)$. And consequently one would not consider the corresponding
energy predictions of~\textbf{Table~II} as basis for judgeing over the underlying formalism (i.e.~RST) as a candidate for
a physically useful theory.

The conclusion, to be drawn apparently from this result, is that for a judgement one should look for a better
variational ansatz which strictly obeys the boundary conditions, being discussed in Sect.~III, provided one wishes to
stick to the variational method. However, we will readily show that respecting the boundary conditions within
the framework of the variational method is also not sufficient to improve the situation.

But the main result of the presented example~$\Philpe_g(r)$ (\ref{eq:VII.1}) must apparently persist, namely that the
inclusion of the energy content of the gauge field (as the carrier of the interactions) does well improve the energy
predictions, e.g.\ \textbf{Table~II}, irrespective of whether or not the boundary conditions are implemented in the
variational ansatz. But as a counter-example for this supposed effect, we reconsider the precedent wave
function~$\Phiolpe(r)$ (\ref{eq:III.20}) with no variational parameter but with regard of the proper boundary conditions
and the inclusion of the gauge-field energy~$\Eintolpe$
\begin{equation}
  \label{eq:VII.30}
  \Eintolpe = 2 \tEintolpe = -\int_0^\infty dr\,r \Aolpe(r)\left(\Phiolpe(r)\right)^2\ .
\end{equation}
And even the inclusion of these latter two properties (i.e.\ regard of the boundary conditions and of the dynamical
interaction energy) the energy predictions will not become better.

For a demonstration of this disappointing statement, the interaction energy~$ \Eintolpe$ (\ref{eq:VII.30}) has to be
complemented by the kinetic energy
\begin{equation}
  \label{eq:VII.31}
  \Ekinolpe = \frac{\hbar^2}{2M}\int_0^\infty dr\,r\left[\left(\frac{d\Phiolpe(r)}{dr}\right)^2 +
    \elp^2\left(\frac{\Phiolpe(r)}{r}\right)^2\right]
\end{equation}
so that the total energy~$\Eolpe$ appears essentially as the sum of both contributions, cf.~(\ref{eq:III.72})
\begin{equation}
  \label{eq:VII.32}
  \Elpeoii = 2\Ekinolpe + 2\tEintolpe\ .
\end{equation}
Here, the kinetic energy (\ref{eq:VII.31}) is easily found by straightforward calculation as
\begin{equation}
  \label{eq:VII.33}
  \Ekinolpe = \frac{1}{\left(\elp+\frac{1}{2}\right)^2}\, \frac{\hbar^2}{2M\aB^2} =
   \frac{1}{\left(\elp+\frac{1}{2}\right)^2}\cdot\frac{e^2}{2\aB}\ .
\end{equation}

But, obviously, the interaction energy (\ref{eq:VII.30}) requires some more attention, since one first has to calculate
the interaction potential~$\Aolpe(r)$. The simplest way to do this refers to the splitting (\ref{eq:IV.1}) in a short-range
potential~$\tAolpe$ and a long-range potential~$\bAolpe(r)$
\begin{equation}
  \label{eq:VII.34}
  \Aolpe(r) = \tAolpe(r) + \bAolpe(r)\ .
\end{equation}
The short-range part~$\tAolpe(r)$ is found by means of the prescription (\ref{eq:IV.2}) as
   \begin{gather}
   \label{eq:VII.35}
   \tAolpe(r) = e^2\int_{r'=r}^\infty dr'\,\left(\Phiolpe(r)\right)^2
   =\frac{e^2}{\aB}\left(\frac{1}{\elp+\frac{1}{2}}\right)^2  \exp\left[-\left(\frac{2r}{a_{\wp}}\right)\right]\cdot \sum_{k=0}^{2\elp}
   \frac{1}{k!}\left(\frac{2r}{a_{\wp}}\right)^{k}  \\*
   \Bigg( a_{\wp} \doteqdot \left(\elp+\frac{1}{2}\right)\aB\Bigg)\ .\nonumber
   \end{gather}

 Similarly, the long-range part~$\bAolpe$ is found from its definition (\ref{eq:IV.3}) as
 \begin{equation}
   \label{eq:VII.36}
   \bAolpe(r) = \frac{e^2}{r}\left[1- \exp\left(-\frac{2r}{a_{\wp}}\right)\cdot \sum_{k=0}^{2\elp+1}
     \frac{1}{k!}\left(\frac{2r}{a_{\wp}} \right)^k \right]
\end{equation}

But now that both potential constituents~$\tAolpe$ and~$\bAolpe$ are explicitly known, one may proceed to calculate the
corresponding interaction energies~$\tEintolpe$ and~$\bEintolpe$, cf.~(\ref{eq:IV.13a})-(\ref{eq:IV.13b})
\begin{subequations}
  \begin{align}
    \label{eq:VII.37a}
    \tEintolpe &= -\int_0^\infty dr\,r \tAolpe(r)\left(\Phiolpe\right)^2
    = -\frac{e^2}{\aB}\left(\frac{1}{\elp+\frac{1}{2}}\right)^2\frac{1}{2^{2\elp+2}}\frac{1}{(2\elp+1)!}
                 \sum_{k=0}^{2\elp}\frac{(k+2\elp+1)!}{k!\,2^k}\\*
        \label{eq:VII.37b}
    \bEintolpe &= -\int_0^\infty dr\,r \bAolpe(r)\left(\Phiolpe\right)^2
                 =-\frac{e^2}{\aB}\left(\frac{1}{\elp+\frac{1}{2}}\right)^2\left(1-\frac{1}{(2\elp)!}\,\frac{1}{2^{2\elp+1}}
                  \sum_{k=0}^{2\elp+1}\frac{(2\elp+k)!}{k!\,2^k}\right)\ .
  \end{align}
\end{subequations}
Of course, the general identity (\ref{eq:IV.14}) between the short-range and long-range interaction energies must be
satisfied also in the present special case i.e.
\begin{equation}
  \label{eq:VII.38}
   \tEintolpe \equiv  \bEintolpe\ .
 \end{equation}
 Finally, the energy spectrum~$\Elpeoii$ (\ref{eq:VII.32})
 \begin{equation}
   \label{eq:VII.39}
   \Elpeoii = 2\left(\Ekinolpe+\tEintolpe \right)
 \end{equation}
 can now be computed and is shown in \textbf{Table~XI} below.
 \begin{flushleft}\label{table11}
  \begin{tabular}{|c||c|c|c|}
    \hline
    $\elp$ & $\Ekinolpe$ [eV] (\ref{eq:VII.33}) & $\tEintolpe$ [eV]  (\ref{eq:VII.37a})-(\ref{eq:VII.37b}) &$\Elpeoii$[eV] (\ref{eq:VII.39})  \\ \hline\hline
0 & 54.423200000000000 & -27.211600000000000 & 54.423200000000000\\ \hline 
1 & 6.047022222222220 & -4.157327777777780 & 3.779388888888840\\ \hline 
2 & 2.176928000000000 & -1.641199625000000 & 1.071456750000000\\ \hline 
5 & 0.449778512396694 & -0.374131121183033 & 0.151294782427322\\ \hline 
10 & 0.123408616780045 & -0.108305170377671 & 0.030206892804749\\ \hline 
20 & 0.032375490779298 & -0.029531517837095 & 0.005687945884406\\ \hline 
30 & 0.014625960763236 & -0.013571586946813 & 0.002108747632845\\ \hline 
40 & 0.008294955037342 & -0.007775764955821 & 0.001038380163042\\ \hline 
50 & 0.005335084795608 & -0.005035949119186 & 0.000598271352844\\ \hline 
60 & 0.003717177788402 & -0.003526720734623 & 0.000380914107559\\ \hline 
70 & 0.002737447814496 & -0.002607497796488 & 0.000259900036017\\ \hline 
80 & 0.002099579491532 & -0.002006295469469 & 0.000186568044127\\ \hline 
90 & 0.001661219132505 & -0.001591602538151 & 0.000139233188709\\ \hline 
100 & 0.001347075567436 & -0.001293502204280 & 0.000107146726314\\ \hline 
150 & 0.000600690941601 & -0.000581164974918 & 0.000039051933366\\ \hline 
200 & 0.000338450631526 & -0.000328917999529 & 0.000019065263994\\ \hline 
1000 & 0.000013592204398 & -0.000013420783294 & 0.000000342842207\\ \hline 
  \end{tabular}
\end{flushleft}
  \pagebreak
{\large\textbf{Table~XI}\hspace{5mm} \emph{\large\textbf{Energy Spectrum}}
  \large\boldmath{$\Elpeoii$} \emph{\large\textbf{ (\ref{eq:VII.39})  due  to the Trial Function   } 
    \large\boldmath{$\Phiolpe(r)$} \textbf{(\ref{eq:III.26})}}}
  \begin{description}
  \item\hspace{7mm}
    The spectrum~$\Elpeoii$ (\ref{eq:VII.39}) appears as a kind of reflection (at zero energy) of a normal
    spectrum such as~$\Elpeiist$, cf.~\textbf{Table~II}: for quantum number~$\elp=0$, one gets the highest energy
    (54,4232 eV); and for increasing quantum number~$(\elp=1,2,3,\ldots)$ the associated~$\Elpeoii$ energies become
    smaller tending to zero for~$\elp\to\infty$. The reason is because in this limit, both energy
    contributions~$\Ekinolpe$ and~$\Eintolpe$ become identical up to sign.
  \end{description}

Such an absurd spectrum for a bound two-particle system must of course be rejected. But the precedent
spectrum~$\Elpeiist$, \textbf{Table~II}, demonstrates by its plausibility (despite its inexactness) that the RST
eigenvalue system (\ref{eq:II.17})-(\ref{eq:II.18}) could well be physically meaningful. Therefore the absurdity of
the present spectrum~$\Elpeoii$, \textbf{Table~XI}, must be a consequence of a rather ill approximation
procedure. Therefore, the diseased point must now be identified and cured.

Indeed, the nonsense spectrum~$\Elpeoii$ (\ref{eq:VII.39}), \textbf{Table~XI} comes about by combining the kinetic
energy~$\Ekinolpe$ (\ref{eq:VII.31}) with the interaction energy~$\Eintolpe$ (\ref{eq:VII.37a})-(\ref{eq:VII.37b}) due to the
potential~$\Aolpe(r)$ (\ref{eq:VII.34})-(\ref{eq:VII.36}). The supposition is now that it is just this dubious combination of
kinetic and interaction energy which spoils the outcome of a reasonable energy spectrum because that kinetic
energy~$\Ekinolpe$ (\ref{eq:VII.31}) and its interaction counterpart~$\Eintolpe$ (\ref{eq:VII.37a})-(\ref{eq:VII.37b}) do not
fit together from a more systematic point of view. Such a viewpoint must now be elaborated in form of a systematic
approximation procedure, i.e.\ a kind of ``perturbation expansion''.

%% file: kap8.tex
\section{Systematic Approximation Procedure}
\indent

In order to clarify our supposition why the kinetic energy~$\Ekinolpe$ (\ref{eq:VII.31}) and the interaction
energy~$\Eintolpe$ (\ref{eq:VII.37a})-(\ref{eq:VII.37b}) are thought to be inconsistent with each other, one first may
reconsider the interaction potential~$\Aolpe(r)$ (\ref{eq:VII.35})-(\ref{eq:VII.36}). According to (\ref{eq:VII.34}), this
potential splits up in two parts~$\tAolpe$ (\ref{eq:VII.35}) and~$\bAolpe$ (\ref{eq:VII.36}) which are of the following form:
\begin{subequations}
  \begin{align}
    \label{eq:VIII1a}
    \tAolpe(r) &= \taolpe(r) \exp\left(-\frac{2r}{\awp} \right)\\*
    \label{eq:VIII1b}
    \bAolpe(r) &= \frac{e^2}{r} + \baolpe(r) \exp\left(-\frac{2r}{\awp} \right)  
  \end{align}
\end{subequations}
where the ``amplitude'' fields~$\taolpe(r)$ and~$\baolpe(r)$ may be read off from equations
(\ref{eq:VII.35})-(\ref{eq:VII.36}) as
\begin{subequations}
  \begin{align}
    \label{eq:VIII.2a}
    \taolpe(r) &= \frac{e^2}{\aB}\left(\frac{1}{\elp+\frac{1}{2}}
                 \right)^2\sum^{2\elp}_{k=0}\frac{1}{k!}\left(\frac{2r}{\awp} \right)^k\\*
    \label{eq:VIII.2b}
    \baolpe(r) &= -\frac{e^2}{r} \sum^{2\elp+1}_{k=0}\frac{1}{k!}\left(\frac{2r}{\awp} \right)^k\ .    
  \end{align}
\end{subequations}

The idea is now that these potentials should be conceived as the first order approximations of the exact
potentials~$\tAlpe(r)$ and~$\bAlpe(r)$ which themselves are representable in terms of a mode ``expansion'' as
\begin{subequations}
  \begin{align}
    \label{eq:VIII.3a}
    \tAlpe(r) &= \sum_{n=0}^\infty \talpe_{2n}(r)\cdot \exp\left(-\frac{2nr}{\awp} \right)  \\*
    \label{eq:VIII.3b}
    \bAlpe(r) &= \sum_{n=0}^\infty \balpe_{2n}(r)\cdot \exp\left(-\frac{2nr}{\awp} \right) \ .
  \end{align}
\end{subequations}
The total potential
\begin{equation}
  \label{eq:VIII.4}
  \Alpe(r) = \tAlpe(r) + \bAlpe(r)
\end{equation}
can then be represented by a mode expansion as
\begin{equation}
  \label{eq:VIII.5}
  \Alpe(r) = \sum_{n=0}^\infty \alpe_{2n}(r)\cdot \exp\left(-\frac{2nr}{\awp} \right)
\end{equation}
with the amplitude fields~$\alpe_{2n}(r)$ being given in a self-evident way as~$(n=0,1,2,3\ldots)$
\begin{equation}
  \label{eq:VIII.6}
  \alpe_{2n}(r) =   \talpe_{2n}(r) +   \balpe_{2n}(r)\ .
\end{equation}
It should be also self-suggesting to introduce N-th order approximation of the potentials by
\begin{equation}
  \label{eq:VIII.7}
  \Alpe_N(r) =  \sum_{n=0}^N \alpe_{2n}(r)\cdot \exp\left(-\frac{2nr}{\awp} \right)
\end{equation}
\begin{equation}
  \label{eq:VIII.8}
  \tAlpe_N(r) =  \sum_{n=0}^N \talpe_{2n}(r)\cdot \exp\left(-\frac{2nr}{\awp} \right)
\end{equation}
\begin{equation}
  \label{eq:VIII.9}
  \bAlpe_N(r) =  \sum_{n=0}^N \balpe_{2n}(r)\cdot \exp\left(-\frac{2nr}{\awp} \right)\ .
\end{equation}

With these arrangements, it seems now plausible to identify the lowest-order approximations by comparison with those
potentials (\ref{eq:VIII.2a})-(\ref{eq:VIII.2b}) due to our former trial ansatz~$\Phiolpe(r)$ (\ref{eq:III.20}), i.e.\ we
put for the zeroth approximation~$(N=0)$
\begin{subequations}
  \begin{align}
    \label{eq:VIII.10a}
    \talpe_0 &= 0\\*
    \label{eq:VIII.10b}
    \balpe_0 &= \frac{e^2}{r}
  \end{align}
\end{subequations}
and for the first approximation~$(N=1)$
\begin{subequations}
 \begin{align}
    \label{eq:VIII.11a}
    \talpe_2 &\equiv \taolpe(r) = \frac{e^2}{\aB}\left(\frac{1}{\elp+\frac{1}{2}}\right)^2
                                 \sum^{2\elp}_{k=0}\frac{1}{k!}\left(\frac{2r}{\awp} \right)^k\\*
    \label{eq:VIII.11b}
    \balpe_2 &\equiv \baolpe(r) = -\frac{e^2}{r} \sum^{2\elp+1}_{k=0}\frac{1}{k!}\left(\frac{2r}{\awp} \right)^k\ .
  \end{align} 
\end{subequations}

Turning now to the matter field~$\Phi(r)$, the intimate relation (\ref{eq:IV.7})-(\ref{eq:IV.8}) between the potential
and the matter field suggests to expand the matter field in an analogous way in terms of those  exponential modes as
follows
\begin{equation}
  \label{eq:VIII.12}
  \Philpe(r) = \sum_{n=0}^\infty\philpe_{2n+1} e^{-(2n+1)\frac{r}{\awp}}
\end{equation}
with the N-th approximation~$\Philpe_N$ being defined again through
\begin{equation}
  \label{eq:VIII.13}
  \Philpe_N(r) = \sum_{n=0}^N\philpe_{2n+1}(r) e^{-(2n+1)\frac{r}{\awp}}\ .
\end{equation}
Thus, the lowest-order approximation~$(N=0)$ reads
\begin{equation}
  \label{eq:VIII.14}
  \Philpe_0 = \philpe_1(r) \cdot e^{-\frac{r}{\awp}}\ .
\end{equation}
and is identical to the former trial function~$\Phiolpe(r))$ (\ref{eq:III.26}) with the amplitude field~$\philpe_1(r)$
being given by
\begin{equation}
  \label{eq:VIII.15}
  \philpe_1(r) = \frac{\dfrac{2}{\awp} }{\sqrt{(2\elp+1)}}\left(\frac{2r}{\awp} \right)^{\elp}\ .
\end{equation}

Furthermore, those intimate relations (\ref{eq:IV.7})-(\ref{eq:IV.8}) between the potentials~$\tAlpe(r),\bAlpe(r)$ and
the wave function~$\Philpe(r)$ must induce analogous relations between the amplitude
fields~$\talpe_{2n}(r),\balpe_{2n}(r)$ of the potentials and the amplitude field~$\philpe_{2n+1}$ of the wave
function~$\Philpe(r)$ (\ref{eq:VIII.12}). Indeed one finds simply by differentiation and comparison mode by mode to the
left-hand sides of (\ref{eq:VIII.7})-(\ref{eq:VIII.8})
\begin{subequations}
  \begin{align}
    \label{eq:VIII.16a}
    \frac{d\,\talpe_{2(n+1)}(r)}{dr} - \frac{2(n+1)}{\awp}\,\talpe_{2(n+1)}(r) &= -e^2\psilpe_n(r)\\*
    \label{eq:VIII.16b}
 \frac{d\balpe_{2(n+1)}(r)}{dr} - \frac{2(n+1)}{\awp}\,\balpe_{2(n+1)}(r) + \frac{1}{r}\,\balpe_{2(n+1)}(r) &= e^2\psilpe_n(r)
  \end{align}
\end{subequations}
Here the mode decomposition of the matter field~$\Philpe(r)$ is arranged as follows
\begin{equation}
  \label{eq:VIII.17}
  \left(\Philpe(r)\right)^2 = \sum_{n=0}^\infty\psilpe_n(r) e^{-2(n+1)\frac{r}{\awp}} \ ,
\end{equation}
with the amplitude fields~$\psilpe_n(r)$ being given in terms of the original amplitude fields~$\philpe_n(r)$
(\ref{eq:VIII.12}) by
\begin{equation}
  \label{eq:VIII.18}
  \psilpe_n(r) = \sum_{m=0}^n\philpe_{1+2n-2m}(r)\philpe_{1+2m}(r)
\end{equation}
For instance, for the first approximation~$(N=1)$, one puts~$n=0$ in (\ref{eq:VIII.16a}) and obtains for the short-range
amplitude field~$\talpe_2(r)$ the following equation
\begin{equation}
  \label{eq:VIII.19}
 \frac{d\,\talpe_2(r)}{dr} + \frac{2}{\awp}\,\talpe_2(r) = -e^2\psilpe_0(r) = -e^2\left(\philpe_1(r) \right)^2
\end{equation}
whose solution is just given by the former equation (\ref{eq:VIII.11a}). Similarly, the first approximation~$\balpe_2(r)$
of the long-range amplitude field obeys the following equation, cf.~(\ref{eq:VIII.16b})
\begin{equation}
  \label{eq:VIII.20}
  \frac{d\balpe_2(r)}{dr} - \frac{2}{\awp}\,\balpe_2(r) + \frac{1}{r}\;\balpe_2(r) \equiv e^2\psilpe_0(r)\ .
\end{equation}
with the solution being given by equation (\ref{eq:VIII.11b}).

Thus, summarizing the elements of our systematic approximation procedure, the basic idea is to decompose the gauge and
matter fields in the exponential modes as shown by equation (\ref{eq:VIII.5}) for the gauge field and by equation
(\ref{eq:VIII.12}) for the matter field. The N-th approximations of these fields are then obtained by stopping the
expansion at the N-th term, cf.~(\ref{eq:VIII.7})-(\ref{eq:VIII.9}) for the gauge fields and (\ref{eq:VIII.13}) for the matter
field. This kind of mode decomposition generates certain ``amplitude fields'' i.e.~$\balpe_{2n}(r)$ for the gauge
potential (\ref{eq:VIII.5}) and~$\philpe_n(r)$ for the matter field (\ref{eq:VIII.12}), so that the determination of the
original fields~$\Philpe(r)$ and~$\Alpe(r)$ is transferred to their amplitude fields,
e.g.~(\ref{eq:VIII.16a})-(\ref{eq:VIII.16b}) for the amplitudes~$\alpe_{2n}(r)$

Within this framework of a systematic approximation procedure, one can now reconsider that absurd spectrum of
\textbf{Table~IV}. This energy spectrum came about by taking as the total energy~$\Elpeoii$ (\ref{eq:VII.39}) the sum of
the kinetic energy~$\Ekinolpe$ (\ref{eq:VII.33}) and the interaction energy~$\tEintolpe$ (\ref{eq:VII.37a}). But the
problem with this sum of kinetic and interaction energy is that the \emph{latter} energy is calculated by use of the
\emph{first} approximation~$(N=1)$ of the gauge potential, cf.~(\ref{eq:VII.34}), whereas the kinetic energy~$\Ekinolpe$
(\ref{eq:VII.33}) is built up by the \emph{zeroth} approximation,~$(N=0)$ of the matter field:~$\Phiolpe(r)$,
cf.~(\ref{eq:III.20}). Here it should be plausible that the combination of different approximation orders ($N=0$
and~$N=1$) must entail incorrect results, such as the energies of \textbf{Table~IV}. On the other hand, the energies
listed up in \textbf{Table~III}, as incorrect as they may appear may be considered plausible for a bound two-particle
system because they are based on the same approximation order (i.e.~$N=0$) for both the matter and the gauge field. This
logical constellation shows to us the next step for elaborating the consistent first approximation~$(N=1)$ for the
energy predictions: namely to calculate the first approximation~$(N=1)$ also for the matter field~$\Philpe(r)$
(\ref{eq:VIII.12})-(\ref{eq:VIII.13}), i.e.\ we next have to calculate the amplitude field~$\philpe_3(r)$!

%% file: appa.tex
\section*{Appendix A}
\centerline{\emph{\large Numerical Identity of ``Short-Range''  and ``Long-Range''}}
\centerline{\emph{\large Interaction Coefficients $\teeintlpe$ and $\beeintlpe$  }}
\vspace{5mm}
\indent

The numerical identity (\ref{eq:IV.14}) of the short-range interacting energy~$\tEintlpe$ (\ref{eq:IV.13a})and its long-range
counterpart~$\bEintlpe$ (\ref{eq:IV.13b}) must of course transfer also to the corresponding interaction
coefficients~$\teeintlpe$ and~$\beeintlpe$:
\begin{equation}
  \label{eq:a1}
  \teeintlpe \equiv \beeintlpe\ .
\end{equation}
Here, the latter coefficient is introduced quite analogously to the first one  (\ref{eq:VII.21})-(\ref{eq:VII.22}), i.e.\ one puts
\begin{equation}
  \label{eq:a2}
  \bEintlpe(g) = -\left(\frac{2^{2\elp}}{(2\elp+1)!\,Z(2\elp+1)} \right)^2 \frac{g e^2}{\aB}\cdot\beeintlpe
\end{equation}
where the ``long-range'' interaction coefficient~$\beeintlpe$ is then deduced from the long-range
potential~$\bAlpe_g(\rho)$ (\ref{eq:VIII.9}) as
\begin{equation}
  \label{eq:a3}
  \beeintlpe = \frac{(2\elp+1)!\,Z(2\elp+1)}{2^{2\elp}}\int_0^\infty d\rho\,\frac{\rho^{2\elp}}{\cosh^2(\rho)} -
  \int_0^\infty d\rho\,\frac{\rho^{2\elp}}{\cosh^2(\rho)}\mathcal{A}^{[\elp+\frac{1}{2}]}(\rho)\ .
\end{equation}
Now it is rather interesting to see in detail how that numerical identity (\ref{eq:a1}) becomes realized within the
framework of our present variational ansatz~$\Philpe_g(r)$ (\ref{eq:V.1}).

Since the first integral is here
\begin{equation}
  \label{eq:a4}
  \int_0^\infty d\rho\,\frac{\rho^{2\elp}}{\cosh^2(\rho)} = \frac{(2\elp)!}{2^{2\elp-1}}Z(2\elp)\ ,
\end{equation}
the long-range interaction coefficient~$\beeintlpe$ (\ref{eq:a3}) reappears then as
\begin{equation}
  \label{eq:a5}
  \beeintlpe = \frac{(2\elp)!\,(2\elp+1)!}{2^{4\elp-1}}\,Z(2\elp) Z(2\elp+1)- \int_0^\infty
  d\rho\,\frac{\rho^{2\elp}}{\cosh^2(\rho)}\, \A^{[\elp+\frac{1}{2}]}(\rho)\ .
\end{equation}
Substituting herein the potential form-factor~$\A^{[\elp+\frac{1}{2}]}(\rho)$ from its definition (\ref{eq:V.7}) yields
the final result in form of a double integral
\begin{equation}
  \label{eq:a6}
  \beeintlpe = \frac{(2\elp)!\,(2\elp+1)!}{2^{4\elp-1}}\,Z(2\elp) Z(2\elp+1) -
    \int_{\rho=0}^\infty  d\rho\,\frac{\rho^{2\elp}}{\cosh^2(\rho)} \int_{\rho'=\rho}^\infty d\rho'
    \frac{\rho'^{\,2\elp+1}}{\cosh^2(\rho')}\ .
\end{equation}

On the other hand, the ``short-range'' coefficient~$\teeintlpe$ (\ref{eq:VII.21}) is effectively also a double integral
\begin{equation}
  \label{eq:a7}
  \teeintlpe = \int_0^\infty d\rho\,\frac{\rho^{2\elp+1}}{\cosh^2(\rho)}\int_{\rho'=\rho}^\infty d\rho'\,
  \frac{\rho'^{\,2\elp}}{\cosh^2(\rho')}\ ,
\end{equation}
and consequently the claimed identity (\ref{eq:a1}) is effectively an identity for double integrals which may be recast
to the following form
\begin{equation}
\begin{split}
\label{eq:a8}
  \int_{\rho=0}^\infty d\rho\,\frac{\rho^{2\elp+1}}{\cosh^2(\rho)}\int_{\rho'=\rho}^\infty d\rho'\,
  \frac{\rho'^{\,2\elp}}{\cosh^2(\rho')} &+
  \int_{\rho=0}^\infty d\rho\,\frac{\rho^{2\elp}}{\cosh^2(\rho)}\int_{\rho'=\rho}^\infty d\rho'\,
  \frac{\rho'^{\,2\elp+1}}{\cosh^2(\rho')} \\[3mm]
  &= \frac{(2\elp)!\,(2\elp+1)!}{2^{4\elp-1}}\,Z(2\elp) Z(2\elp+1)\ .
\end{split}
\end{equation}
Since both double integrals on the left-hand side can be combined to a single double integral, the present claim (\ref{eq:a8})
may be rewritten in a simpler form
\begin{equation}
  \label{eq:a9}
  \int\limits_{\rho=0}^\infty\int\limits_{\rho'=\rho}^\infty d\rho d\rho'\,
  \frac{\rho^{2\elp+1}\rho'^{\,2\elp}+\rho^{2\elp}\rho'^{\,2\elp+1}}{\cosh^2(\rho)\cdot\cosh^2(\rho')} =
  \frac{(2\elp)!\,(2\elp+1)!}{2^{4\elp-1}}\,Z(2\elp) Z(2\elp+1)\ .
\end{equation}
Here, the proper range of integration in the 2-dimensional~$(\rho,\rho')$-plane is the octant \\ $(\rho'\ge\rho,0\le\rho \le
\infty)$; but the integrand is mirror-symmetric~$(\rho\leftrightarrow\rho')$ with respect to the
bisectrix~$(\rho=\rho')$ and thus one can extend the domain of integration to the whole quadrant $(0\le\rho\le\infty,
0\le\rho'\le\infty)$ provided one includes a pre-factor of~$\frac{1}{2}$. This then enables one to recast the left-hand side
of (\ref{eq:a9}) to a product form:
\begin{equation}
  \label{eq:a10}
  \int\limits_{\rho=0}^\infty\int\limits_{\rho'=\rho}^\infty d\rho d\rho'\,
  \frac{\rho^{2\elp+1}\rho'^{\,2\elp}+\rho^{2\elp}\rho'^{\,2\elp+1}}{\cosh^2(\rho)\cdot\cosh^2(\rho')} =
  \int_{\rho=0}^\infty d\rho\,\frac{\rho^{2\elp+1}}{\cosh^2(\rho)}\,
  \int_{\rho'=0}^\infty d\rho'\,\frac{\rho'^{\,2\elp+1}}{\cosh^2(\rho')} 
\end{equation}
with the individual factors being given by
\begin{subequations}
  \begin{align}
    \label{eq:a11a}
    \int_{\rho=0}^\infty d\rho\,\frac{\rho^{2\elp+1}}{\cosh^2(\rho)} &= \frac{(2\elp+1)!}{2^{2\elp}}\,Z(2\elp+1)\\[3mm]
    \label{eq:a11b}
    \int_{\rho'=0}^\infty d\rho'\,\frac{\rho'^{\,2\elp}}{\cosh^2(\rho')} &= \frac{(2\elp)!}{2^{2\elp-1}}\,Z(2\elp)\ .
  \end{align}
\end{subequations}
Using now these results (\ref{eq:a10})-(\ref{eq:a11b}) on the left-hand side of (\ref{eq:a9}) just validates that latter
equation; and this in turn validates the original claim (\ref{eq:a1}) of numerical identity of both interaction
coefficients~$\teeintlpe$ and~$\beeintlpe$.

Instead of founding the demonstration on double \emph{integrals}, one may prefer to work with double \emph{sums}. For
instance, if one substitutes the potential form-factor~$\MAlpe(\rho)$ (\ref{eq:VII.7}) in the definition (\ref{eq:VII.21})
of the interaction coefficient~$\teeintlpe$, one gets the latter object in terms of a finite sum of infinite double
sums~$\tMDlpe_j$:
\begin{equation}
  \label{eq:a12}
  \teeintlpe = \frac{(2\elp)!}{2^{4\elp-1}}\sum_{j=0}^{2\elp} \frac{(2\elp+1+j)!}{j!}\, \tMDlpe_j\ ,
\end{equation}
where the definition of the double sums~$\tMDlpe_j$ is the following:
\begin{equation}
  \label{eq:a13}
  \tMDlpe_j \doteqdot \sum_{m,n=1}^\infty (-1)^{m+n} \frac{1}{n^{2\elp-j}}\cdot\frac{m}{(m+n)^{2\elp+2+j}}\ .
\end{equation}

On the other hand, the ``long-range'' coefficient~$\beeintlpe$ (\ref{eq:a3}) can also be expressed by means of the same
procedure in terms of double sums~$\bMDlpe_j$:
\begin{equation}
  \label{eq:a14}
  \beeintlpe = \frac{(2\elp)!\,(2\elp+1)!}{2^{4\elp-1}}\cdot Z(2\elp)Z(2\elp+1) - \frac{(2\elp+1)!}{2^{4\elp-1}}
  \sum_{j=0}^{2\elp+1}\frac{(2\elp+j)!}{j!}\,\bMDlpe_j\ ,
\end{equation}
where the double sums~$\bMDlpe_j$ are now given by
\begin{equation}
  \label{eq:a15}
  \bMDlpe_j = \sum_{m,n=1}^\infty (-1)^{m+n}\frac{1}{n^{2\elp+1-j}}\cdot\frac{m}{(m+n)^{2\elp+1+j}}\ .
\end{equation}
Observe here the slight difference to the former double sums~$\tMDlpe_j$ (\ref{eq:a13}).

Consequently, the coefficient identity (\ref{eq:a1}) appears now as a finite sum relation for these infinite double
sums $\tMDlpe_j$ and $\bMDlpe_j\,(\elp=1,2,3\ldots)$
\begin{equation}
  \begin{split}
  \label{eq:a16}
  \frac{(2\elp)!}{2^{4\elp-1}}\cdot\sum_{j=0}^{2\elp}\frac{(2\elp+1+j)!}{j!} \tMDlpe_j &+
  \frac{(2\elp+1)!}{2^{4\elp-1}}\cdot\sum_{j=0}^{2\elp+1}\frac{(2\elp+j)!}{j!} \bMDlpe_j \\*
  &= \frac{(2\elp)!\,(2\elp+1)!}{2^{4\elp-1}}\cdot Z(2\elp) Z(2\elp+1)\ .  
  \end{split}
\end{equation}
Therefore the proof of the validity of this equation simultaneously validates the claimed coefficient identity
(\ref{eq:a1}). For the sake of brevity, it may be sufficient here to exemplify the  validity for~${\boldsymbol{\elp=1}}$. For
this situation, the general relation (\ref{eq:a16}) simplifies to
\begin{equation}
  \label{eq:a17}
  \frac{1}{4}\sum_{j=0}^2\frac{(3+j)!}{j!}\,\tilde{\mathbbm{D}}^{[1]}_j + \frac{3}{4}\sum_{j=0}^3\frac{(2+j)!}{j!}\,
  \bar{\mathbbm{D}}^{[1]}_j =  \frac{3}{2}\,Z(2) Z(3)\ .
\end{equation}
In the first step of the desired proof, one observes that both kinds of double sums~$\tMDlpe_j$ and~$\bMDlpe_j$ are
related by
\begin{equation}
  \label{eq:a18}
  \bMDlpe_{j+1} = \tMDlpe_j\ ,
\end{equation}
so that one can express the claim (\ref{eq:a17}) through the double sums~$\bMDlpe_j$ alone:
\begin{equation}
  \label{eq:a19}
  \bar{\mathbbm{D}}^{[1]}_0 +4   \bar{\mathbbm{D}}^{[1]}_1 +10   \bar{\mathbbm{D}}^{[1]}_2 + 20
  \bar{\mathbbm{D}}^{[1]}_3 = Z(2) Z(3)\ .
\end{equation}

In the next step, one rewrites the defining equations of the double sums~$\bMDlpe_j$~(\ref{eq:a15}) by interchanging the summation
indices~$(m\leftrightarrow n)$ and takes half the sum of both versions together with some simple rearrangements. This
procedure lets then reappear those double sums in the following form:
\begin{subequations}
  \begin{align}
    \label{eq:a20a}
    \bar{\mathbbm{D}}^{[1]}_0 &= \frac{1}{2}\left(\sum_{m=1}^\infty \frac{(-1)^m}{m^2} \right)
    \left(\sum_{n=1}^\infty \frac{(-1)^n}{n^3}\right) +
      \frac{1}{2}\left(\sum_{m=1}^\infty \frac{(-1)^m}{m^3} \right) \left(\sum_{n=1}^\infty \frac{(-1)^n}{n^2}\right)\\*
    &-2\sum_{m,n=1}^\infty \frac{(-1)^{m+n}}{m^2n^2(m+n)} + \sum_{m,n=1}^\infty \frac{(-1)^{m+n}}{mn(m+n)^3}\nonumber\\*
     \label{eq:a20b}
    \bar{\mathbbm{D}}^{[1]}_1  &= \frac{1}{2}\sum_{m,n=1}^\infty \frac{(-1)^{m+n}}{m^2n^2}\cdot\frac{1}{m+n} -
    \frac{3}{2}\sum_{m,n=1}^\infty \frac{(-1)^{m+n}}{mn}\cdot\frac{1}{(m+n)^3}\\*
     \label{eq:a20c}
    \bar{\mathbbm{D}}^{[1]}_2  &= \frac{1}{2}\sum_{m,n=1}^\infty \frac{(-1)^{m+n}}{mn(m+n)^3} -
    \sum_{m,n=1}^\infty \frac{(-1)^{m+n}}{(m+n)^5}\\*
     \label{eq:a20d}
    \bar{\mathbbm{D}}^{[1]}_3  &= \frac{1}{2}\sum_{m,n=1}^\infty \frac{(-1)^{m+n}}{(m+n)^5}\ .
  \end{align}
\end{subequations}

The last step consists now in simply substituting the latter forms (\ref{eq:a20a})-(\ref{eq:a20d}) of the double
sums~$\bar{\mathbbm{D}}^{[1]}_j$ in the intermediate claim (\ref{eq:a19}) and one finds that all the remaining double-sum parts do
cancel and only those factorized double sums (first line of (\ref{eq:a20a})) do survive:
\begin{equation}
  \begin{split}
  \label{eq:a21}
   \bar{\mathbbm{D}}^{[1]}_0 +4   \bar{\mathbbm{D}}^{[1]}_1 +10   \bar{\mathbbm{D}}^{[1]}_2 + 20
  \bar{\mathbbm{D}}^{[1]}_3 &= \frac{1}{2}\left(\sum_{m=1}^\infty \frac{(-1)^m}{m^2} \right)
  \left(\sum_{n=1}^\infty \frac{(-1)^n}{n^3}\right)\\*
  &+\frac{1}{2}\left(\sum_{m=1}^\infty \frac{(-1)^m}{m^3} \right) \left(\sum_{n=1}^\infty \frac{(-1)^n}{n^2}\right)\ .  
  \end{split}
\end{equation}
Finally, observing here the alternative definition of the function~$Z(x)$ (\ref{eq:VII.2})
\begin{equation}
  \label{eq:a22}
  Z(x) = \sum_{n=0}^\infty \frac{(-1)^n}{(n+1)^x}\ ,
\end{equation}
the present result (\ref{eq:a21}) indeed validates the claim (\ref{eq:a19}), and therefore also the original numerical
assertion (\ref{eq:a1}).
\pagebreak

\vspace{5mm}
\centerline{\emph{\large Ground State $\boldsymbol {\elp=0}$ }}
\vspace{5mm}

An especially simple case is the groundstate~$(\elp=0)$. Here the short-range potential~$\tA^{[0]}_g(r)$
(\ref{eq:VII.6})-(\ref{eq:VII.8}) is found as
\begin{gather}
  \label{eq:a23}
  \tA^{[0]}_g(r) = \frac{2}{Z(1)}\frac{ge^2}{\aB}\frac{e^{-2\rho}}{1+e^{-2\rho}}\\*
  \left(\rho \doteqdot \frac{g r}{\aB} \right)\nonumber
\end{gather}
and its long-range counterpart~$ \bA^{[0]}_g(r)$ (\ref{eq:VII.11}) as
\begin{equation}
  \label{eq:a24}
  \bA^{[0]}_g(r) = \frac{g
    e^2}{\aB}\left(\frac{1}{\rho}-\frac{1}{Z(1)}\left[\frac{e^{-\rho}}{\cosh\rho}+\frac{\ln(1+e^{-2\rho})}{\rho} \right]
  \right)\ . 
\end{equation}

And though both partial potentials (\ref{eq:a23})-(\ref{eq:a24}) are \emph{distinctly different}, the associated
interaction energies~$\tilde{E}^{[0]}_{\rm int}(g)$ and~$\bar{E}^{[0]}_{\rm int}(g)$ (\ref{eq:IV.13a})-(\ref{eq:IV.13b}) turn
out to be \emph{numerically identical}:
\begin{equation}
  \label{eq:a25}
  \tilde{E}^{[0]}_{\rm int}(g) \equiv \bar{E}^{[0]}_{\rm int}(g) = -\frac{1}{Z(1)^2}\frac{g e^2}{\aB}\left(\ln
    2-\frac{1}{2}\right)\ .
\end{equation}
This identity must then hold also for for the interaction coefficients~$\tilde{\varepsilon}^{[0]}$ (\ref{eq:a8})
and~$\bar{\varepsilon}^{[0]}$ (\ref{eq:a3})
\begin{equation}
  \label{eq:a26}
  \tilde{\varepsilon}^{[0]} \equiv \bar{\varepsilon}^{[0]} = \ln2-\frac{1}{2} = 0,19314718\ldots
\end{equation}

Consequently, the groundstate energy~$E^{[0]}_{\rm II,*}$ is then deduced from equation (\ref{eq:VII.28}) as
\begin{equation}
  \label{eq:a27}
  E^{[0]}_{\rm II,*} = -\frac{2e^2}{\aB}\left(\frac{1}{Z(1)}\right)^4 \frac{\left(\tilde{\varepsilon}^{[0]}_{\rm int}
    \right)^2}{\varkappa^{[0]}}\ .
\end{equation}
The numerical value is
\begin{equation}
  \label{eq:a28}
   E^{[0]}_{\rm II,*} = -7,6644\ldots \text{[eV]}
 \end{equation}
 in agreement with the former result of \ref{eq:VII.26}.
 This is a relatively large deviation from the conventional value~$E^{(1)}_{\rm conv}\simeq -6,8029\,$[eV] which means
 that our variational ansatz~$ \Philpe_g(r)$ (\ref{eq:V.1}) is surely not optimal. This may be seen also from the
 non-optimal value~$g_*^{[\elp]}$ for the groundstate~$\elp=0$, cf.~(\ref{eq:VII.25})
 \begin{equation}
   \label{eq:a29}
   g_*^{[0]} = -\frac{\tilde{E}^{[0]}_{\rm int}(1)}{2 E^{[0]}_{\rm kin}(1)} = 0,700632\ldots
 \end{equation}
 whereas the exact value is deduced from the exact asymptotic form~$\Phi^{[0]}(r)$ (\ref{eq:III.28}) as
 \begin{equation}
   \label{eq:a30}
   g_o^{[0]} = 2\ .
 \end{equation}

 Nevertheless, the present variational ansatz provides us with a first improvement of the  horribly false energy
 predictions of \textbf{Table~I} by shifting the predictions to a closer numerical vicinity of the conventional results, see
 \textbf{Table~II}; and thus there remains sufficient motivation to look for a more rigorous approximation scheme (see Sect.VI).

%% file: appb.tex
\section*{Appendix B}
\centerline{\emph{\Large Conventional Hydrogen Atom and lRST Positronium}}
\vspace{5mm}
\indent

The original eigenvalue problem (\ref{eq:II.18}) is of truly non-linear character since the potential~$A(r)$ in that
wave equation depends itself from the wave function~$\Phi^{[l]}(r)$, see equation (\ref{eq:II.19}). However, for solving
this non-linear problem it may be very useful to consider also its \emph{linear} version ``\emph{lRST}'', especially
when the exact solution is hard to obtain and one has to resort to certain approximation techniques. For the present
situation, the idea is here to consider first the linear version (\ref{eq:III.9}) of the non-linear equation
(\ref{eq:II.18}), and to expand the wanted solutions~$\Phi^{[l]}(r)$ of that non-linear problem in terms of the spectrum of
the \emph{linear} problem (\ref{eq:III.9}).

\centerline{\emph{\large Conventional Hydrogen Atom}}

Observe here that the latter lRST problem is closely related to the well known hydrogen problem of conventional quantum
mechanics~\cite{Me}, which also is a truly linear problem:
\begin{equation}
  \label{eq:b1}
  -\frac{\hbar^2}{2M}\left(\frac{d^2\Psi^{[l]}(r)}{dr^2}+\frac{2}{r}\frac{d\Psi^{[l]}(r)}{dr}
    \right)+\left(\frac{\hbar^2 l(l+1)}{2Mr^2}-\frac{e^2}{r} \right)\Psi^{[l]}(r) = \Econv^{[l]}\,\Psi^{[l]}(r) \ .
  \end{equation}
Indeed, our linearized RST equation (\ref{eq:III.9}) is obtained from here by means of some simple replacements:
\begin{subequations}
  \begin{align}
    \label{eq:b2a}
    l(l+1) &\Rightarrow l^2 \\*
    \label{eq:b2b}
    \Psi^{[l]}(r) &\Rightarrow \varphi^{[l]}(r)\\*
    \label{eq:b2c}
    \frac{2}{r}\frac{d\Psi^{[l]}}{dr} &\Rightarrow \frac{1}{r}\frac{d\varphi^{[l]}(r)}{dr}\\*
    \label{eq:b2d}
    \Econv^{[l]} &\Rightarrow E_{\rm T}^{[l]}\ .
  \end{align}
\end{subequations}

These formal similarities suggest to transfer those standard techniques for solving the conventional Schr\"odinger equation
(\ref{eq:b1}) to the elaboration of the spectrum of our truncated RST problem (\emph{lRST}) (\ref{eq:III.9}). Thus, we present here
a concise recapitulation of the conventional hydrogen formalism; as a copy to be transcribed to the lRST case in
Sect.~III, see equation (\ref{eq:III.10}).

In order to simplify the treatment of the conventional Schr\"odinger equation (\ref{eq:b1}) one first rescales the
radial variable~$r$ to its dimensionless counterpart~$r'$ through
\begin{gather}
    \label{eq:b3}
    r'\doteqdot \frac{r}{\aB}\\*
    \left(\Psi^{[l]}(r) \Rightarrow \tPsi^{[l]}(r') = \frac{1}{\aB^{\frac{3}{2}}}\Psi^{[l]}(r')\ ;\ \Econv^{[l]} \Rightarrow \frac{e^2}{2\aB}\varepsilon^{[l]}_{\rm C} \right)\nonumber
\end{gather}
which then recasts the Schr\"odinger equation (\ref{eq:b1}) to the following form
\begin{equation}
  \label{eq:b4}
   -\left(\frac{d^2\tPsi^{[l]}(r')}{dr'^2}+\frac{2}{r'}\frac{d\tPsi^{[l]}(r')}{dr'}
    \right) + \frac{1}{r'^2}\Bigg( l(l+1)-2r'\Bigg)   \tPsi^{[l]}(r') = \varepsilon^{[l]}_{\rm C}\cdot\tPsi^{[l]}(r')\ .
\end{equation}
Here, the solution~$\tPsi^{[l]}(r')$ is assumed to be of the following form
\begin{equation}
  \label{eq:b5}
  \tPsi^{[l]}(r') = \left(\sum_{n=0}^\infty  f_n^{[l]}\cdot (r')^{n+l}\right)\cdot\exp\left(-z^{[l]} r' \right)\ .
\end{equation}

Substituting this ansatz in the rescaled Schr\"odinger equation (\ref{eq:b4}) yields a relation between the (dimensionless)
energy~$\varepsilon^{[l]}_{\rm C}$ and the decay rate~$z^{[l]}$
\begin{equation}
  \label{eq:b6}
  \varepsilon^{[l]}_{\rm C}= -\left( z^{[l]} \right)^2\ ,
\end{equation}
and also a recursion formula for the ansatz coefficients~$f_n^{[l]}$ in  (\ref{eq:b5})
\begin{equation}
  \label{eq:b7}
  f_{n+1}^{[l]} = -2\, \frac{z^{[l]} \cdot (l+n+1)-1  }{l(l+1)-(l+n+1)(l+n+2)}\cdot f_n^{[l]}\ .
\end{equation}
For the summation index~$n$ tending to infinity~$(n\rightarrow\infty)$ the ratio of the coefficients tends to
\begin{equation}
  \label{eq:b8}
  \frac{f_{n+1}^{[l]}}{f_n^{[l]}} \Rightarrow \frac{2 z^{[l]}}{n}
\end{equation}
which then says that the pre-factor of the exponential function in  (\ref{eq:b5}) approximates itself an exponential
function:
\begin{equation}
  \label{eq:b9}
  \sum_{n=0}^\infty f_n^{[l]}\cdot (r')^{n+l} \Rightarrow \exp(2z^{[l]} r')\ ,
\end{equation}
and this says that the wave function~$\tPsi^{[l]}(r')$ (\ref{eq:b5}) would exponentially explode at
infinity~$(r'\to\infty)$. Of course, such an exploding wave function would physically make no sense so that the
ansatz~$\tPsi^{[l]}(r')$ (\ref{eq:b5}) is acceptable only if the infinite series is actually finite, i.e.\ it terminates at
some finite~$n$, say at~$n=s$ with~$s=0,1,2,3,\ldots$ Thus, this integer~$s$ acquires the property of a quantum
number; and the wave function~$\Psi^{[l]}(r)$ as well as the rescaled~$\tPsi^{[l]}(r')$ (\ref{eq:b5}) carries now two
quantum numbers~$l$ and~$s$, i.e.
\begin{equation}
  \label{eq:b10}
  \tPsi^{[l]}(r') \Rightarrow \tPsi_s^{[l]}(r') =\sum_{n=0}^s \left( f_{s,n}^{[l]}\cdot (r')^{n+l} \right)\cdot\exp\left(-z_s^{[l]}
    r'\right)\ .
\end{equation}

Indeed such a termination of the infinite series (\ref{eq:b5}) is actually possible, namely by putting the next higher
coefficient to zero
\begin{equation}
  \label{eq:b11}
  f^{[l]}_{s,n} \bigg|_{n=s+1} = 0\ .
\end{equation}
This demand is feasible, namely by choosing the decay rate~$z^{[l]}$ in the recursion formula (\ref{eq:b7}) as
\begin{equation}
  \label{eq:b12}
  z^{[l]} \Rightarrow z_s^{[l]} = \frac{1}{l+s+1}\ .
\end{equation}
This then recasts that recursion formula (\ref{eq:b7}) into the following form~$(0\le n\le s)$:
\begin{equation}
  \label{eq:b13}
  f^{[l]}_{n+1} \Rightarrow f^{[l]}_{s,n+1} = 2\frac{s-n}{l+s+1}\cdot\frac{f^{[l]}_{s,n}}{l(l+1)-(l+n+1)(l+n+2)}\ .
\end{equation}
Thus, all coefficients~$f^{[l]}_{s,n}$ may be expressed in terms of the lowest one~$f_{s,0}^{[l]}$ which itself is fixed in
this linear theory through the normalization of the wave function~$\Psi^{[l]}_s(r)$.  One is easily convinced that the
``radial quantum number''~$s$ specifies the number of zeros of the wave function~$\tPsi^{[l]}_s(r')$
or~$\Psi^{[l]}_s(r)$, resp. Finally, let us restate the important fact that the termination effect lets the wave
function~$\tPsi^{[l]}_s(r')$ reappear now in terms of a \emph{finite} series of the following form (see \textbf{Fig.B~1}
below):
\begin{equation}
  \label{eq:b14}
  \tPsi^{[l]}_s(r') = \left(\sum_{n=0}^s f^{[l]}_{s,n}\cdot (r')^{n+l} \right)\cdot\exp(-z^{[l]}_s r')\ .
\end{equation}

Concerning the conventional energies~$\varepsilon^{[l]}_{\rm C}$ (\ref{eq:b6}), or~$\Econv^{[l]}$ resp., being
associated with these eigenfunctions it is merely necessary to combine both equations (\ref{eq:b6}) and (\ref{eq:b12})
in order to find the following result
\begin{equation}
  \label{eq:b15}
  \varepsilon^{[l]}_{\rm C} \Rightarrow \varepsilon^{[l]}_{C,s} = -\left(z^{[l]}_s \right)^2 = -\left(\frac{1}{l+s+1} \right)^2\ .
\end{equation}
In the conventional theory one introduces here the integer ``principal quantum number''~$n_{\rm C}$ through
\begin{equation}
  \label{eq:b16}
  n_{\rm C} \doteqdot l+s+1
\end{equation}
so that the energy spectrum~$\Econv(n_{\rm C})$ appears as
\begin{equation}
  \label{eq:b17}
  \Econv(n_{\rm C}) = - \frac{e^2}{2\aB}\left(\frac{1}{n_{\rm C}} \right)^2\ .
\end{equation}
Since these energy levels depend essentially on the sum of the quantum numbers~$l$ and~$s$, cf.~(\ref{eq:b16}), they
are~$n_{\rm C}$-fold degenerated.

Concerning this energetic degeneracy, one deduces from the eigenvalue equation (\ref{eq:b4}) the following pair relation
which is the conventional analogue of the RST case (\ref{eq:III.14})
\begin{equation}
  \label{eq:b18}
  \int_0^\infty dr\,r^2 \,\tilde{\Psi}_s^{[l]}\tilde{\Psi}_t^{[k]} = \frac{l^2-k^2}{\varepsilon^{[l]}_{C,s}-\varepsilon^{[k]}_{C,t} }\,\aB^2
  \int_0^\infty \frac{dr}{r} \tilde{\Psi}_s^{[l]}(r)\tilde{\Psi}_t^{[k]}(r) \ .
\end{equation}
Herefrom one may conclude the following orthonormality relation~$(k=l)$
\begin{equation}
  \label{eq:b19}
  \int_0^\infty dr\,r^2\, \tilde{\Psi}_s^{[l]}\tilde{\Psi}_t^{[l]} = \delta_{st}\ ,
\end{equation}
i.e.\ the conventional analogue of the lRST orthonormality (\ref{eq:III.13}).
\begin{flushleft}
    \label{figur11}
  \includegraphics[height=10cm]{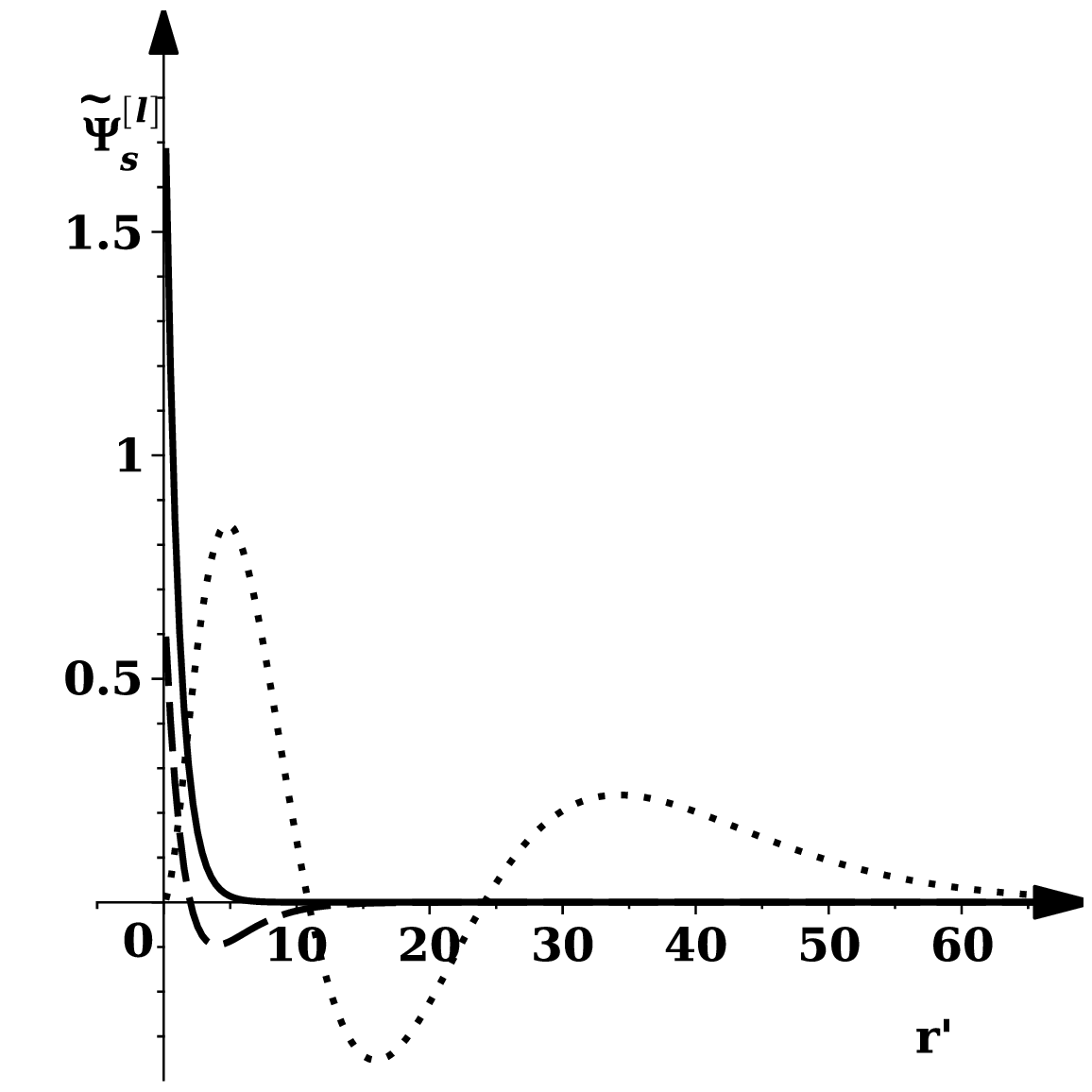}
\end{flushleft}
{\textbf{Fig.~B~1}\emph{\large\textbf{\ Conventional Lowest-Order Wave Functions}}  }
\begin{description}
\item[]\noindent The conventional wave functions~$\tPsi_s^{[l]}(r')$ (\ref{eq:b14}) are presented here for the special
  cases~$l=0,s=0$ (solid);~$l=0,s=1$ (broken); and~$l=2,s=2$ (dotted):
  \begin{subequations}
    \begin{align}
      \label{eq:b20a}
      \tilde{\Psi}_0^{[0]}(r') &= 2 e^{-r'}\\*
      \label{eq:b20b}
      \tilde{\Psi}_1^{[0]}(r') &= \frac{1}{\sqrt{2}}\left(1-\frac{1}{2}r'\right) e^{-\frac{r'}{2}}\\*
       \label{eq:b20c}
       \tilde{\Psi}_2^{[2]}(r') &= \frac{2f^{[2]}_{2,0}}{525}\,r'{}^2 \left(r'-\frac{35}{2}\left[1+\frac{1}{\sqrt{7}}\right]\right)                    
       \left(r'-\frac{35}{2}\left[1-\frac{1}{\sqrt{7}}\right]\right) e^{-\frac{r'}{5}}\\[-12mm]\nonumber
    \end{align}
          \begin{gather}
       f^{[2]}_{2,0} = 0,005354\ldots  \nonumber 
      \end{gather}
    \end{subequations}
    The latter wavefunction~($l=s=2$, dotted) is enlarged in the diagram by a factor of 40 in order to be clearly
    visible. The radial quantum number~$s$ specifies the number of zeros of the wavefunctions (apart from the
    origin~$r'=0$).The wave functions are nonzero at the origin~$(r`=0)$ only for~$l=0$. The orthogonality
    (\ref{eq:b19}) of the wave functions can be attained only for identical quantum number~$l$, cf.~(\ref{eq:b18}). Thus
    both wave functions~$\tilde{\Psi}^{[0]}_0(r')$ (\ref{eq:b20a}) and~$\tilde{\Psi}^{[0]}_1(r')$ (\ref{eq:b20b}) are
    orthogonal, under exclusion of the third wave function~$\tilde{\Psi}^{[2]}_2(r')$ (\ref{eq:b20c}). The positronium
    energy spectrum of the conventional theory is obtained by replacing the electron mass~$M$ by the reduced
    mass~$\frac{M}{2}$ which implies the replacement of the Bohr radius~$\aB$ by~$2\aB$ so that the conventional
    positronium spectrum is obtained from the hydrogen spectrum (\ref{eq:b17}) as
    \begin{equation}
      \label{eq:b21}
      E_{\rm p}(n_{\rm C}) = -\frac{e^2}{4\aB}\left(\frac{1}{n_{\rm C}}\right)^2\ .
    \end{equation}
\end{description}

\vspace{5mm}
\centerline{\emph{\Large lRST Positronium}}
\indent

The formal relationship between conventional positronium and its linearized RST analogue ``lRST'', suggests to compare
those lowest-order wave functions of the conventional theory (see \textbf{Fig.\,B\,1}) to their lRST counterparts. Indeed, there are
many formal similarities between both theories, e.g.\ both wave equations (\ref{eq:b1}) and (\ref{eq:III.9}), both
energy eigenvalues (\ref{eq:b17}) and (\ref{eq:III.15}), or also both pair relations (\ref{eq:b18}) and
(\ref{eq:III.14}) which entail both orthonormality relations (\ref{eq:b19}) and (\ref{eq:III.13}).

In view of these similarities, it may be instructive also to directly compare the corresponding wave functions, e.g.\
those of lowest order as presented in \textbf{Fig.~B~1}. The lRST counterpart of the conventional eigenvalue equation (\ref{eq:b4})
reads
\begin{equation}
  \label{eq:b22}
 -\left(\frac{d^2\tvphile_s(r')}{dr'^2}+\frac{1}{r'}\frac{d\tvphile_s(r')}{dr'}
    \right) + \frac{1}{r'^2}\big( l^2-2r'\big)   \tvphile_s(r') = \varepsilon^{[l]}_{{\rm T},s}\cdot\tvphile_s(r')\ .  
\end{equation}
which is nothing else than the linearized RST equation (\ref{eq:III.9}) in dimensionsless notation under regard of the
energy rescaling
\begin{equation}
  \label{eq:b23}
  E^{[l]}_{{\rm T},s} = \frac{e^2}{2\aB}\varepsilon^{[l]}_{{\rm T},s}=-\frac{e^2}{2\aB}\left(\frac{1}{l+s+\frac{1}{2}}
  \right)^2\ .
\end{equation}
Thus the lRST counterparts of the conventional wave functions~$\tilde{\Psi}^{[l]}_s(r')$  (\ref{eq:b20a})-(\ref{eq:b20c})
are found from the recursion formula (\ref{eq:III.12}) as
\pagebreak
 \begin{subequations}
    \begin{align}
      \label{eq:b24a}
      l = 0,\ s = 0: & \quad \tilde{\varphi}_0^{[0]}(r') = 4 e^{-2r'}\\*
      \label{eq:b24b}
      l = 0,\ s = 1: &\quad  \tilde{\varphi}_1^{[0]}(r') = \frac{4}{3\sqrt{3}}\left(1-\frac{4}{3}r'\right) e^{-\frac{2r'}{3}}\\*
       \label{eq:b24c}
      l = 2,\ s = 2:& \quad \tilde{\varphi}_2^{[2]}(r') = v^{[2]}_{2,0}\, \frac{8}{1215} r'^2
                     \left(r'-\frac{27}{2}\left[1+\frac{1}{\sqrt{6}}\right]\right)\left(
                     r'-\frac{27}{2}\left[1-\frac{1}{\sqrt{6}}\right] \right) e^{-\frac{2r'}{9}}
      \\[-1.5cm]\nonumber 
    \end{align}
  \begin{gather}
       \left(v^{[2]}_{2,0} = \frac{16}{2187}\sqrt{10} = 0.02313509033 \right)  \nonumber 
      \end{gather}
    \end{subequations}

 \begin{flushleft}
 \label{figur12}
\includegraphics[height=12cm,width=12cm]{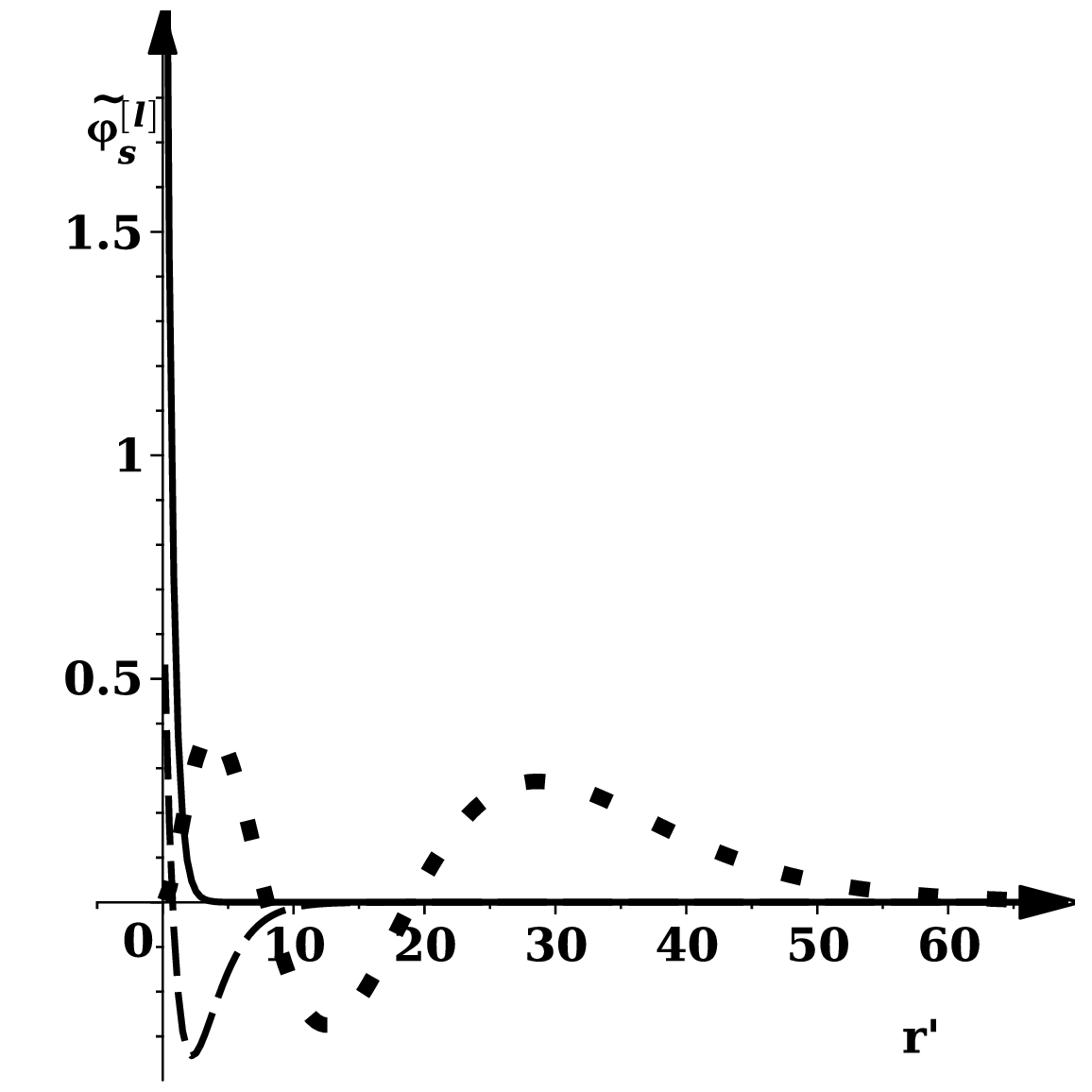}
\end{flushleft}
{\textbf{\large Fig.~B 2}\emph{\large\textbf{\ lRST Lowest-Order Wave Functions}}  }

\begin{description}
\item[]\noindent
  The lRST wave functions~$\tvphile_s(r')=\aB\phile_s(r)$ (\ref{eq:III.10}) are presented here for the special
  cases~$l=0,s=0$ (solid); $l=0,s=1$ (broken); and~$l=2,s=2$ (dotted). The latter wave function~($l=s=2$, dotted) is
  enlarged in the diagram by a factor of~40 in order to be clearly visible. The lRST wave functions~$\tvphile_s(r')$
  look very similar to their conventional counterparts~$\tpsile_s(r')$, \textbf{Fig.\ B 1}, but they are concentrated
  more closely to the origin~$(r'=0)$. For instance, the zero of~$\tilde{\varphi}_1^{[0]}(r')$ (\ref{eq:b24b}) is found
  at~$r'=\frac{3}{4}$ whereas the zero of its conventional analogue~$\tilde{\varphi}_1^{[0]}$ (\ref{eq:b20b}) is
  at~$r'=2$, see \textbf{Fig~B~1}.
  \end{description}


%% file: appc.tex
\section*{Appendix C}
\centerline{\emph{\Large Partially Orthonormal Basis System}}
\vspace{5mm}
\indent

On account of the orthonormality property (\ref{eq:III.15}), the set of lRST eigenfunctions~$\phile_s(r)$
(\ref{eq:III.10}) constitutes a \emph{partially orthonormal} basis system: for the same value of the quantum number~$l$
the eigenfunctions are orthonormal, but for different~$l$ the orthogonality fails. Nevertheless such a collection of
partially orthonormal functions may be used as a basis system for the expansion of spherically symmetric localized wave
functions with finite norm~$|\Phi|$
\begin{equation}
\label{eq:c1}
|\Phi|^2 = \int_0^\infty dr\,r\,\Phi^2(r) < \infty\ ,
\end{equation}
provided that basis system is complete (which requires a completeness proof, see below).

Such an expansion looks as follows:
\begin{equation}
\label{eq:c2}
\Phi(r) = \sum_{l,s\,|=\,0}^\infty B_s^{[l]}\varphi_s^{[l]}(r)\ .
\end{equation}
The problem is here how to determine the expansion coefficients~$B_s^{[l]}$? The solution runs as follows: multiplying
through the equation (\ref{eq:c2}) with the basis element~$\varphi_t^{[k]}(r)$ and integrating over yields
\begin{equation}
\label{eq:c3}
\sum_{l,s\,|=\,0}^\infty B_s^{[l]} \varphi^{[l,k]}_{s,t} = \Phi^{[k]}_{(t)}
\end{equation}
with the \emph{system matrix}~$\varphi^{[l,k]}_{s,t}$ being given by
\begin{equation}
\label{eq:c4}
\varphi^{[l,k]}_{s,t} \doteqdot
\int_0^\infty dr\,r\,\varphi_s^{[l]}(r)\varphi_t^{[k]}(r)
\end{equation}
and the inhomogenous terms~$\Phi^{[k]}_{(t)}$ being defined by
\begin{equation}
\label{eq:c5}
\Phi^{[k]}_{(t)} \doteqdot
\int_0^\infty dr\,r\,\varphi_t^{[k]}(r) \Phi(r)\ .
\end{equation}

For practical purposes, one will be satisfied with some approximation through stopping the infinite summation
(\ref{eq:c2}) at some finite values~$s=\sigma$ and~$l=\lambda$. This then truncates the exact expansion (\ref{eq:c2})
of~$\Phi(r)$ to the following ($\lambda,\sigma$)-approximation~$\Phi^{\{\lambda\}}_\sigma(r)$
\begin{equation}
\label{eq:c6}
\Phi^{\{\lambda\}}_\sigma(r)
=  \sum_{l=0}^\lambda \sum_{s=0}^\sigma B_s^{[l]} \varphi_s^{[l]}(r)\ .
\end{equation}
Correspondingly, the system of equations (\ref{eq:c3}) becomes truncated to
\begin{gather}
\label{eq:c7}
\sum_{l=0}^\lambda \sum_{s=0}^\sigma
B_s^{[l]} \varphi^{[l,k]}_{s,t}
= \Phi^{[k]}_{(t)}
\qquad
\left(0\leq k \leq \lambda,\ 0\leq t \leq\sigma \right)\ .
\end{gather}

The solution of this linear inhomogeneous system of~$(\lambda+1)\cdot(\sigma+1)$ equations for the determination of
the~$(\lambda+1)\cdot(\sigma+1)$ expansion coefficients~$B_s^{[l]}$ is a standard exercise and is given by
\begin{equation}
%
%
\label{eq:c8}
B_s^{[l]}
= \frac{1}{\D^{\{\lambda\}}_\sigma}
\sum_{k=0}^\lambda \sum_{t=0}^\sigma
\D^{[l,k]}_{s,t}\Phi^{[k]}_{(t)}\ .
\end{equation}
Here, the denominator~$\D^{\{\lambda\}}_\sigma$ is the determinant of the truncated system
matrix~${\varphi^{[l,k]}_{s,t}}$ (\ref{eq:c4}); and~$\D^{[l,k]}_{s,t}$ are the signed determinants of the adjoint
matrices due to the elements~$\varphi^{[l,k]}_{s,t}$ of the truncated system matrix. Recalling the definition
(\ref{eq:c5}) of the inhomogeneous terms~$\Phi^{[k]}_{(t)}$; the expansion coefficients~$B^{[l]}_s$ (\ref{eq:c8}) may be
rewritten also in the following form
\begin{equation}
\label{eq:c9}
B_s^{[l]}
= \int_0^\infty dr\,r\, b_s^{[l]}(r) \Phi(r)
\end{equation}
with the \emph{adjoint basis functions}~$b_s^{[l]}(r)$ being defined through
\begin{equation}
\label{eq:c10}
b_s^{[l]}(r)
= \frac{1}{\D^{\{\lambda\}}_\sigma}
\sum_{k=0}^\lambda \sum_{t=0}^\sigma
\D^{[l,k]}_{s,t}\varphi_t^{[k]}(r)\ .
\end{equation}
These adjoint functions~$b_s^{[l]}(r)$ do obey the following orthogonality relations
\begin{equation}
\label{eq:c11}
\int_0^\infty dr\,r\, b_s^{[l]}(r) \varphi_t^{[k]}(r)
= \delta_{lk}\delta_{st}\ .
\end{equation}

For the sake of a simple demonstration, one specifies the formalism down to the approximation order~$\lambda=\sigma=1$,
so that the truncated expansion (\ref{eq:c6}) of the wave function~$\Phi(r)$ appears in the following form
\begin{equation}
\label{eq:c12}
\Phi^{\{1\}}_1(r)
= B_0^{[0]} \varphi_0^{[0]}(r)
+ B_1^{[0]} \varphi_1^{[0]}(r)
+ B_0^{[1]} \varphi_0^{[1]}(r)
+ B_1^{[1]} \varphi_1^{[1]}(r)\ .
\end{equation}
For such a simplified situation, the~$(4\times 4)$ system matrix~$\varphi^{[l,k]}_{s,t}$ (\ref{eq:c4}) adopts also a
correspondingly simple form, namely on account of both the partial orthonormality (\ref{eq:III.15}) and the obvious
symmetry
\begin{equation}
\label{eq:c13}
\varphi^{[l,k]}_{s,t} = \varphi^{[k,l]}_{t,s}\ .
\end{equation}
Due to these restrictive conditions, the~$(4\times 4)$ system matrix~$\varphi^{[l,k]}_{s,t}$ contains only four
non-trivial elements in a symmetric arrangement:
\begin{equation}
\label{eq:c14}
{\varphi^{[k,l]}_{s,t}} \Rightarrow
\begin{pmatrix}
1 & 0 & \varphi^{[0,1]}_{0,0} & \varphi^{[0,1]}_{0,1} \\
0 & 1 & \varphi^{[0,1]}_{1,0} & \varphi^{[0,1]}_{1,1} \\
\varphi^{[0,1]}_{0,0} & \varphi^{[0,1]}_{1,0} & 1 & 0 \\
\varphi^{[0,1]}_{0,1} & \varphi^{[0,1]}_{1,1} & 0 & 1
\end{pmatrix}\ .
\end{equation}
The remaining four desired matrix elements may be easily calculated by resorting to the basis
functions~$\varphi_s^{[l]}(r)$
(\ref{eq:III.10}) and are then found as\\
\begin{equation}
\label{eq:c15}
\varphi^{[0,1]}_{0,0} = \frac{1}{8}\sqrt{6},\quad
\varphi^{[0,1]}_{0,1} = \frac{2}{81}\sqrt{30},\quad
\varphi^{[0,1]}_{1,0}
= -\frac{2}{3}\sqrt{2},\quad
\varphi^{[0,1]}_{1,1} = \frac{9}{256}\sqrt{10}
\end{equation}
and this then yields the determinant~$\D^{\{1\}}_1$ of the system matrix~${\varphi^{[l,k]}_{s,t}}$ as
\begin{equation}
\label{eq:c16}
\D^{\{1\}}_1
= \frac{264357245}{20639121408}
= 0.01280855128\ldots
\end{equation}

Finally, the expansion coefficients~$B_s^{[l]}$ (\ref{eq:c12}) may be represented in terms of the
inhomogenities~$\Phi^{[k]}_{(t)}$ (\ref{eq:c5}) in the following numerical form
\begin{equation}
%
%
\label{eq:c17}
\begin{aligned}
B_0^{[0]} &= -22.502669\,\Phi^{[1]}_{(0)}
-21.363850\,\Phi^{[0]}_{(1)}
+1.332425\,\Phi^{[1]}_{(1)}
+7.709810\,\Phi^{[0]}_{(0)}
\\[6pt]
B_1^{[0]} &= 75.679947\,\Phi^{[1]}_{(0)}
+71.902090\,\Phi^{[0]}_{(1)}
-4.950366\,\Phi^{[1]}_{(1)}
-22.502669\,\Phi^{[0]}_{(0)}
\\[6pt]
B_0^{[1]} &= 71.902090\,\Phi^{[1]}_{(0)}
+69.325569\,\Phi^{[0]}_{(1)}
-4.817939\,\Phi^{[1]}_{(1)}
-21.363850\,\Phi^{[0]}_{(0)}
\\[6pt]
B_1^{[1]} &= -4.950366\,\Phi^{[1]}_{(0)}
-4.817939\,\Phi^{[0]}_{(1)}
+1.355431\,\Phi^{[1]}_{(1)}
+1.332425\,\Phi^{[0]}_{(0)}\ .
\end{aligned}
\end{equation}
This result admits to easily determine the expansion coefficients~$B_s^{[l]}$ in the (1,1)\_approximation for any given
wave function~$\Phi(r)$.  For a concrete demonstration of the attainable degree of approximation one may specify the
present results further down to some specific trial function, e.g.~to $\hPhineb(r)$ (\ref{eq:III.89})
\begin{equation}
\label{eq:c18}
\Phi(r) \Rightarrow
\widehat{\Phi}^{[0]}_\bullet(r)
= \frac{1}{\aB}\exp\left(-\frac{r}{2\aB}\right)\ .
\end{equation}
This choice endows the inhomogeneus terms~$\Phi^{[k]}_{(t)}$ (\ref{eq:c5}) with the following numerical values
\begin{equation}
\label{eq:c19}
\Phi^{[0]}_{(0)} = \frac{16}{25}, \quad
\Phi^{[0]}_{(1)} = -\frac{144\sqrt{3}}{343},\quad
\Phi^{[1]}_{(0)}
= \frac{128\sqrt{6}}{343}, \quad
\Phi^{[1]}_{(1)} = \frac{128\sqrt{30}}{6561}\ .
\end{equation}

But now that all prerequisites are completely collected one can turn to compute the expansion coefficients~$B^{[l]}_s$
(\ref{eq:c12}) for the choice (\ref{eq:c19}) and then finds the solution of the original system (\ref{eq:c7}) as

\begin{alignat}{2}
\label{eq:c20}
\overset{\bullet}{B}{}^{[0]}_0 &= 0.04197, &
\qquad \overset{\bullet}{B}{}^{[0]}_1 &= 1.96379, \nonumber\\
\overset{\bullet}{B}{}^{[1]}_0 &= 1.12700, &
\qquad \overset{\bullet}{B}{}^{[1]}_1 &= -0.02411\ .
\end{alignat}

This result lets then reappear the (1,1)\_approximation~$\widehat{\Phi}^{\{1\}}_{\bullet,1}(r)$ (\ref{eq:c12}) of the model
wave function~$\widehat{\Phi}^{[0]}_\bullet(r)$ (\ref{eq:c18}) in the following form
\begin{equation}
\label{eq:c21}
\widehat{\Phi}^{\{1\}}_{\bullet,1}(r)
= 0.04197\cdot \varphi^{[0]}_0(r)
+ 1.96379\cdot \varphi^{[0]}_1(r)
+ 1.12700 \cdot\varphi^{[1]}_0(r)
- 0.02411\cdot \varphi^{[1]}_1(r)\ .
\end{equation}
\textbf{Fig.C.1} below presents a comparison of the model wave function~$\widehat{\Phi}^{[0]}_\bullet(r)$
(\ref{eq:c18}) and its (1,1)\_approximation~$\widehat{\Phi}^{\{1\}}_{\bullet,1}(r)$ (\ref{eq:c21}):
\begin{flushleft}
\label{figur14}
\includegraphics[height=12cm,width=12cm]{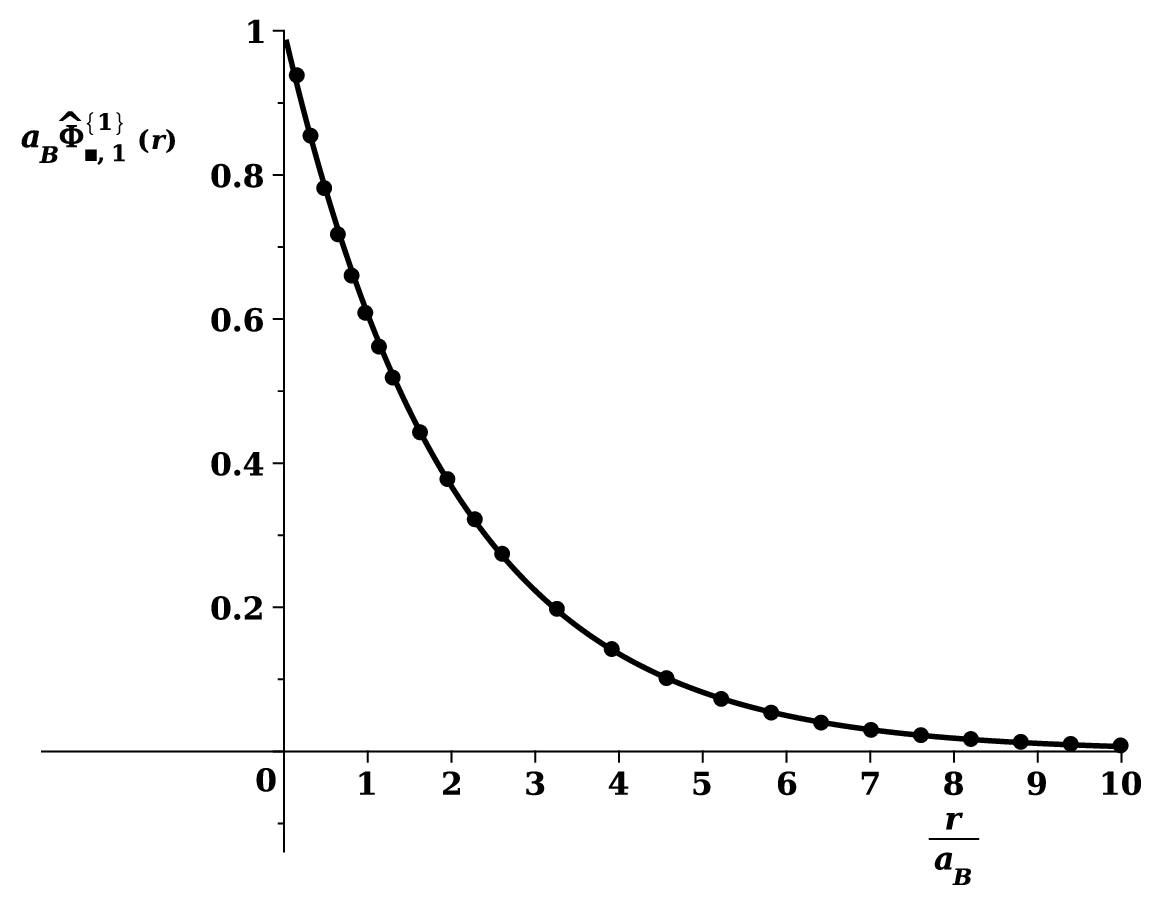}
\end{flushleft}
{\large{\textbf{Fig.C1}} {\large\textbf{\ First Approximation~$\boldsymbol{\widehat{\Phi}^{\{1\}}_{\bullet,1}(r)}$ (\ref{eq:c21}) of the
Model Wavefunction $\boldsymbol{\widehat{\Phi}^{[0]}_\bullet(r)}$ (\ref{eq:c18})}}}

\begin{description}
\item[]\noindent Amazingly enough, the relatively low-order (1,1)\_approximation~$\widehat{\Phi}^{\{1\}}_{\bullet,1}(r)$
(\ref{eq:c21}), dotted, coincides with the model wave function~$\widehat{\Phi}^{[0]}_\bullet(r)$ (\ref{eq:c18}),
solid line, to an unexpected high degree. The largest deviation occurs obviously at the origin~$(r=0)$: here
$\widehat{\Phi}^{[0]}_\bullet(r)\Big|_{r=0}=1$, and
\mbox{$\widehat{\Phi}^{\{1\}}_{\bullet,1}(r)\Big|_{r=0}=1.035467720$}. This pleasant result seems to point to the
fact that a relatively low approximation order~$\lambda,\sigma$ will be sufficient in order to obtain a realistic
energy spectrum for non-relativistic positronium (see ?).
\end{description}
\noindent
It should be a matter of course that the preceding (1,1)\_approximation (\ref{eq:c12}) is not well suited to approximate
all possible types of wave functions~$\Phi(r)$. This becomes evident already by considering the behaviour in the vicinity of
the origin~$(r=0)$. The (1,1)\_approximation (\ref{eq:c12}) is non-zero at the origin and has finite ascent,
cf.~\textbf{Fig.~C.1} For wave functions~$\Phi(r)$ which behave like~$r^l$ at the origin it is self-suggesting to resort
to approximations with a similar origin behaviour. For instance, we might select as model wave function~$\Phi(r)$ from the
set~$\Phile_\bullet(r)$ (\ref{eq:III.73}) that member with quantum number~$l=3$, i.e.
\begin{equation}
\label{eq:c22}
\Phi(r)\rightarrow
\widehat{\Phi}^{[3]}_\bullet(r)
= \frac{1}{\aB}
\frac{\left(2\zeta^{[3]}_\bullet\right)^4}{\sqrt{\Gamma(8)}}
\left(\frac{r}{\aB}\right)^3
\exp\left[-\zeta^{[3]}_\bullet\frac{r}{\aB}\right]
\end{equation}
with the energy extremalizing value~$\zeta^{[3]}_\bullet$ being found from (\ref{eq:III.89}) and (\ref{eq:III.81}) as
\begin{equation}
\label{eq:c23}
\zeta^{[3]}_\bullet = 0.11293\ .
\end{equation}

The behaviour of the corresponding model wave function~$\widehat{\Phi}^{[3]}_\bullet(r)$ is characterized by a third power
characteristic~$(\Phi^{[3]}_\bullet(r)\sim r^3)$ in the vicinity of the origin. Such a choice of the model wave function
entails motivation enough in order to try as an approximation some members~$\varphi_s^{[l]}$ with quantum number~$l$ in
the vicinity of~$l=3$. Thus one may turn to the approximation order $\lambda=\sigma=4$ which then specifies the general
approximation ansatz (\ref{eq:c6}) down to the following extension~$\Phi^{\{4\}}_4(r)$ of the former
(1,1)\_approximation~$\Phi^{\{1\}}_1(r)$ (\ref{eq:c12})
\begin{equation}
\label{eq:c24}
\Phi^{\{4\}}_4(r)
= \sum_{l=0}^4\sum_{s=0}^4 B_s^{[l]}\varphi_s^{[l]}(r)\ .
\end{equation}

This then entails an inhomogeneous system (\ref{eq:c7}) of 5x5=25 equations for determining the 25 expansion coefficients
$\overset{\bullet}{B}{}^{[l]}_s,(0\le l\le 4; 0\le s\le 4)$. The solution of that system of equations is a
distinctive extension of the (1,1)\_approximation (\ref{eq:c17}) and looks as follows
\begin{equation}
\label{eq:c25}
\begin{aligned}
\overset{\bullet}{B}{}^{[0]}_0 &= 0.00040 &
\overset{\bullet}{B}{}^{[0]}_1 &= 1.89402 &
\overset{\bullet}{B}{}^{[0]}_2 &= -1.55117 &
\overset{\bullet}{B}{}^{[0]}_3 &= 0.81386 &
\overset{\bullet}{B}{}^{[0]}_4 &= -0.54249 \\
\overset{\bullet}{B}{}^{[1]}_0 &= 2.84142 &
\overset{\bullet}{B}{}^{[1]}_1 &= -1.65410 &
\overset{\bullet}{B}{}^{[1]}_2 &= -0.52700 &
\overset{\bullet}{B}{}^{[1]}_3 &= 0.87286 &
\overset{\bullet}{B}{}^{[1]}_4 &= 0.01284 \\
\overset{\bullet}{B}{}^{[2]}_0 &= -0.08397 &
\overset{\bullet}{B}{}^{[2]}_1 &= -2.04012 &
\overset{\bullet}{B}{}^{[2]}_2 &= 1.55925 &
\overset{\bullet}{B}{}^{[2]}_3 &= 0.22346 &
\overset{\bullet}{B}{}^{[2]}_4 &= 0.82023 \\
\overset{\bullet}{B}{}^{[3]}_0 &= -0.54544 &
\overset{\bullet}{B}{}^{[3]}_1 &= 0.05419 &
\overset{\bullet}{B}{}^{[3]}_2 &= -0.56704 &
\overset{\bullet}{B}{}^{[3]}_3 &= 2.13076 &
\overset{\bullet}{B}{}^{[3]}_4 &= -0.02645 \\
\overset{\bullet}{B}{}^{[4]}_0 &= -0.29834 &
\overset{\bullet}{B}{}^{[4]}_1 &= -0.61892 &
\overset{\bullet}{B}{}^{[4]}_2 &= 1.55212 &
\overset{\bullet}{B}{}^{[4]}_3 &= -0.03636 &
\overset{\bullet}{B}{}^{[4]}_4 &= 0.00009
\end{aligned}
\end{equation}
The corresponding quality of approximation is overwhelming as is shown by the following \textbf{Fig.~C.2}
\begin{flushleft}
\label{figur13}
\includegraphics[height=10cm,width=10cm]{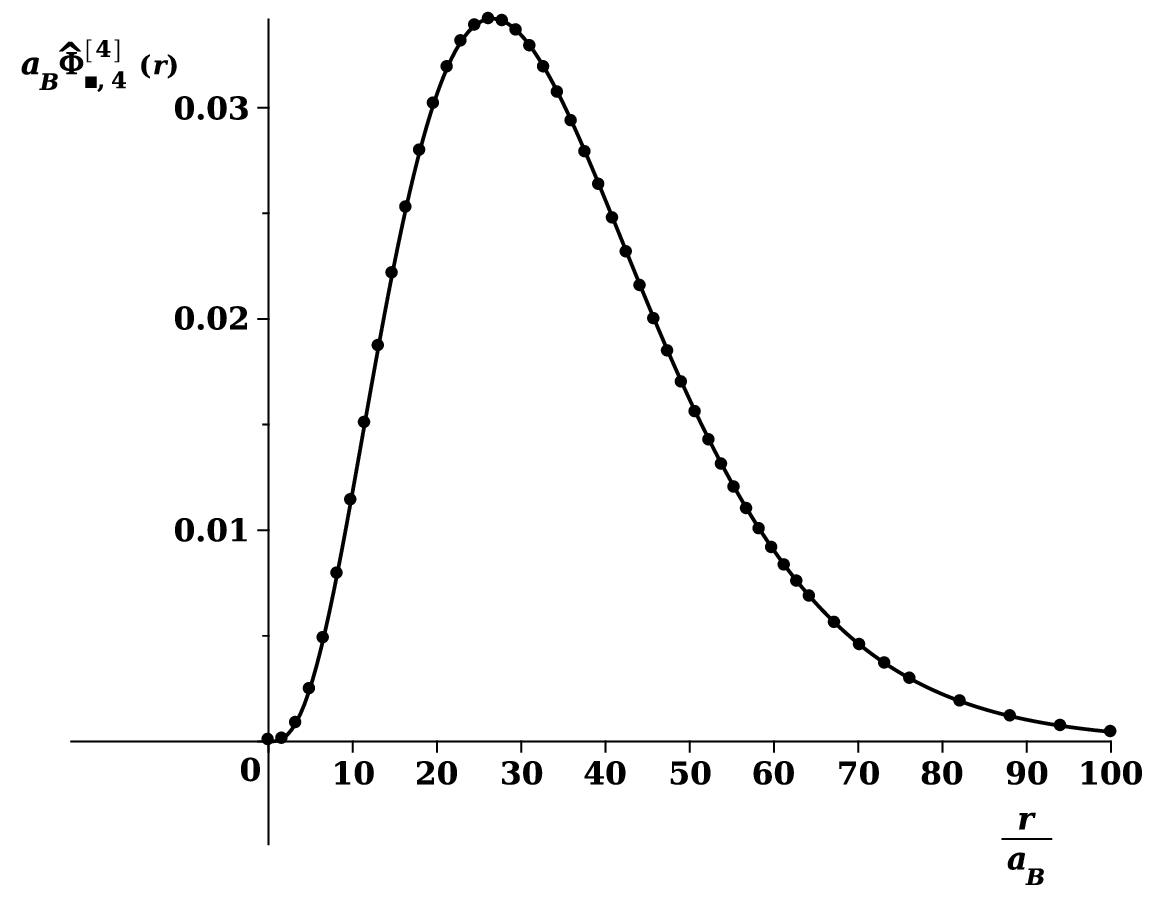}
\end{flushleft}
{\large{\textbf{Fig.C.2}} {\large\textbf{\ (4,4)\_Approximation~$\boldsymbol{\widehat{\Phi}^{\{4\}}_{\bullet,4}(r)}$
(\ref{eq:c24}) of the Model Wavefunction $\boldsymbol{\widehat{\Phi}^{[3]}_\bullet(r)}$ (\ref{eq:c22})}}}

\begin{description}
\item[]\noindent
The (4,4)\_approximation (dotted) of the model wave function (solid) (\ref{eq:c22}) is obviously perfect and confirms
the expectation that, in the general case, the quantum number~$\lambda$ in the general approximative ansatz
(\ref{eq:c6}) should be adapted to the origin behaviour $(r=0)$ of the wave function~$\Phi(r)$ to be approximated.
\end{description}

\noindent
More generally speaking the series expansion (\ref{eq:c2}) is complete in the sense that any wave function~$\Phi(r)$
(\ref{eq:c1}) with negative energy~$\ER$ (\ref{eq:III.5}) can be subjected to such an expansion. There is convergence in
the mean, i.e.\ one has the following general asymptotic behaviour for the expansion (\ref{eq:c6})
\begin{equation}
\label{eq:c26}
\lim_{\lambda,\sigma \to\infty}
\int_0^\infty dr\,r
\left(\Phi(r)-\Phi^{\{\lambda\}}_\sigma(r)\right)^2 = 0\ .
\end{equation}
For a first rough demonstration of this approximation behaviour one may compare the preceding (4,4)\_approximation~$\widehat{\Phi}^{\{4\}}_{\bullet,4}(r)$ (\ref{eq:c24}) with the corresponding (3,3)\_approximation~$\widehat{\Phi}^{\{3\}}_{\bullet,3}(r)$
\begin{equation}
\label{eq:c27}
\widehat{\Phi}^{\{3\}}_{\bullet,3}(r)
= \sum_{l=0}^3 \sum_{s=0}^3 \overset{\bullet}{B}{}^{[l]}_s
\varphi_s^{[l]}(r) \ .
\end{equation}
For the corresponding 3,3 expansion coefficients~$\overset{\bullet}{B}{}^{[l]}_s\ (0\le l\le 3, 0\le s\le 3 )$ one
obtains here a result quite similar to the 4,4 case (\ref{eq:c25}) which however is not reproduced here. Defining the
deviations (\ref{eq:c26}) somewhat more formally through
\begin{equation}
\label{eq:c28}
\ID^{\{\lambda\}}_\sigma[\Phi]
\doteqdot
\int_0^\infty dr\,r
\left(\Phi(r)-\Phi^{\{\lambda\}}_\sigma(r)\right)^2
\end{equation}
we find for the model wave function~$\widehat{\Phi}^{[3]}_\bullet(r)$ (\ref{eq:c22}) the following deviations
\begin{subequations}
\begin{align}
\label{eq:c29a}
\text{(3,3)\_approximation}:\quad &
\ID^{\{3\}}_3[\widehat{\Phi}^{[3]}_\bullet]
\equiv
\int_0^\infty dr\,r
\left(\widehat{\Phi}^{[3]}_\bullet(r)
- \widehat{\Phi}^{\{3\}}_{\bullet,3}(r)\right)^2
= 0.00115
\\
\label{eq:c29b}
\text{(4,4)\_approximation}:\quad &
\ID^{\{4\}}_4[\widehat{\Phi}^{[3]}_\bullet]
\equiv
\int_0^\infty dr\,r
\left(\widehat{\Phi}^{[3]}_\bullet(r)
- \widehat{\Phi}^{\{4\}}_{\bullet,4}(r)\right)^2
= 0.54653\cdot 10^{-9}\ .
\end{align}
\end{subequations}

As expected, the (higher) (4,4)\_approximation~$\widehat{\Phi}^{\{4\}}_{\bullet,4}(r)$ (\ref{eq:c29b}) comes
\emph{considerably} closer to the model wave function~$\widehat{\Phi}^{[3]}_\bullet(r)$ than the (somewhat lower)
(3,3)\_approximation $\widehat{\Phi}^{\{3\}}_{\bullet,3}(r)$ (\ref{eq:c29a}). For the sake of comparison, one may also
consider the first approximation of the model wave function~$\widehat{\Phi}^{[0]}_\bullet(r)$ (\ref{eq:c18}) i.e.
\begin{equation}
\label{eq:c30}
\ID^{\{1\}}_1[\widehat{\Phi}^{[0]}_\bullet]
= \int_0^\infty dr\,r
\left(\widehat{\Phi}^{[0]}_\bullet(r)
-\widehat{\Phi}^{\{1\}}_{\bullet,1}(r)\right)^2
= 0.000129\ .
\end{equation}
Here it may appear somewhat strange that the lower-order (1,1)\_approximation (\ref{eq:c30}) has smaller deviation than the
higher-order approximation (\ref{eq:c29a}) but one should take into account that the model wave functions are different
for both cases (\ref{eq:c29a}) and (\ref{eq:c30}). For the same model wave function, (\ref{eq:c29a}) vs.
(\ref{eq:c29b}), the higher-order approximation (\ref{eq:c29b}) has smaller deviation than the lower-order one
(\ref{eq:c29a}).

Concerning the precise magnitude of the deviations, one should observe also the normalization of the approximative wave
functions~$\Phi^{\{\lambda\}}_\sigma(r)$. For the present situation where the original approximation curves come very close to the
\emph{normalized} model curves, one concludes that the normalization of the approximative wave functions is
already satisfied to a high degree. Indeed, one finds for the presented normalized examples
\begin{subequations}
\begin{align}
\label{eq:c31a}
\text{(1,1)\_approximation}\quad (\ref{eq:c21}) :\quad &
\int_0^\infty dr\,r
\left(\widehat{\Phi}^{\{1\}}_{\bullet,1}\right)^2
= 0.99987
\\
\label{eq:c31b}
\text{(3,3)\_approximation}\quad (\ref{eq:c27}) :\quad &
\int_0^\infty dr\,r
\left(\widehat{\Phi}^{\{3\}}_{\bullet,3}\right)^2
= 1.000003649
\\\
label{eq:c31c}
\text{(4,4)\_approximation}\quad (\ref{eq:c24}) :\quad &
\int_0^\infty dr\,r
\left(\widehat{\Phi}^{\{4\}}_{\bullet,4}\right)^2
= 0.9999999991
\end{align}
\end{subequations}

For a more qualitative overview on the convergence problem one may consider the Parseval equation. The equation comes
about by inserting the expansion coefficients~$B_s^{[l]}$ in the expansion prescription (\ref{eq:c2}) which then recasts
the latter equation to the following form
\begin{equation}
\label{eq:c32}
\Phi(r)
= \int_0^\infty dr'\,r'\,\Delta(r,r')\Phi(r')
\end{equation}
with the \emph{radial delta function}~$\Delta(r,r')$ being defined by
\begin{equation}
\label{eq:c33}
\Delta(r,r')
= \sum_{l=0}^\infty \sum_{s=0}^\infty
\varphi_s^{[l]}(r)\cdot b_s^{[l]}(r')\ .
\end{equation}
If any function~$\Phi(r)$ (\ref{eq:c1}) can be expanded as shown in equation (\ref{eq:c2}) the basis
system~${\varphi_s^{[l]}}$ is complete and the radial delta function (\ref{eq:c32}) has the following properties
(Parseval theorem)
\begin{subequations}
\begin{align}
\label{eq:c34a}
\Delta(r',r) = \Delta(r,r') &= 0\ ,\quad r\neq r'
\\
\label{eq:c34b}
\int_0^\infty dr'\,r'\Delta(r,r') &= 1
\end{align}
\end{subequations}

In the context of our approximation procedure, one may resort to certain projection
operators~$\mathbb{P}^{\{\lambda\}}_\sigma(r,r')$ as approximations of the radial delta function~$\Delta(r,r')$
(\ref{eq:c32}):
\begin{equation}
\label{eq:c35}
\mathbb{P}^{\{\lambda\}}_\sigma(r,r')
= \sum_{l=0}^\lambda \sum_{s=0}^\sigma
\varphi_s^{[l]}(r)\,b_s^{[l]}(r')\ .
\end{equation}
As a consequence, the radial delta function~$\Delta(r,r')$ (\ref{eq:c33}) emerges as the infinite limit for~$l,s
\to \infty$
\begin{equation}
\label{eq:c36}
\Delta(r,r')
= \lim_{\lambda,\sigma\to\infty}
\mathbb{P}^{\{\lambda\}}_\sigma(r,r')\ .
\end{equation}
The~$(\lambda,\sigma)$-approximation~$\Phi^{\{\lambda\}}_\sigma(r)$ (\ref{eq:c6}) of some wave function~$\Phi(r)$ appears
now in the form
\begin{equation}
\label{eq:c37}
\Phi^{\{\lambda\}}_\sigma(r)
= \int_0^\infty dr'\,r'\,
\mathbb{P}^{\{\lambda\}}_\sigma(r,r')\Phi(r')\ .
\end{equation}

An intuitive picture of the quality of such an approximation arises from a graph of the
projector~$\mathbb{P}^{\{\lambda\}}_\sigma(r,r')$ as a function of $r'$. As a first demonstration, one may consider the
simplest case, i.e.\ the (1,1)\_approximation due to~$\lambda=\sigma=1$
\begin{equation}
\label{eq:c38}
\mathbb{P}^{\{1\}}_1(r,r')
= \sum_{l=0}^1 \sum_{s=0}^1
\varphi_s^{[l]}(r)\, b_s^{[l]}(r')\ .
\end{equation}
The adjoint basis functions~$b_s^{[l]}(r)$ (\ref{eq:c10}) are here found as:
\begin{equation}
\begin{aligned}
b_0^{[0]}(r)
&= -0.12455\,r^{2} e^{-\frac{2}{5}\frac{r}{\aB}}
+0.46707\,r e^{-\frac{2}{5}\frac{r}{\aB}}
+5.59600\,r e^{-\frac{2}{3}\frac{r}{\aB}}
-16.44590\,e^{-\frac{2}{3}\frac{r}{\aB}}
\\
&\quad +30.83924\,e^{-2\frac{r}{\aB}}
\\[4pt]
b_1^{[0]}(r)
&= -18.87375\,r e^{-\frac{2}{3}\frac{r}{\aB}}
+55.35025\,e^{-\frac{2}{3}\frac{r}{\aB}}
+0.46275\,r^{2} e^{-\frac{2}{5}\frac{r}{\aB}}
-1.73531\,r e^{-\frac{2}{5}\frac{r}{\aB}}
\\
&\quad -90.01067\,e^{-2\frac{r}{\aB}}
\\[4pt]
b_0^{[1]}(r)
&= 0.45037\,r^{2} e^{-\frac{2}{5}\frac{r}{\aB}}
-1.68889\,r e^{-\frac{2}{5}\frac{r}{\aB}}
-18.97108\,r e^{-\frac{2}{3}\frac{r}{\aB}}
+53.36685\,e^{-\frac{2}{3}\frac{r}{\aB}}
\\
&\quad -85.45540\,e^{-2\frac{r}{\aB}}
\\[4pt]
b_1^{[1]}(r)
&= 1.35228\,r e^{-\frac{2}{3}\frac{r}{\aB}}
-0.12670\,r^{2} e^{-\frac{2}{5}\frac{r}{\aB}}
+0.47514\,r e^{-\frac{2}{5}\frac{r}{\aB}}
-3.70885\,e^{-\frac{2}{3}\frac{r}{\aB}}
\\
&\quad +5.32970\,e^{-2\frac{r}{\aB}}
\end{aligned}
\end{equation}

\begin{flushleft}
\label{figur15}
\includegraphics[height=12cm,width=12cm]{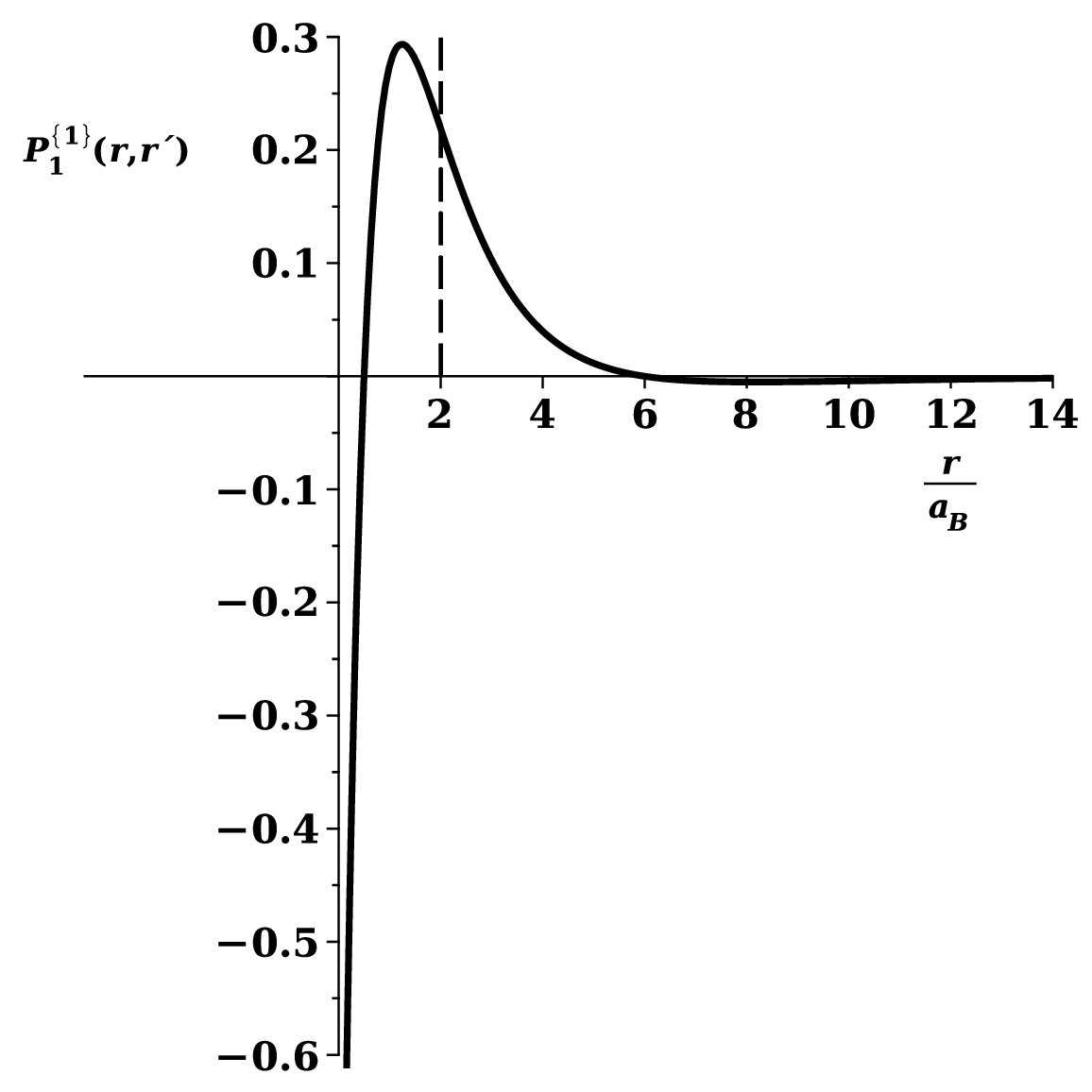}
\end{flushleft}
{\large{\textbf{Fig.C.3}} {\large \textbf{Projector~$\boldsymbol{\mathbb{P}^{\{1\}}_1(r,r')}$ (\ref{eq:c38})
for~$\boldsymbol{r=2\aB}$}}}

\begin{description}
\item\noindent
The projektor~$\mathbb{P}^{\{1\}}_{1}(r,r')$ adopts its maximum in the vicinity of the reference point
$\frac{r'}{\aB}=2$ and vanishes for sufficiently large distances from the maximum~$(r\gg \aB)$. This behaviour is a
first approximation to the infinitely tall delta function~$\Delta(r,r')$ (\ref{eq:c36}), dotted.
\end{description}
\noindent
It is true, for increasing approximation order~$\lambda,\sigma$ the peak at~$r'=r$ becomes taller and taller but there
do arise certain oscillations for~$r' > r$, see \textbf{Fig.C.4} below for~$\lambda=\sigma=4$

\begin{flushleft}
\label{figur16}
\includegraphics[height=12cm,width=12cm]{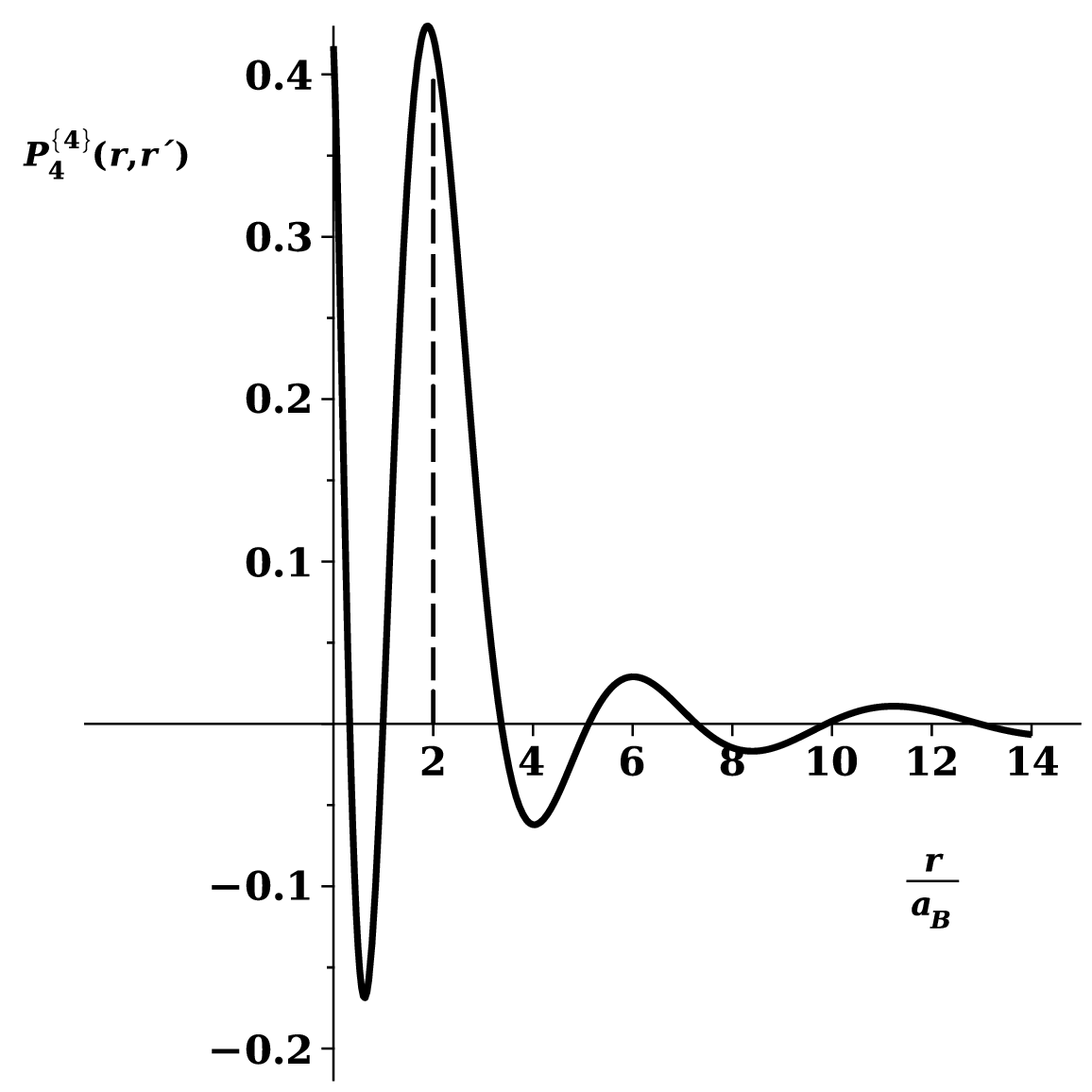}
\end{flushleft}

{\large{\textbf{Fig.C.4}}}
{\large \textbf{Occurrence of Projector Oszillations for the Higher-
    \phantom{Fig.C.4 } Order Approximations }}

\begin{description}
\item\noindent Calculations of the higher-order approximations
  (here~$\lambda=\sigma=4$) verify the expectations that the central
  peak at~$r=r'$ becomes taller and taller for increasing order but
  there do arise also certain oscillations for~$r'>r$
  (here~$r=2$). The expectation is here that these oscillations will
  disappear again for~$\lambda,\sigma\big|\to\infty$, so that only the
  central peak (at~$r'=r$) survives (dotted in \textbf{Fig.C.4}). The
  general form of the projectors
  $\mathbb{P}^{\{\lambda\}}_{\sigma}(r,r')$ (\ref{eq:c35}) is obtained
  by inserting the adjunct basis functions~$b^{[l]}_s(r)$
  (\ref{eq:c10}) which yields
\begin{equation}
  \label{eq:c40}
  \mathbb{P}^{\{\lambda\}}_\sigma(r,r') =
  \sum_{l,k|=0}^\lambda \sum_{s,t|=0}^\sigma \frac{\D^{[l,k]}_{s,t}}{\D^{\{\lambda\}}_\sigma}\, \varphi^{[l]}_s(r)
  \varphi^{[k]}_t(r')\ .
\end{equation}
In this form it becomes obvious that the projectors own the same exchange symmetry $(r\leftrightarrow r')$ as their
limit form, i.e.\ the radial delta function~$\Delta(r,r')$ (\ref{eq:c34a})  
\end{description}

%
%

\centerline{\emph{\large Convergence of the Projector Kernel to the Radial Delta Function}}
\vspace{5mm}
\noindent
The finite projector construction follows directly from the biorthogonality relation (\ref{eq:c11}). For a basis function belonging to the finite-dimensional space,

\begin{align}
\int_0^\infty dr'\,r'\,
\mathbb{P}^{\{\lambda\}}_\sigma(r,r')
\varphi_t^{[k]}(r')
&=
\sum_{l=0}^{\lambda}
\sum_{s=0}^{\sigma}
\varphi_s^{[l]}(r)
\int_0^\infty dr'\,r'\,
b_s^{[l]}(r')
\varphi_t^{[k]}(r')
\nonumber\\
&=
\sum_{l=0}^{\lambda}
\sum_{s=0}^{\sigma}
\varphi_s^{[l]}(r)
\delta_{lk}\delta_{st}
\nonumber\\
&=
\varphi_t^{[k]}(r),
\qquad
k\leq\lambda,\quad t\leq\sigma .
\label{eq:c41}
\end{align}

Thus, the projector reproduces every basis function belonging to the finite-dimensional space exactly. By linearity, for

\begin{equation}
\label{eq:c42}
\Phi(r)
=
\sum_{k=0}^{\lambda}
\sum_{t=0}^{\sigma}
c_t^{[k]}\varphi_t^{[k]}(r)
\in
\mathcal V_{\sigma}^{\{\lambda\}},
\end{equation}

one obtains

\begin{equation}
\label{eq:c43}
\int_0^\infty dr'\,r'\,
\mathbb{P}^{\{\lambda\}}_\sigma(r,r')
\Phi(r')
=
\Phi(r).
\end{equation}

Consequently,

\begin{equation}
\label{eq:c44}
\operatorname{Ran}
\mathbb{P}^{\{\lambda\}}_\sigma
=
\mathcal V_{\sigma}^{\{\lambda\}}.
\end{equation}

The scalar product in the underlying Hilbert space is

\begin{equation}
\label{eq:c45}
\langle f,g\rangle
=
\int_0^\infty dr\,r\,f(r)g(r).
\end{equation}

Since the adjoint basis functions $b_s^{[l]}$ belong to the same finite-dimensional space, the projector is the orthogonal projection onto
$\mathcal V_{\sigma}^{\{\lambda\}}$. Hence, for every
$\Psi\in\mathcal V_{\sigma}^{\{\lambda\}}$,

\begin{equation}
\label{eq:c46}
\left\langle
\Phi-
\mathbb{P}^{\{\lambda\}}_\sigma\Phi,
\Psi
\right\rangle
=
0.
\end{equation}

It follows that the Hilbert-space norm satisfies the Pythagorean decomposition

\begin{equation}
\label{eq:c47}
\|\Phi\|_{\mathcal H}^{2}
=
\left\|
\mathbb{P}^{\{\lambda\}}_\sigma\Phi
\right\|_{\mathcal H}^{2}
+
\left\|
\Phi-
\mathbb{P}^{\{\lambda\}}_\sigma\Phi
\right\|_{\mathcal H}^{2}.
\end{equation}

The finite projector is idempotent,

\begin{equation}
\label{eq:c48}
\left(
\mathbb{P}^{\{\lambda\}}_\sigma
\right)^2
=
\mathbb{P}^{\{\lambda\}}_\sigma.
\end{equation}

The preceding relations establish the projection properties for every finite-dimensional approximation space. The convergence of the finite-dimensional projections follows from the density condition

\begin{equation}
\label{eq:c49}
\overline{
\bigcup_{\lambda,\sigma}
\mathcal V_{\sigma}^{\{\lambda\}}
}
=
\mathcal H.
\end{equation}

It states that the union of all finite-dimensional approximation spaces is dense in the underlying Hilbert space. Under this condition, every function in $\mathcal H$ can be approximated arbitrarily well in the Hilbert-space norm by elements of the finite-dimensional variational spaces. This indeed is true because we use the standard positronium basis functions~$\{\varphi_s^{[l]}\}$~\rf{eq:c42}.

Therefore, for every $\Phi\in\mathcal H$,

\begin{equation}
\label{eq:c50}
\lim_{\lambda,\sigma\rightarrow\infty}
\left\|
\mathbb{P}^{\{\lambda\}}_\sigma\Phi-\Phi
\right\|_{\mathcal H}
=
0.
\end{equation}

In operator notation, this is strong operator convergence,

\begin{equation}
\label{eq:c51}
\mathbb{P}^{\{\lambda\}}_\sigma
\xrightarrow[\lambda,\sigma\rightarrow\infty]{\mathrm{s}}
I_{\mathcal H}.
\end{equation}

The convergence is understood along increasing sequences of finite-dimensional spaces for which both approximation orders tend to infinity. The corresponding kernel statement is

\begin{equation}
\label{eq:c52}
\lim_{\lambda,\sigma\rightarrow\infty}
\int_0^\infty dr'\,r'\,
\mathbb{P}^{\{\lambda\}}_\sigma(r,r')
\Phi(r')
=
\Phi(r).
\end{equation}

The limiting identity operator is represented, with respect to the radial measure $r'\,dr'$, by the radial delta distribution

\begin{equation}
\label{eq:c53}
\Delta(r,r')
=
\frac{\delta(r-r')}{r'}.
\end{equation}

Thus, the limiting relation between the finite projectors and the radial delta distribution is understood in the distributional sense through their action under the radial integration measure $r'\,dr'$.

%% file: appd.tex

\section*{Appendix D}
\centerline{\emph{\large Numerically solving the Schrödinger and Poisson equations}}
\centerline{\emph{\large in spherical approximation}}

The table below summarizes the calculated kinetic and potential energy
contributions, $T$ and $U$, and the resulting energy $E_{\mathrm R}$ for
$l=0,\ldots,3$. The six implementations are compared with respect to
their energy values, deviations from the experimental reference
$E_{\mathrm{exp}}=-6.8/(l+1)^2\,\mathrm{eV}$, and computation times.

The energy values are related by
$E_{\mathrm S}=T+U$ and $E_{\mathrm R}=2T+U$.
For the Krylov calculations, $U=-F_{\mathrm{field}}$ is also satisfied.
The values listed in the table were obtained from the same converged
runs used for the corresponding calculations.

\begin{table}[h!]
  \centering
  \tiny
  \label{table12}
  \begin{tabular}{c l c r r r r r c r}
    \toprule
    $l$
      & Method
      & Invocation
      & $T$ [eV]
      & $U$ [eV]
      & $E_{\mathrm R}$ [eV]
      & $\Delta E_{\mathrm R}$ [eV]
      & $E_{\mathrm{exp}}$ [eV]
      & $100\,|E_{\mathrm R}-E_{\mathrm{exp}}|/|E_{\mathrm{exp}}|\,\%$
      & $t$ [s]
    \\
    \midrule

    0 & \texttt{collapsed\_scf}
      & 1 & 3.840405 & -15.363139 & -7.682329
      & -0.882329 & -6.8000 & 12.9754 & 0.18 \\

    1 & \texttt{collapsed\_scf}
      & 1 & 0.786373 & -3.145506 & -1.572760
      & 0.127240 & -1.7000 & 7.4847 & 0.26 \\

    2 & \texttt{collapsed\_scf}
      & 1 & 0.336525 & -1.346101 & -0.673051
      & 0.082505 & -0.7556 & 10.9197 & 0.44 \\

    3 & \texttt{collapsed\_scf}
      & 1 & 0.187465 & -0.749854 & -0.374924
      & 0.050076 & -0.4250 & 11.7826 & 0.56 \\

    \midrule

    0 & \texttt{mp\_4dgl\_scf}
      & 2 & 3.840404 & -15.363138 & -7.682329
      & -0.882329 & -6.8000 & 12.9754 & 0.05 \\

    1 & \texttt{mp\_4dgl\_scf}
      & 2 & 0.786373 & -3.145506 & -1.572760
      & 0.127240 & -1.7000 & 7.4847 & 0.15 \\

    2 & \texttt{mp\_4dgl\_scf}
      & 2 & 0.336526 & -1.346103 & -0.673052
      & 0.082504 & -0.7556 & 10.9196 & 0.28 \\

    3 & \texttt{mp\_4dgl\_scf}
      & 2 & 0.187466 & -0.749855 & -0.374924
      & 0.050076 & -0.4250 & 11.7826 & 0.39 \\

    \midrule

    0 & \texttt{collapsed\_krylov}
      & 3 & 3.811657 & -15.285298 & -7.661984
      & -0.861984 & -6.8000 & 12.6762 & 43.79 \\

    1 & \texttt{collapsed\_krylov}
      & 3 & 0.786484 & -3.145787 & -1.572819
      & 0.127181 & -1.7000 & 7.4812 & 53.79 \\

    2 & \texttt{collapsed\_krylov}
      & 3 & 0.336531 & -1.346116 & -0.673054
      & 0.082502 & -0.7556 & 10.9193 & 58.70 \\

    3 & \texttt{collapsed\_krylov}
      & 3 & 0.187464 & -0.749852 & -0.374924
      & 0.050076 & -0.4250 & 11.7826 & 64.77 \\

    \midrule

    0 & \texttt{mp\_collapsed\_krylov}
      & 4 & 3.811657 & -15.285298 & -7.661984
      & -0.861984 & -6.8000 & 12.6762 & 45.27 \\

    1 & \texttt{mp\_collapsed\_krylov}
      & 4 & 0.786484 & -3.145787 & -1.572819
      & 0.127181 & -1.7000 & 7.4812 & 55.01 \\

    2 & \texttt{mp\_collapsed\_krylov}
      & 4 & 0.336531 & -1.346116 & -0.673054
      & 0.082502 & -0.7556 & 10.9193 & 60.01 \\

    3 & \texttt{mp\_collapsed\_krylov}
      & 4 & 0.187464 & -0.749852 & -0.374924
      & 0.050076 & -0.4250 & 11.7826 & 65.86 \\

    \midrule

    0 & \texttt{4dgl\_krylov}
      & 5 & 3.811657 & -15.285298 & -7.661984
      & -0.861984 & -6.8000 & 12.6762 & 87.79 \\

    1 & \texttt{4dgl\_krylov}
      & 5 & 0.786484 & -3.145787 & -1.572819
      & 0.127181 & -1.7000 & 7.4812 & 107.46 \\

    2 & \texttt{4dgl\_krylov}
      & 5 & 0.336531 & -1.346116 & -0.673054
      & 0.082502 & -0.7556 & 10.9193 & 116.62 \\

    3 & \texttt{4dgl\_krylov}
      & 5 & 0.187464 & -0.749852 & -0.374924
      & 0.050076 & -0.4250 & 11.7826 & 126.74 \\

    \midrule

    0 & \texttt{mp\_4dgl\_krylov\_cuda}
      & 6 & 3.811657 & -15.285298 & -7.661984
      & -0.861984 & -6.8000 & 12.6762 & 34.06 \\

    1 & \texttt{mp\_4dgl\_krylov\_cuda}
      & 6 & 0.786484 & -3.145787 & -1.572819
      & 0.127181 & -1.7000 & 7.4812 & 42.04 \\

    2 & \texttt{mp\_4dgl\_krylov\_cuda}
      & 6 & 0.336531 & -1.346116 & -0.673054
      & 0.082502 & -0.7556 & 10.9193 & 45.81 \\

    3 & \texttt{mp\_4dgl\_krylov\_cuda}
      & 6 & 0.187464 & -0.749852 & -0.374924
      & 0.050076 & -0.4250 & 11.7826 & 49.65 \\

    \bottomrule
  \end{tabular}
  
\vspace{5mm}
{\large\textbf{Table~XII} \emph{\large\textbf{Numerical results solving the full spherical system equations
   \ref{eq:II.1a}-\ref{eq:II.2b} and their collapsed version  \ref{eq:II.18}-\ref{eq:II.19} } }}

  \medskip

  \begin{enumerate}\footnotesize
    \setlength{\itemsep}{0pt}
    \setlength{\parskip}{0pt}
    \setlength{\parsep}{0pt}

    \item
    \texttt{./collapsed\_scf -l <l> -N 4000 -L 100 -maxiter 1000}

    \item
    \texttt{./mp\_4dgl\_scf -l <l> -N 4000 -L 100 -maxiter 1000}

    \item
    \texttt{./collapsed\_krylov -l <l> -N 800 -L 100}

    \item
    \texttt{./mp\_collapsed\_krylov -l <l> -N 800 -L 100 -maxm 799 -threads 2}

    \item
    \texttt{./4dgl\_krylov -l <l> -N 800 -L 100 -maxiter 799 -tol 1e-6}

    \item
    \texttt{./mp\_4dgl\_krylov\_cuda -l <l> -N 800 -L 100 -threads 2}

  \end{enumerate}

  \medskip

  \noindent
\end{table}